\documentclass[11pt,a4paper]{article}

\usepackage[utf8]{inputenc}
\usepackage[margin=2.5cm]{geometry}
\usepackage{amsmath,amssymb,amsthm,mathtools}
\usepackage{booktabs}
\usepackage{enumitem}
\usepackage[dvipsnames]{xcolor}
\usepackage{microtype}
\usepackage{xurl}
\usepackage[colorlinks=true,linkcolor=MidnightBlue,citecolor=MidnightBlue,urlcolor=MidnightBlue]{hyperref}

\setlist{itemsep=2pt,topsep=4pt}
\numberwithin{equation}{section}

\newtheorem{theorem}{Theorem}[section]
\newtheorem{proposition}[theorem]{Proposition}
\newtheorem{lemma}[theorem]{Lemma}
\newtheorem{corollary}[theorem]{Corollary}
\theoremstyle{definition}
\newtheorem{definition}[theorem]{Definition}
\theoremstyle{remark}
\newtheorem{remark}[theorem]{Remark}

\newcommand{\no}[1]{{:}\,#1\,{:}}
\newcommand{\Odr}{O^{\rm dr}}
\newcommand{\CFT}{{\rm CFT}}
\newcommand{\JTb}{J\bar T}
\newcommand{\TTb}{T\bar T}
\newcommand{\TJb}{T\bar J}

\newcommand{\dz}{\frac{dz}{2\pi i}}
\newcommand{\dzb}{\frac{d\bar z}{2\pi i}}
\newcommand{\Hrel}{H_{\rm rel}}
\newcommand{\tot}{{\rm tot}}

\title{Current--current deformations as gauge theories:\\ $\JTb$ from BRST cohomology}
\author{Marcelo Rezende Barbosa\thanks{\texttt{mr.barbosa@unesp.br}}\\[3mm]
{\small ICTP South American Institute for Fundamental Research,}\\
{\small R.\ Dr.\ Bento T.\ Ferraz 271, Bl.\ II, S\~ao Paulo 01140-070, SP, Brazil}\\[1mm]
{\small Instituto de F\'isica Te\'orica, UNESP -- Universidade Estadual Paulista,}\\
{\small R.\ Dr.\ Bento T.\ Ferraz 271, Bl.\ II, S\~ao Paulo 01140-070, SP, Brazil}}
\date{}

\begin{document}
\maketitle

\begin{abstract}
We give a first-principles derivation of the spectrum and the two-point functions of $\JTb$-deformed CFTs from BRST cohomology.
The spectrum on the cylinder is obtained exactly in the coupling $\lambda$, and the operators and their two-point functions on the plane to all orders in $\lambda$.
The seed CFT is coupled to a pair of free clock fields that gauge a holomorphic $U(1)$ current and the right-moving diffeomorphisms, and the deformed theory is defined as the cohomology of the resulting BRST charge, which is nilpotent for a seed of right-moving central charge $24$.
On the cylinder, the branch of the cohomology connected to the seed reproduces the known deformed energies and charges.
When the constraints are solved, local operators of the seed become operators at field-dependent points, with non-local factors.
In the BRST cohomology they are represented by relational dressings of seed operators, which are local at each order in $\lambda$.
We prove that every dressed primary has a BRST-closed, covariant and non-trivial completion to all orders in $\lambda$.
At fixed right-moving momentum, its two-point function is that of a CFT with momentum-dependent weights, up to a normalization polynomial in the momentum at each order.
These weights hold to all orders in $\lambda$ and coincide with those that determine the spectrum on the cylinder.
The deformed theory should not depend on the gauge.
We prove that the BRST correlators on the plane agree with those obtained by solving the constraints in the unitary gauge, and we extend the equivalence to operators between regular sectors on the cylinder.
\end{abstract}

\tableofcontents

\section{Introduction}\label{sec:intro}

The $\TTb$ deformation \cite{Smirnov:2016lqw,Cavaglia:2016oda} is the best understood example of an irrelevant deformation that remains under analytic control, and the $\JTb$ deformation \cite{Guica:2017lia} shares this property. A useful way to understand both is to realize them by coupling the seed theory to an auxiliary gauge sector. $\TTb$ is obtained by coupling to topological gravity \cite{Dubovsky:2018bmo}, to a non-critical string \cite{Callebaut:2019omt}, whose $\mathcal N=(1,1)$ supersymmetric version is a non-critical RNS superstring \cite{Barbosa:2026rns}, or to massive gravity \cite{Tolley:2019nmm}. $\JTb$ and $\TJb$, alone or jointly with $\TTb$, are obtained by coupling to flat dynamical gauge fields and a flat ``half'' vielbein \cite{Aguilera-Damia:2019tpe,Anous:2019osb}, and double current deformations by a topological gauging of $U(1)\times U(1)$ \cite{Dubovsky:2023lza}. After gauge fixing, the auxiliary fields are eliminated and what remains is the deformed seed, with the non-linearity of the deformation hidden in a field-dependent change of coordinates \cite{Conti:2018tca}. Correlation functions of $\JTb$-deformed CFTs have been computed in conformal perturbation theory \cite{Guica:2019corr,He:2019corr}, and exactly or by resummation for operators defined through the symmetries of the deformed theory \cite{Guica:2021def,Chen:2025sym}. The holographic interpretation of these theories was given in \cite{Bzowski:2018pcy}. De~Sabbata, Grassi and Porrati \cite{deSabbata:2026ttbar} studied $\TTb$ in this language using BRST quantization and the intertwiner construction of \cite{GrassiPorrati2025Intertwiner}.

We follow a general construction that will be developed in a forthcoming paper \cite{PartI}. One starts from a larger theory: a seed $S_0[\Phi]$ with a symmetry $G$, and a deformation sector $S_d[\Psi]$ on which $G$ also acts, both coupled to a gauge field $B$ for $G$,
\begin{equation}\label{eq:proposal}
S[\Phi,\Psi,B]=S_0[\Phi,B]+\frac1\lambda\,S_d[\Psi,B],\qquad
-\frac{\delta S}{\delta B}=J[\Phi,B]+\frac1\lambda\,G^\Psi[\Psi,B]=0 ,
\end{equation}
where $J=-\delta S_0/\delta B$ is the current of the seed and $G^\Psi=-\delta S_d/\delta B$. The gauge field has no kinetic term, so its equation of motion is a constraint. The fields of the deformation sector are Stückelberg ``clocks'' for the gauged symmetry: $G$ acts on them by shifts, so they are pure gauge and carry no physical degrees of freedom of their own. Classically, one fixes the gauge on the clocks and solves the constraint for them; the result is the seed deformed by $\lambda$, schematically
\begin{equation}\label{eq:deformed}
S_\lambda[\Phi]=S_0[\Phi]+S_d(\lambda)[J] .
\end{equation}
When the gauged symmetry contains diffeomorphisms, as for $\TTb$ and $\JTb$, the gauge condition identifies some of the two-dimensional coordinates with clocks, and the deformed theory is the seed observed in field-dependent, relational coordinates. The anomalies of the gauged currents are cancelled by terms in the deformation sector in which the clocks act as Wess--Zumino fields.

Two features of this reduction motivate a different route to the quantum theory. The gauge-fixing transformation is field dependent, so local operators of the seed are not local operators of the gauge-fixed theory at fixed positions; and the current in \eqref{eq:deformed} is evaluated on the solved gauge field, so the deformed action is not literally a polynomial in the currents. Quantum mechanically we therefore replace the sequence ``gauge fix, solve the constraints, then quantize'' by ``BRST-quantize the larger theory, then identify the deformed theory inside its cohomology'', and \emph{define} the deformation as a BRST cohomology problem. Its observables are the local ghost-number-zero classes of the BRST cohomology. They are constructed as relational dressings of seed operators: a seed operator evaluated at the point where the clocks take prescribed values, with compensating factors for its charges. Its correlators are the BRST-invariant correlators of these classes, and its spectrum is given by the physical states of the BRST charge. This has three advantages. The first is locality. In the gauge-fixed theory the dressed operators contain integrals of $J$ and $\bar T$, while here they are local series in the clocks and the seed fields at each order in $\lambda$. The second is that the constraints do not have to be solved. The gauge field is set to zero, the seed stays undeformed and the clocks are free, so correlators are computed with free-field contractions and the Ward identities of the seed. This is what gives the weights to all orders in $\lambda$. The third is that the consistency of the quantum theory is algebraic: the anomalies cancel when the BRST charge is nilpotent, and correlators depend only on the cohomology classes of the operators.

This definition has to be compared with the gauge-fixed one. If the deformed theory does not depend on the gauge, both must give the same correlators. This is not evident, because the operators look different: local dressings on one side, and on the other seed operators at field-dependent points, with products at coincident points that need a prescription. We prove the equivalence on the plane and in the regular sectors of the cylinder.

In this paper we carry out this program for $\JTb$. The left-moving halves of a clock pair $(X^+,X^-)$ gauge a holomorphic $U(1)$ current with $X^-$ as Stückelberg field, and the right-moving halves gauge right-moving diffeomorphisms with $X^+$ as Stückelberg field; the anomaly of the current is cancelled by a term that makes the relational clock $\hat X^+$ a combination of the two clocks. The forthcoming paper \cite{PartI} develops the approach for other deformations: the general framework, with chiral and vector-like gaugings, and its application to abelian currents of arbitrary levels and to $\beta$-deformations, with non-abelian current--current deformations treated in \cite{PartII}.

We take a seed CFT with $\bar c=24$ and a holomorphic $U(1)$ current with Schwinger coefficient $\kappa$; on the cylinder, $L$ is the length of the circle. Our results are the following.
\begin{itemize}
\item \emph{Spectrum.} In the sector where $X^+$ winds once around the circle and $X^-$ does not wind, the relative BRST cohomology is computed in Theorem~\ref{thm:cyl}. A seed state of charge $Q$ and right-moving energy $E^{(0)}_R$ gives a physical state whose energy $E_R$ solves
\begin{equation}
\frac{\pi^2\kappa\lambda^2}{2}E_R^2+(L+\pi\lambda Q)E_R=L\,E^{(0)}_R ,\qquad E_L-E_R=E^{(0)}_L-E^{(0)}_R ,
\end{equation}
on the branch that tends to $E^{(0)}_R$ as $\lambda\to0$. This is the known $\JTb$ spectrum. Seed states for which the discriminant is negative have no physical counterpart.
\item \emph{Operators.} The dressing of a seed primary $O$ is not closed after normal ordering, because the right-moving stress tensor has double contractions with the clocks. Theorem~\ref{thm:closure} gives corrections that restore closure to all orders in $\lambda$, with the first one in closed form. Theorem~\ref{thm:covariant} shows that the corrected operators transform under translations of $\bar z$ as local operators at the point $\bar z$, for every choice of the corrections. Theorem~\ref{thm:nontriv} shows that the resulting operators are not BRST exact.
\item \emph{Two-point function.} At fixed right-moving momentum $\bar p$, the two-point function of these operators is that of a CFT with weights $h+\delta$ and $\bar h+\delta$, up to a factor polynomial in $\bar p$ at each order in $\lambda$ (Theorem~\ref{thm:2pt} and Corollary~\ref{cor:allorders}). On intermediate states of charge $Q$,
\begin{equation}
\delta=-\frac\lambda2\,Q\,\bar p-\frac{\pi\kappa\lambda^2}{4}\,\bar p^{\,2} .
\end{equation}
For $\bar p=E_R$ these weights satisfy the CFT relations $E_R=\frac{2\pi}L(\bar h+\delta-1)$ and $E_L=\frac{2\pi}L(h+\delta-\frac c{24})$ with the energies on the cylinder. The polynomial factor depends on the choice of operator and is computed through $O(\lambda^2)$ in Proposition~\ref{prop:second}.
\item \emph{Gauge independence.} On the plane, the BRST correlators are equal to seed correlators of the operators obtained by solving the constraints in the unitary gauge, once coincident points are treated with the same prescription (Theorem~\ref{thm:gauge}). On the cylinder, the BRST operators between regular sectors are mapped to operators on the seed Hilbert space, and their products to products (Theorem~\ref{thm:cylred}).
\end{itemize}

The paper is organized as follows. Section~\ref{sec:setup} introduces the coupled theory, its constraints and BRST charge, and the dressed operators. Section~\ref{sec:dressing} proves the closure, covariance and non-triviality of the dressed operators. Section~\ref{sec:cyl} computes the BRST cohomology on the cylinder, and Section~\ref{sec:spectrum} derives from it the energies and the $U(1)$ charges. Section~\ref{sec:2pt} defines the BRST-invariant correlators, computes the two-point function, relates its weights to the spectrum and compares the result with the literature. Sections~\ref{sec:gauge} and~\ref{sec:gaugecyl} prove the equivalence with the unitary gauge on the plane and on the cylinder. Section~\ref{sec:future} lists the questions left open. Appendix~\ref{app:K2} gives the second-order coefficient of the covariant completion, Appendix~\ref{app:boson} solves the constraints in the classical theory and works out the free boson, and Appendix~\ref{app:fourier} collects the Fourier integrals.

\section{Setup}\label{sec:setup}

For $\JTb$ the gauged symmetry $G$ of the Introduction is the left $U(1)$ generated by $J$ together with the right-moving diffeomorphisms. Both are chiral, so in the chiral gauge, where the gauge field is set to zero, the residual gauge symmetry and the ghosts are chiral as well. This section introduces the clocks that gauge these symmetries, the constraints, the BRST charge and the dressed operators; the construction for general current--current deformations will be given in \cite{PartI}. We use two normalizations: the canonical one for the Hamiltonian analysis on the cylinder (Sections~\ref{sec:cyl} and~\ref{sec:spectrum}), and the OPE one for operators and correlators (Sections~\ref{sec:dressing} and~\ref{sec:2pt}--\ref{sec:gaugecyl}).

\subsection{Total theory and constraints (canonical normalization)}\label{sec:canonical}

The seed CFT lives on a two-dimensional spacetime, which we call the worldsheet because the right-moving side of the coupled theory has the structure of a string theory: the right-moving diffeomorphisms are gauged, the clocks $X^\pm$ introduced below play the role of two target-space coordinates, and the critical central charge is reached for a seed with $\bar c=24$. On the left-moving side only a $U(1)$ is gauged, so the coupled theory is not a string theory in the usual sense. The worldsheet has coordinates $(\tau,\sigma)$, with $z=\tau-\sigma$, $\bar z=\tau+\sigma$, $\partial=\frac12(\partial_\tau-\partial_\sigma)$, $\bar\partial=\frac12(\partial_\tau+\partial_\sigma)$, and $\int\equiv\int d\tau\,d\sigma$. A dot and a prime denote $\partial_\tau$ and $\partial_\sigma$.

The seed is a two-dimensional CFT with stress tensor components $T$ and $\bar T$, normalized so that $H=\int d\sigma\,(T+\bar T)$, with central charges $c$ and $\bar c$, and with a holomorphic $U(1)$ current $J$, a Virasoro primary of weight $(1,0)$, with Schwinger term
\begin{equation}\label{eq:JJ}
\{J(\sigma),J(\sigma')\}=\kappa\,\delta'(\sigma-\sigma') .
\end{equation}
Throughout, $\bar c=24$, and $c$ and $\kappa$ are arbitrary. With the mode conventions of Section~\ref{sec:modes}, the current has $[J_m,J_{-m}]=-2\pi\kappa\,m$, so a unitary current has $\kappa<0$ in this orientation. For example, a free boson with action $\frac1{4\pi}\int(\dot\phi^2-\phi'^2)$ has canonical momentum $\dot\phi/2\pi$, and $J=\partial\phi$ has $\kappa=-\pi$.

The theory has two gauge symmetries, the left $U(1)$ and the right-moving diffeomorphisms, and each needs a Stückelberg field. We take a pair $X^\pm$ in which each field is conjugate to the derivatives of the other, with action
\begin{equation}\label{eq:SX}
S_X=\frac1{2\pi\lambda}\int\big(\dot X^+\dot X^--X'^+X'^-\big),
\end{equation}
momenta $\Pi_\pm=\frac{1}{2\pi\lambda}\dot X^\mp$, and brackets
\begin{gather}
\{X^\mp(\sigma),\partial X^\pm(\sigma')\}=\pi\lambda\,\delta(\sigma-\sigma'),\nonumber\\
\{\partial X^+(\sigma),\partial X^-(\sigma')\}=-\pi\lambda\,\delta'(\sigma-\sigma'),\qquad
\{\bar\partial X^+(\sigma),\bar\partial X^-(\sigma')\}=\pi\lambda\,\delta'(\sigma-\sigma'),\label{eq:clockPB}
\end{gather}
while $\{\partial X^\pm,\partial X^\pm\}=\{\bar\partial X^\pm,\bar\partial X^\pm\}=0$ and every $\partial X^\pm$ commutes with every $\bar\partial X^\pm$. The last bracket in \eqref{eq:clockPB} follows from $\bar\partial X^\pm=\pi\lambda\,\Pi_\mp+\frac12X'^\pm$ and $\{X^\pm(\sigma),\Pi_\pm(\sigma')\}=\delta(\sigma-\sigma')$.

The left halves of these clocks gauge $J$ and the right halves gauge right-moving diffeomorphisms. The $U(1)$ gauge field $\bar A$ and the Beltrami differential $\bar\mu$ couple as $\int\bar A\,K+\int\bar\mu\,\bar T_\tot$, and in the chiral gauge $\bar A=\bar\mu=0$ their equations of motion are the constraints
\begin{equation}\label{eq:constraints}
K\equiv J-\frac1{\pi\lambda}\,\partial X^++\alpha\,\partial X^-\approx0,\qquad
\bar T_\tot\equiv\bar T+\frac1{\pi\lambda}\,\bar\partial X^+\bar\partial X^-\approx0,
\end{equation}
with $\{K(\sigma),K(\sigma')\}=(\kappa+2\alpha)\,\delta'(\sigma-\sigma')$, so $K$ is first class if and only if
\begin{equation}\label{eq:alpha}
\alpha=-\frac\kappa2 .
\end{equation}
The term is unique, since each of $\partial X^\pm$ has vanishing bracket with itself and only the cross term can cancel $\kappa$; it is the Wess--Zumino term that makes the anomalous chiral gauge symmetry consistent, with $X^-$ the Wess--Zumino field. $\bar T_\tot$ satisfies the classical Virasoro algebra, $\{K,\bar T_\tot\}=0$, and $K$ is a weight-one density for the left stress tensor, so the constraints are first class and the residual gauge transformations are holomorphic $\epsilon(z)$ and antiholomorphic $\bar\epsilon(\bar z)$.
The left constraint generates $\delta_\epsilon X^-=-\epsilon$ and $\delta_\epsilon X^+=\pi\lambda\alpha\,\epsilon$, and the invariant combination is the relational clock
\begin{equation}\label{eq:Xhat}
\hat X^+\equiv X^++\pi\lambda\alpha\,X^-=X^+-\frac{\pi\kappa\lambda}{2}\,X^- .
\end{equation}
Under right-moving reparametrizations both clocks are scalars, $\delta X^\pm=\bar\epsilon\,\bar\partial X^\pm$, so neither of them is shifted. To obtain a Stückelberg field for this symmetry we expand $X^+$ around the background $\bar z$: after the shift $X^+\to X^++\bar z$ the fluctuation transforms as $\delta X^+=\bar\epsilon+\bar\epsilon\,\bar\partial X^+$, and it can be gauged away. The background is also needed to solve the constraints, because $\bar T_\tot\approx0$ determines $\bar\partial X^-$ in terms of $\bar T$ only where $\bar\partial X^+\neq0$. Since $\pi\lambda\alpha$ is constant, $\hat X^+$ is a Stückelberg field as well.

We quantize with $[\,\cdot\,,\cdot\,]=i\{\,\cdot\,,\cdot\,\}$. Seed states are labelled by eigenstates $|\Phi\rangle$ of $J_0$, $L_0$, $\bar L_0$ on a circle of length $L$:
\begin{equation}\label{eq:seedlabels}
J_0|\Phi\rangle=Q|\Phi\rangle,\qquad
E^{(0)}_L\equiv\frac{2\pi}{L}\Big(h-\frac{c}{24}\Big),\qquad
E^{(0)}_R\equiv\frac{2\pi}{L}\Big(\bar h-\frac{\bar c}{24}\Big)=\frac{2\pi}{L}(\bar h-1),
\end{equation}
where $J_0=\int_0^Ld\sigma\,J$ and $h,\bar h$ are the $L_0,\bar L_0$ eigenvalues.

\subsection{OPE normalization}\label{sec:ope}

The spectrum is computed with commutators on the circle, and the correlators with operator products on the plane. For the latter we use a Euclidean normalization. The Euclidean action of the clocks, $\frac1{2\pi\lambda}\int\partial_aX^+\partial_aX^-$, gives
\begin{equation}\label{eq:OPE}
\partial X^\pm(z)\,X^\mp(w)\sim-\frac{\lambda/2}{z-w},\qquad
\langle X^-(z)X^+(w)\rangle=-\frac\lambda2\log\big(\mu^2|z-w|^2\big),\qquad
\langle X^\pm X^\pm\rangle=0,
\end{equation}
with $\mu$ an arbitrary scale, and the quantum constraints are $2\pi$ times the classical ones. In this normalization the current is $J^{\rm OPE}=2\pi J$, with
\begin{equation}\label{eq:JJope}
J^{\rm OPE}(z)J^{\rm OPE}(w)\sim\frac{k}{(z-w)^2},\qquad k=2\pi\kappa,\qquad \alpha^{\rm OPE}=2\pi\alpha=-\frac k2,\qquad \hat X^+=X^+-\frac{k\lambda}{4}\,X^- .
\end{equation}
Below we drop the superscript and write $J$ for $J^{\rm OPE}$ in Section~\ref{sec:2pt}. The BRST charge contracts the two constraints \eqref{eq:constraints} with their ghosts and adds the ghost term of the Virasoro algebra. It is $Q_B=Q_L+\bar Q$ with
\begin{align}
Q_L&=\oint\dz\,c\,\Big(J-\frac2\lambda\,\partial X^+-\frac k2\,\partial X^-\Big),\label{eq:QLope}\\
\bar Q&=-\frac2\lambda\oint\dzb\,\bar c\,\bar\partial X^-+\oint\dzb\,\bar c\Big(\bar T_\CFT-\frac2\lambda\,\bar\partial X^+\bar\partial X^--\bar b\,\bar\partial\bar c\Big),\label{eq:Qbope}
\end{align}
where $X^+$ is the fluctuation around the background $\bar z$, which produces the first term of $\bar Q$; $(b,c)$ have weights $(1,0)$ and $(0,0)$ and $(\bar b,\bar c)$ are the Virasoro ghosts. The current in $Q_L$ has no double pole with itself, since the level $k$ of $J$ is cancelled by the cross term of $\partial X^+$ and $\partial X^-$, so $Q_L^2=0$. The matter fields in $\bar Q$ have central charge $\bar c+2=26$, so $\bar Q^2=0$; the background does not change this, because the shift of $X^+$ by $\bar z$ preserves the operator products. Finally $\{Q_L,\bar Q\}=0$, because the holomorphic and antiholomorphic currents have no singular terms in their OPE. The left stress tensor
\begin{equation}\label{eq:TL}
T_L=T_\CFT-\frac2\lambda\no{\partial X^+\partial X^-}-\no{b\,\partial c}
\end{equation}
has central charge $c$ and commutes with $Q_B$. A charged seed field $O$ of charge $q$ in this normalization satisfies $[Q_L,O]=q\,c\,O$, and $[Q_L,X^-]=c$, $[Q_L,\hat X^+]=0$.

\subsection{Dressed operators}\label{sec:dressed}

Let $O$ be a primary of weights $(h,\bar h)$ and charge $q$. It is not gauge invariant: the left symmetry rotates it by its charge, and the right one moves the point where it is evaluated. An invariant operator is obtained by evaluating $O$ at the point where a clock takes a given value $\bar z$. The clock must be $\hat X^+$, since $X^+$ is not invariant under the left symmetry. With the charge compensated by $e^{-qX^-}$ and the weight by the Jacobian, the dressed operator is
\begin{equation}\label{eq:dress}
\Odr(z,\bar z)=\Big(\frac{\partial\bar z}{\partial\bar w}\Big)^{-\bar h}e^{-qX^-(z,\bar w)}\,O(z,\bar w),\qquad \bar z=\bar w+\hat X^+(z,\bar w).
\end{equation}
Under the left symmetry the variations of $e^{-qX^-}$ and $O$ cancel, by $[Q_L,X^-]=c$ and $[Q_L,O]=q\,c\,O$, and $\bar w$ does not change. Under the right one $\bar w+\hat X^+$, $X^-$ and $(\partial\bar z/\partial\bar w)^{-\bar h}O$ are scalars, so their values at the point where $\bar w+\hat X^+=\bar z$ are invariant.

The point $\bar w$ in \eqref{eq:dress} depends on the clocks. To treat $\Odr$ as a local operator at $\bar z$ we expand it in the fluctuation $\hat X^+$. We use the notation
\begin{equation}\label{eq:notation}
D\equiv\bar\partial,\quad U\equiv\hat X^+,\quad V\equiv X^-,\quad P\equiv1+DU,\quad \Phi\equiv e^{-qV}O,\quad r\equiv1-\bar h,\quad a\equiv\frac\lambda2,\quad t\equiv-\frac{k\lambda}4,
\end{equation}
with jets $U_i\equiv D^iU$, $V_j\equiv D^jV$. By \eqref{eq:OPE},
\begin{equation}\label{eq:UVprop}
\langle U U\rangle=-2at\,\ell,\qquad \langle U V\rangle=-a\,\ell,\qquad \langle VV\rangle=0,\qquad \ell\equiv\log\big(\mu^2|z_{12}|^2\big).
\end{equation}
For any function $F$ on the worldsheet, let $\mathsf R[F](z,\bar z)\equiv F(z,\bar w_*)$, where $\bar w_*$ solves $\bar w_*+U(z,\bar w_*)=\bar z$; as a local series at $\bar z$,
\begin{equation}\label{eq:R}
\mathsf R[F]=\sum_{n\ge0}\frac{(-U)^n}{n!}\,\mathcal D^nF,\qquad \mathcal D\equiv P^{-1}D ,
\end{equation}
and $\Odr=\mathsf R[P^{-\bar h}\Phi]$.

\section{Quantum closure, covariance and non-triviality of the dressing}\label{sec:dressing}

Observables are classes of the BRST cohomology, so the dressed operator must commute with $Q_L$ and $\bar Q$ after normal ordering. Classically, the dressing \eqref{eq:dress} is invariant under both gauge symmetries, as shown in Section~\ref{sec:dressed}. Quantum mechanically, $\bar Q$ also acts on normal-ordered composites through double contractions, and these spoil the invariance. This section proves the quantum closure of the dressing (Theorem~\ref{thm:closure}), its covariance under target translations of $\hat X^+$ (Theorem~\ref{thm:covariant}), and its non-triviality in the BRST cohomology (Theorem~\ref{thm:nontriv}). The explicit second-order coefficient of the covariant completion is given in Appendix~\ref{app:K2}.

\subsection{Left closure}

We start with $Q_L$, because the condition it imposes can be solved completely. The corrections required by $\bar Q$ are then looked for among the solutions.

\begin{proposition}[Left closure]\label{prop:left-closure}
Let $F$ be a ghost-free normal-ordered operator built from $O$, its right translation descendants $D^jO$, the undifferentiated clocks and their right derivatives. Then $[Q_L,F]=0$ if and only if
\begin{equation}\label{eq:leftmodule}
F=e^{-qV}\sum_{j\ge0}F_j(U_0,U_1,\dots;V_1,V_2,\dots)\,D^jO .
\end{equation}
\end{proposition}

\begin{proof}
The clock part of $Q_L$ is linear in the free fields, so it acts on normal-ordered composites through single contractions only, and $[Q_L,\,\cdot\,]$ is a derivation on them. By \eqref{eq:OPE} the single poles give $[Q_L,V]=c$ and $[Q_L,X^+]=-t\,c$, hence $[Q_L,U]=0$. Since $O$ is a current-algebra primary and $J$ is holomorphic, $J(z)\,D^jO(w)\sim q\,D^jO(w)/(z-w)$, so $[Q_L,D^jO]=q\,c\,D^jO$. Since $Dc=0$, $[Q_L,V_j]=D^jc=0$ for $j\ge1$, and $[Q_L,U_i]=0$. Hence $[Q_L,F]=c\,\big(\partial_{V_0}+q\big)F$ for $F$ linear in the $D^jO$, which vanishes if and only if $F$ depends on $V_0$ through $e^{-qV_0}$.
\end{proof}

The module \eqref{eq:leftmodule} contains $\no{\Odr}$: in $\mathsf R[P^{-\bar h}e^{-qV}O]$ the factor $e^{-qV}$ is evaluated at the relational point, $e^{-qV(\bar w_*)}=e^{-qV_0}\,e^{-q(V(\bar w_*)-V_0)}$, and $V(\bar w_*)-V_0$ is a series in $U$ and the $V_j$ with $j\ge1$.

\subsection{The right charge}

The right charge contains the clock stress tensor $\bar T_X=-\frac2\lambda\no{\bar\partial X^+\bar\partial X^-}$, which is quadratic in the clocks. It acts on a composite through one contraction, as a derivation, and through two contractions, of an $X^+$ and an $X^-$ of the same composite, as a second-order differential operator. We separate the two parts. Operators are written as commutative symbols in the clocks and normal ordered as a whole, clocks and seed fields have no mutual contractions, and $\langle V(z)X^+(w)\rangle=-a\log|z-w|^2$.

\begin{lemma}[Right charge on the module]\label{lem:s}
On the module \eqref{eq:leftmodule}, and on its products with jets of $\bar c$, the action of $\bar Q$ is $s=s_1+s_2$, where the derivation $s_1$ is fixed by
\begin{equation}\label{eq:s1}
s_1U=\bar c\,P,\qquad s_1V=\bar c\,DV,\qquad s_1O=\bar c\,DO+\bar h\,(D\bar c)\,O,\qquad s_1\bar c=\bar c\,D\bar c ,
\end{equation}
and
\begin{equation}\label{eq:s2}
s_2=-a\sum_{i,j\ge0}\frac{i!\,j!}{(i+j+1)!}\,\big(D^{i+j+1}\bar c\big)\big(\partial_{U_i}\partial_{V_j}+t\,\partial_{U_i}\partial_{U_j}\big),
\end{equation}
with the ghost placed to the left. $s_2$ preserves \eqref{eq:leftmodule} and commutes with $D$, and $s_1^2=s_2^2=\{s_1,s_2\}=0$.
\end{lemma}

\begin{proof}
The derivation $s_1$ collects the seed action, the single clock contractions and the ghost action, and gives \eqref{eq:s1}; the first relation contains the Stückelberg shift generated by $-\frac2\lambda\oint\bar c\,\bar\partial X^-$ of \eqref{eq:Qbope}. The operator $s_2$ collects the double contractions of $\bar T_X=-a^{-1}\no{DX^+DX^-}$ with a composite. Since $DX^\pm(\bar z)\,D^iX^\mp(\bar w)\sim-a\,i!/(\bar z-\bar w)^{i+1}$, the double contraction with $D^iX^+$ and $D^jX^-$ has a pole of order $i+j+2$, and the contour integral against $\bar c(\bar z)$ selects $D^{i+j+1}\bar c/(i+j+1)!$. With $\partial_{D^jX^-}=\partial_{V_j}+t\,\partial_{U_j}$ this gives \eqref{eq:s2}. $s_2$ preserves \eqref{eq:leftmodule} and commutes with $D$. $s_1^2=0$ is the nilpotency of the classical BRST differential. $s_2^2=0$ because $s_2$ does not act on the ghosts, the differential operators in \eqref{eq:s2} commute, and the ghost coefficients anticommute. $\{s_1,s_2\}=0$ then follows from $[\bar Q,[\bar Q,\,\cdot\,]]=[\bar Q^2,\,\cdot\,]=0$ on operators without antighosts.
\end{proof}

\subsection{Closure}

The classical invariance of the dressing is $s_1\no{\Odr}=0$, but in general $s_2\no{\Odr}\neq0$. We look for corrections $\mathcal O_m$ with
\begin{equation}\label{eq:descent}
s_1\mathcal O_{m+1}=-s_2\mathcal O_m,\qquad \mathcal O_0=\no{\Odr}.
\end{equation}
At each step the right-hand side is $s_1$-closed, because $s_1$ and $s_2$ anticommute and $s_2^2=0$, and it has ghost number one. The equation can always be solved, because $s_1$ has no cohomology at positive ghost number on the module: $s_1U=\bar c\,P$ with $P$ invertible, so $\bar c$ is paired with the clock. This is Step~4 of the proof below.

\begin{theorem}[Quantum right-sector closure]\label{thm:closure}
Let $O$ be a primary of weights $(h,\bar h)$ and charge $q$. In the space of normal-ordered local operators built from the clocks and the right translation descendants $D^jO$, completed as formal power series in the clock fluctuations, there is a ghost-free operator
\begin{equation}
\mathcal O=\no{\Odr}+\mathcal O_1+\mathcal O_2+\dots,\qquad [Q_L,\mathcal O]=[\bar Q,\mathcal O]=0,
\end{equation}
where $\mathcal O_m$ arises from $m$ double contractions, is of order $\lambda^m$ or higher, contains at least one clock for $m\ge1$, lies in the module \eqref{eq:leftmodule}, and contains finitely many derivatives at each order in the clocks. An explicit first correction is
\begin{equation}\label{eq:O1}
\mathcal O_1(z,\bar z)=-\int\frac{dp}{2\pi}\,e^{ip\bar z}\int d\bar w\,\no{f_p\,B_p},\qquad
f_p\equiv P^re^{\nu Y}\Phi,\quad Y\equiv\bar w+U,\quad \nu\equiv-ip,
\end{equation}
\begin{gather}
B_p=w_p\log P+b_p\,\frac{\Gamma}{P}+d_p\,\frac{\Theta}{P^2},\nonumber\\
w_p=a\,q\,\nu-a\,t\,\nu^2,\qquad b_p=-\frac{ar}2(2t\nu-q),\qquad d_p=-\frac{atr(r-1)}6,\label{eq:Bp}
\end{gather}
with $\Gamma\equiv D\log P$ and $\Theta\equiv D\Gamma-\frac12\Gamma^2$, understood as a local series by expanding $e^{\nu U}$. Its part linear in the clocks is
\begin{equation}\label{eq:O1linmain}
\big(\mathcal O_1\big)_{[1]}=\frac\lambda2\Big[(DU)\Big(q\,DO-\frac{k\lambda}4D^2O\Big)+(D^2U)(\bar h+1)\Big(\frac q2O-\frac{k\lambda}4DO\Big)-\frac{k\lambda}4(D^3U)\frac{\bar h(\bar h+5)}6\,O\Big].
\end{equation}
\end{theorem}

\begin{proof}
We use the notation \eqref{eq:notation}, with $X^+$ the fluctuation around $\bar z$.

\paragraph{Step 1: the dressing as a local series.} At fixed label $\bar z$, the relation $\bar z=\bar w+U(z,\bar w)$ is inverted by Lagrange's formula, $F(\bar w)\,(\partial\bar z/\partial\bar w)^{-1}=\sum_n\frac{(-1)^n}{n!}D^n[U^nF](\bar z)$. With $F=P^r\Phi$ the dressing \eqref{eq:dress} becomes a series of local operators at one point,
\begin{equation}\label{eq:series}
\Odr(z,\bar z)=\sum_{n\ge0}\frac{(-1)^n}{n!}\,D^n\big[U^nP^r\Phi\big](z,\bar z),
\end{equation}
and the corresponding quantum operator is $\no{\Odr}$. It lies in the module \eqref{eq:leftmodule} of Proposition~\ref{prop:left-closure}, and everything below stays in this module, so left closure is preserved.

\paragraph{Step 2: classical closure and the anomaly.} By \eqref{eq:s1}, $s_1P=D(\bar cP)$ and $s_1\Phi=\bar c\,D\Phi+\bar h\,(D\bar c)\Phi$, so $P^{-\bar h}\Phi$ is a scalar, while at fixed label the point $\bar w$ moves by $-\bar c$; the two variations cancel, and $s_1\no{\Odr}=0$. Since $s_2$ commutes with $D$ and each summand of \eqref{eq:series} depends only on $U_0$, $U_1$ and $V_0$,
\begin{multline}\label{eq:anomalyall}
s_2\no{\Odr}=-a\sum_{n\ge0}\frac{(-1)^n}{n!}D^n\Big[\Phi\Big((D\bar c)P^r\big(tn(n-1)U^{n-2}-qnU^{n-1}\big)\\
+\frac r2(D^2\bar c)P^{r-1}\big(2tnU^{n-1}-qU^n\big)+\frac{tr(r-1)}6(D^3\bar c)P^{r-2}U^n\Big)\Big],
\end{multline}
where the outer derivatives also act on the ghosts. A double contraction removes two clocks, so the part without clocks comes from the terms of \eqref{eq:series} quadratic in the clocks,
\begin{multline}
\big(\Odr\big)_{[2]}=\tfrac12q^2V^2O+q\,UV\,DO+q\,U(DV)\,O+\bar h\,q\,(DU)\,V\,O+\Big(\tfrac12\bar h(\bar h+1)(DU)^2+\bar h\,U\,D^2U\Big)O\\
+(\bar h+1)\,U(DU)\,DO+\tfrac12U^2D^2O,
\end{multline}
and is
\begin{equation}\label{eq:anomaly0}
\big(s_2\no{\Odr}\big)_{[0]}=-a\Big[(D\bar c)\big(q\,DO+t\,D^2O\big)+(D^2\bar c)(\bar h+1)\Big(\frac q2O+t\,DO\Big)+(D^3\bar c)\,t\,\frac{\bar h(\bar h+5)}6\,O\Big].
\end{equation}
For $k=0$ it reduces to $-aq\big[(D\bar c)DO+\frac{\bar h+1}2(D^2\bar c)O\big]$, so corrections are needed whenever $q\neq0$; for $q=0$ they start at order $at=-k\lambda^2/8$; for $O=1$ the dressing is $1$ and $s_2$ annihilates it.

\paragraph{Step 3: the first correction.} Write the delta function that selects the relational point in Fourier form. With $Y\equiv\bar w+U$, $\nu\equiv-ip$ and $f_p\equiv P^re^{\nu Y}\Phi$,
\begin{equation}
\Odr(z,\bar z)=\int\frac{dp}{2\pi}\,e^{ip\bar z}\int d\bar w\,f_p(z,\bar w),
\end{equation}
where, after expanding $e^{\nu U}$, each power of $\nu$ becomes a derivative of the delta function, $\int\frac{dp}{2\pi}e^{ip\bar z}\int d\bar w\,\nu^me^{\nu\bar w}G(\bar w)=(-D)^mG(\bar z)$; this reproduces \eqref{eq:series}. The integrand is a right density of weight one under $s_1$, $s_1f_p=D(\bar cf_p)$, and \eqref{eq:s2} gives
\begin{equation}
s_2f_p=f_p\Big(w_p\,D\bar c+b_p\,\frac{D^2\bar c}P+d_p\,\frac{D^3\bar c}{P^2}\Big),
\end{equation}
with $w_p$, $b_p$, $d_p$ as in \eqref{eq:Bp}. With $\Gamma\equiv D\log P$ and $\Theta\equiv D\Gamma-\frac12\Gamma^2$, \eqref{eq:s1} gives
\begin{equation}
s_1\log P=\bar c\,D\log P+D\bar c,\qquad s_1\frac\Gamma P=\bar c\,D\frac\Gamma P+\frac{D^2\bar c}P,\qquad s_1\frac\Theta{P^2}=\bar c\,D\frac\Theta{P^2}+\frac{D^3\bar c}{P^2}.
\end{equation}
Hence $s_1(f_pB_p)=D(\bar cf_pB_p)+s_2f_p$, and the total derivative integrates to zero. The operator \eqref{eq:O1}, understood as a local series in the same way, therefore satisfies $s_1\mathcal O_1=-s_2\no{\Odr}$. It belongs to \eqref{eq:leftmodule}; it has no part without clocks, and its part linear in the clocks is
\begin{equation}\label{eq:O1lin}
\big(\mathcal O_1\big)_{[1]}=a\Big[(DU)\big(q\,DO+t\,D^2O\big)+(D^2U)(\bar h+1)\Big(\frac q2O+t\,DO\Big)+(D^3U)\,t\,\frac{\bar h(\bar h+5)}6\,O\Big],
\end{equation}
which is \eqref{eq:O1linmain}. Since $s_1D^jU=D^j\bar c+\dots$, its variation cancels \eqref{eq:anomaly0}.

\paragraph{Step 4: all orders.} Let $\mathcal D\equiv P^{-1}D$ and $\mathsf R[F]\equiv\sum_n\frac{(-U)^n}{n!}\mathcal D^nF$, as in \eqref{eq:R}. If $F$ is a scalar, $s_1F=\bar c\,DF$, then $s_1(\mathcal DF)=\bar c\,D(\mathcal DF)$, and
\begin{equation}
s_1\mathsf R[F]=\bar cP\sum_{n\ge0}\frac{(-U)^n}{n!}\mathcal D^{n+1}F-\bar cP\sum_{n\ge1}\frac{(-U)^{n-1}}{(n-1)!}\mathcal D^nF=0 :
\end{equation}
$\mathsf R[F]$ is $F$ at the point where the relational clock takes the value of the base point. The variables
\begin{equation}\label{eq:invariants}
I_j\equiv\mathsf R\big[\mathcal D^j(P^{-\bar h}\Phi)\big]\quad(j\ge0),\qquad Z_j\equiv\mathsf R\big[\mathcal D^jV\big]\quad(j\ge1)
\end{equation}
are therefore invariant, and $I_0=\Odr$. Together with $U_i$ and $\eta_i\equiv D^i(\bar cP)$ they replace the jets of $O$, $V$ and $\bar c$. The inverse relations are
\begin{equation}
\mathcal D^j(P^{-\bar h}\Phi)=\sum_{n\ge0}\frac{U^n}{n!}\,I_{j+n},\qquad \mathcal D^jV=\sum_{n\ge0}\frac{U^n}{n!}\,Z_{j+n}\quad(j\ge1),
\end{equation}
since $\sum_{n=0}^m(-1)^{m-n}\binom mn=\delta_{m0}$, and $\eta_i$ is triangular in $D^i\bar c$ with diagonal $P$. The change of variables is invertible in the completion around $P=1$, $U=0$, and preserves \eqref{eq:leftmodule}. By \eqref{eq:s1}, $s_1U_i=\eta_i$, $s_1\eta_i=0$ (since $s_1(\bar cP)=\bar c\,D\bar c\,P-\bar c\,D(\bar cP)=0$) and $s_1I_j=s_1Z_j=0$, so in these variables
\begin{equation}
s_1=\sum_i\eta_i\,\partial_{U_i}.
\end{equation}
With $\rho\equiv\sum_iU_i\,\partial_{\eta_i}$ and $N\equiv\sum_i(U_i\,\partial_{U_i}+\eta_i\,\partial_{\eta_i})$, one has $\{s_1,\rho\}=N$ and $[N,s_1]=0$, so $\mathsf H\equiv\rho N^{-1}$ on positive $N$-degree, and zero on $N=0$, satisfies
\begin{equation}
s_1\mathsf H+\mathsf H s_1=1-\Pi,\qquad \Pi F\equiv F\big|_{U_i=\eta_i=0}\ \text{at fixed }I_j,Z_j .
\end{equation}
An operator of positive ghost number contains some $\eta_i$ and is annihilated by $\Pi$, so the $s_1$-cohomology of the module vanishes at positive ghost number. Expand $\mathcal O=\sum_m\mathcal O_m$, with $\mathcal O_m$ arising from $m$ double contractions and $\mathcal O_0=\no{\Odr}$. Closure, $(s_1+s_2)\mathcal O=0$, is $s_1\mathcal O_{m+1}=-s_2\mathcal O_m$. If it holds up to $m$, then $s_1(s_2\mathcal O_m)=-s_2s_1\mathcal O_m=s_2^2\mathcal O_{m-1}=0$, so $s_2\mathcal O_m$ is $s_1$-closed of ghost number one, and
\begin{equation}
\mathcal O_{m+1}=-\mathsf H\,s_2\,\mathcal O_m
\end{equation}
solves the next equation; for $m=0$, \eqref{eq:O1} is an explicit alternative, and the recursion can be started from it. Each $\mathcal O_m$ is ghost free, lies in \eqref{eq:leftmodule}, contains at least one clock for $m\ge1$ (since $\rho$ inserts a $U_i$), and at fixed order in the clocks contains finitely many derivatives. Since $s_2$ carries a factor $\lambda$ and the change of variables contains no negative powers of $\lambda$, only finitely many $\mathcal O_m$ contribute at each order in $\lambda$.
\end{proof}

The construction is formal: it is a completion in the clock fluctuations around the regular branch $P\neq0$, local order by order. The ghost-free $s_1$-closed operators of the module are the functions of the invariants, $F=\Pi F$, so each $\mathcal O_m$ is defined up to such terms; \eqref{eq:O1} differs from $-\mathsf H\,s_2\mathcal O_0$ by a term of this kind. The homotopy $\mathsf H$ does not commute with the operator $\mathcal C=\partial_{U_0}+D$ of \eqref{eq:covC}, which expresses covariance under target translations of $\hat X^+$. Nevertheless, by Theorem~\ref{thm:covariant}(ii), every choice of $\mathcal O_{m+1}$, and in particular $-\mathsf H\,s_2\mathcal O_m$, is covariant at every order.

The coefficient $w_p$ of $\log P$ is the shift $\delta_\nu$ of the weights in the two-point function of Section~\ref{sec:2pt}. The completion is not unique: at each order one can add ghost-free $s_1$-closed operators of the module, which are functions of the relational invariants \eqref{eq:invariants} and mix $\Odr$ with relational composites of the same charge. Since $\mathcal O_1$ is of order $\lambda$ and starts linear in the clocks, it contributes to correlators only from order $\lambda^2$.

\subsection{Covariance}\label{sec:covariance}

Theorem~\ref{thm:closure} holds at each $\bar z$ separately. To assign a momentum to the operator, as we do in Section~\ref{sec:2pt}, we also need that a translation takes the operator at $\bar z$ to the same operator at another point.

Let $\mathsf T_b$ be the target translation $\hat X^+\to\hat X^++b$, i.e.\ the shift of the zero mode of $X^+$ by $b$ at fixed $X^-$. The clocks enter the action and the constraints only through their derivatives, so $\mathsf T_b$ commutes with $Q_B$. It acts on relational operators as the right-moving translation: the point where $\hat X^+$ takes the value $\bar z$ becomes the point where it takes the value $\bar z-b$. A family of local operators $\mathcal O(z,\bar z)$ is \emph{covariant} if
\begin{equation}\label{eq:cov}
\mathsf T_b\,\mathcal O(z,\bar z)\,\mathsf T_b^{-1}=\mathcal O(z,\bar z-b).
\end{equation}
On local series at $\bar z$, $\mathsf T_b$ acts by $U_0\to U_0+b$ at fixed $U_{i\ge1}$, $V_j$, $D^jO$ and ghost jets, and the shift of the label acts by $e^{-bD}$, so covariance is the linear condition
\begin{equation}\label{eq:covC}
\mathcal C\,\mathcal O=0,\qquad \mathcal C\equiv\partial_{U_0}+D ,
\end{equation}
with $D$ the total derivative, acting also on the ghost jets. Covariance does not exclude the undifferentiated $U_0$ from the local series; $\no{\Odr}$ contains it. For a function $F$ of $U$, its jets and the other fields,
\begin{equation}\label{eq:CRmain}
\mathcal C\,\mathsf R[F]=\mathsf R[\partial_UF],
\end{equation}
where $\partial_U$ acts on the explicit dependence of $F$ on the undifferentiated $U$, and $\mathsf R$ is invertible; both facts are shown in Step~4 of the proof below. Hence a ghost-free operator of the module \eqref{eq:leftmodule} is covariant if and only if it is a relational evaluation $\mathsf R[e^{-qV}F]$ with $F$ a function of $U_{i\ge1}$ and $V_{j\ge1}$, linear in the $D^jO$, and independent of the undifferentiated $U$. In particular $\no{\Odr}$, the relational invariants \eqref{eq:invariants}, every ghost-free $s_1$-closed operator of the module, and $\mathcal O_1$ of \eqref{eq:O1} are covariant. The coefficients of $s_1$ and $s_2$ do not depend on $U_0$ and both commute with $D$, so $\mathcal C$ commutes with $s_1$ and $s_2$, and covariant operators form a subcomplex.

\begin{theorem}[Covariant closure]\label{thm:covariant}
Let $O$, $f_p$, $\nu$ and $B_p$ be as in Theorem~\ref{thm:closure}.
\begin{enumerate}[label=(\roman*)]
\item There is a formal series $K=1+K_1+K_2+\dots$, with $K_1=-B_p$, where $K_m$ is of order $\lambda^m$ or higher, ghost free, a function of the jets $U_{i\ge1}$ only, polynomial in $\nu$, vanishing at $U_{i\ge1}=0$ for $m\ge1$, and with finitely many jets, such that
\begin{equation}\label{eq:covintegrand}
(s_1+s_2)\big(f_pK\big)=D\big(\bar c\,f_pK\big).
\end{equation}
The operator $\mathcal O=\int\frac{dp}{2\pi}e^{ip\bar z}\int d\bar w\,\no{f_pK}$ is therefore closed under $Q_L$ and $\bar Q$, with $\mathcal O_0=\no{\Odr}$ and $\mathcal O_1$ given by \eqref{eq:O1}. Writing $K_m=\sum_\ell\nu^\ell K_{m,\ell}$,
\begin{equation}\label{eq:Omlocal}
\mathcal O_m=\sum_\ell(-D)^\ell\no{\mathsf R\big[P^{-\bar h}\Phi\,K_{m,\ell}\big]},
\end{equation}
and each $\mathcal O_m$ lies in the module \eqref{eq:leftmodule} and is covariant. $K_2$ is given explicitly in Appendix~\ref{app:K2}.
\item If $\mathcal O_0=\no{\Odr},\mathcal O_1,\dots,\mathcal O_m$ are covariant and satisfy $s_1\mathcal O_{k+1}=-s_2\mathcal O_k$ for $k<m$, then every ghost-free solution $\mathcal O_{m+1}$ of $s_1\mathcal O_{m+1}=-s_2\mathcal O_m$ in the module is covariant.
\end{enumerate}
\end{theorem}

\begin{proof}
We also prove \eqref{eq:CRmain} and the characterization of covariant operators given above. We use the notation \eqref{eq:notation}, write $C\equiv\bar c$, place ghosts to the left, and treat operators as Wick symbols normal ordered as a whole. $D$ is the total derivative; on functions with an explicit dependence on the integration variable $\bar w$, such as $Y=\bar w+U$, it includes the explicit derivative.

\paragraph{Step 1: relational variables.} Let $\hat s\equiv s_1-C\,D$ be the action \eqref{eq:s1} with the transport removed. It is an odd derivation, and by \eqref{eq:s1}
\begin{equation}
\hat sU=C,\qquad \hat sC=0,\qquad \hat sV=0,\qquad \hat s\big(P^{-\bar h}\Phi\big)=0,\qquad \hat sP=P\,DC,\qquad \hat sY=0 .
\end{equation}
Since $[s_1,D]=0$ and $[C\,D,D]=-(DC)\,D$, one has $[\hat s,D]=(DC)\,D$, and with $\hat sP^{-1}=-P^{-1}DC$ this gives
\begin{equation}
[\hat s,\mathcal D]=0 .
\end{equation}
For $j\ge1$ define
\begin{equation}
A_j\equiv\mathcal D^jU,\qquad \gamma_j\equiv\mathcal D^jC .
\end{equation}
Then $\hat sA_j=\gamma_j$, $\hat s\gamma_j=0$, $\mathcal DA_j=A_{j+1}$ and $\mathcal D\gamma_j=\gamma_{j+1}$. Explicitly $A_1=U_1/P$, $A_2=U_2/P^3$, $A_3=U_3/P^4-3U_2^2/P^5$, and in general $A_j=U_j/P^{j+1}+\dots$ for $j\ge2$, where the dots contain lower jets; likewise $\gamma_n=D^nC/P^n+\dots$. The changes of variables $U_{i\ge1}\leftrightarrow A_{i\ge1}$ and $D^nC\leftrightarrow\gamma_n$ $(n\ge1)$ are therefore triangular and invertible around $P=1$. In particular $DP=P^3A_2$ and
\begin{equation}\label{eq:Hnl}
D^nC=\sum_{\ell=1}^n\Upsilon_{n\ell}\,\gamma_\ell,\qquad \Upsilon_{11}=P,\qquad \Upsilon_{n+1,\ell}=P\big(\mathcal D\Upsilon_{n\ell}+\Upsilon_{n,\ell-1}\big),
\end{equation}
with $\Upsilon_{n\ell}=0$ outside $1\le\ell\le n$; for example $D^2C=P^3A_2\,\gamma_1+P^2\gamma_2$. Similarly, the jets $V_{j\ge1}$ and $D^jO$ are replaced by the scalars $\mathcal D^jV$ and $\mathcal D^j(P^{-\bar h}\Phi)$, on which $\hat s$ vanishes. On functions of $(A_j,\gamma_j)_{j\ge1}$, $C$, $V$ and these scalars,
\begin{equation}
\hat s=\sum_{j\ge1}\gamma_j\,\frac{\partial}{\partial A_j}.
\end{equation}
With $\tilde\rho\equiv\sum_jA_j\,\partial_{\gamma_j}$ and $\tilde N\equiv\sum_j(A_j\,\partial_{A_j}+\gamma_j\,\partial_{\gamma_j})$, one has $\{\hat s,\tilde\rho\}=\tilde N$ and $[\hat s,\tilde N]=0$, so $\tilde{\mathsf H}\equiv\tilde\rho\,\tilde N^{-1}$ on positive $\tilde N$-degree, and zero on $\tilde N=0$, satisfies
\begin{equation}\label{eq:Htilde}
\hat s\,\tilde{\mathsf H}+\tilde{\mathsf H}\,\hat s=1-\tilde\Pi,\qquad \tilde\Pi F\equiv F\big|_{A_j=\gamma_j=0}\ \text{at fixed }C,\ V\text{ and scalars}.
\end{equation}

\paragraph{Step 2: conjugation by the density.} Let $K$ be a function of the jets $U_{i\ge1}$ and of the ghost jets $D^nC$ with $n\ge1$, polynomial in $\nu$. Since $\hat sU_i$ and $\hat sD^nC$ contain only $D^kC$ with $k\ge1$, $\hat s$ preserves this class. Since $s_1f_p=D(Cf_p)$,
\begin{equation}\label{eq:s1fK}
s_1(f_pK)=D(Cf_pK)+f_p\,\hat sK .
\end{equation}
Since $K$ does not depend on $V$, in \eqref{eq:s2} $\partial_{V_j}$ acts only on $e^{-qV}$ and gives $-q\,\delta_{j0}$, and $\partial_{U_0}$ acts only on $e^{\nu Y}$ and gives $\nu$. Hence $s_2(f_pK)=f_p\,\mathsf A_\nu K$, with
\begin{equation}\label{eq:Anu}
\mathsf A_\nu K=P^{-r}\Big[a\,q\sum_{i\ge0}\frac{D^{i+1}C}{i+1}\,\mathsf d_i-a\,t\sum_{i,j\ge0}\frac{i!\,j!}{(i+j+1)!}\,D^{i+j+1}C\;\mathsf d_i\mathsf d_j\Big]\big(P^rK\big),
\end{equation}
with $\mathsf d_0\equiv\nu$ and $\mathsf d_i\equiv\partial_{U_i}$ for $i\ge1$,
where the derivatives act at fixed $D^nC$. Every term of $\mathsf A_\nu K$ contains a ghost jet $D^nC$ with $n\ge1$. Since $s_2(CF)=-C\,s_2F$ and $[s_2,D]=0$, one has $s_2D(Cf_pK)=-D(Cf_p\mathsf A_\nu K)$, and $\{s_1,s_2\}=0$, $s_2^2=0$ applied to $f_pK$ give
\begin{equation}
\{\hat s,\mathsf A_\nu\}=0,\qquad \mathsf A_\nu^2=0 .
\end{equation}

\paragraph{Step 3: the recursion.} By \eqref{eq:s1fK}, \eqref{eq:covintegrand} holds if
\begin{equation}
(\hat s+\mathsf A_\nu)K=0,\qquad\text{i.e.}\qquad \hat sK_{m+1}=-\mathsf A_\nu K_m,\quad K_0=1 .
\end{equation}
Set
\begin{equation}\label{eq:Krec}
K_{m+1}=-\tilde{\mathsf H}\,\mathsf A_\nu K_m .
\end{equation}
The source is $\hat s$-closed: for $m=0$ because $\hat s1=0$, and for $m\ge1$ because $\hat s\mathsf A_\nu K_m=-\mathsf A_\nu\hat sK_m=\mathsf A_\nu^2K_{m-1}=0$. By \eqref{eq:Hnl} it lies in the ideal generated by the $\gamma_j$, so $\tilde\Pi$ annihilates it, and by \eqref{eq:Htilde} $\hat sK_{m+1}=-\mathsf A_\nu K_m$. Each step adds a factor $a$, at most two powers of $\nu$ and finitely many jets; $K_m$ is ghost free, a function of the $A_j$ only, polynomial in $\nu$, and vanishes at $A=0$ for $m\ge1$. For $m=0$, the terms $(i,j)=(0,0),(0,1),(1,0),(1,1)$ of the quadratic sum and $i=0,1$ of the linear one give
\begin{equation}
\mathsf A_\nu1=w_p\,DC+b_p\,\frac{D^2C}P+d_p\,\frac{D^3C}{P^2},
\end{equation}
with the coefficients of \eqref{eq:Bp}. Since $\hat s\log P=DC$, $\hat s\Gamma=(DC)\Gamma+D^2C$ and $\hat s\Theta=2(DC)\Theta+D^3C$, one has $\hat sB_p=\mathsf A_\nu1$. $B_p$ is ghost free, so $\tilde{\mathsf H}B_p=0$, and it vanishes at $A=0$, so $K_1=-\tilde{\mathsf H}\hat sB_p=-B_p$. This is \eqref{eq:O1}.

\paragraph{Step 4: local form and covariance.} For any $F$, the relational evaluation has the representations
\begin{equation}\label{eq:Rforms}
\mathsf R[F](\bar z)=\int d\bar w\,P(\bar w)\,\delta\big(\bar z-Y(\bar w)\big)F(\bar w)=\sum_{n\ge0}\frac{(-1)^n}{n!}D^n\big[U^nPF\big](\bar z)=\sum_{n\ge0}\frac{(-U)^n}{n!}\,\mathcal D^nF(\bar z),
\end{equation}
the second by expanding the delta function. Since $f_p=e^{\nu Y}P\,(P^{-\bar h}\Phi)$ and $\int\frac{dp}{2\pi}e^{ip\bar z}e^{-ipY}\nu^\ell=(-\partial_{\bar z})^\ell\delta(\bar z-Y)$, the operator $\int\frac{dp}{2\pi}e^{ip\bar z}\int d\bar w\,\no{f_pK_m}$ is \eqref{eq:Omlocal}, a finite sum in $\ell$. The total derivative in \eqref{eq:covintegrand} integrates to zero, so $(s_1+s_2)\sum_m\mathcal O_m=0$, and the $\mathcal O_m$ lie in the module because $V$ enters only through $\Phi$. Differentiating the last series in \eqref{eq:Rforms}, with $D\frac{(-U)^n}{n!}=-\frac{(-U)^{n-1}}{(n-1)!}(P-1)$ and $D\mathcal D^n=P\mathcal D^{n+1}$, gives
\begin{equation}
D\,\mathsf R[F]=\mathsf R[\mathcal DF].
\end{equation}
Since $\partial_{U_0}$ commutes with $D$ and $P$, $\partial_{U_0}\mathsf R[F]=-\mathsf R[\mathcal DF]+\mathsf R[\partial_UF]$, where $\partial_U$ acts on the explicit dependence of $F$ on the undifferentiated $U$. Hence
\begin{equation}\label{eq:CR}
\mathcal C\,\mathsf R[F]=\mathsf R[\partial_UF],
\end{equation}
which is \eqref{eq:CRmain}. $\mathsf R[F]$ is $F$ composed with the inverse of $Y$, so $\mathsf R$ is invertible, with
\begin{equation}
\mathsf R^{-1}[G]=G\circ Y=\sum_{n\ge0}\frac{U^n}{n!}\,D^nG ,
\end{equation}
equivalently, by $D\mathsf R[F]=\mathsf R[\mathcal DF]$, the inverse relations in the proof of Theorem~\ref{thm:closure}. Both $\mathsf R$ and $\mathsf R^{-1}$ are multiplicative. By \eqref{eq:CR} an operator $G$ is covariant if and only if $\mathsf R^{-1}[G]$ is independent of the undifferentiated $U$; for a ghost-free operator of the module, $\mathsf R^{-1}[G]=e^{-qV}F$, which gives the characterization stated before the theorem. Since $P^{-\bar h}\Phi K_{m,\ell}$ has no explicit $U$ and $\mathcal C$ commutes with $D$, $\mathcal C\mathcal O_m=0$. This proves part (i).

\paragraph{Step 5: every primitive is covariant.} By the same computation, using $s_1=\hat s+CD$, $[\hat s,\mathcal D]=0$ and $s_1U=CP$, the transport terms cancel in the last series of \eqref{eq:Rforms} and
\begin{equation}
s_1\,\mathsf R[F]=\mathsf R[\hat sF]
\end{equation}
for $F$ of either parity. Let $\mathcal O_0,\dots,\mathcal O_m$ be as in part (ii), and $\omega\equiv-s_2\mathcal O_m$. It is covariant, since $\mathcal C$ commutes with $s_2$, $s_1$-closed, of ghost number one, and by \eqref{eq:s2} every term contains a ghost jet $D^nC$ with $n\ge1$ at the base point. Since $\mathsf R^{-1}$ is multiplicative and $\mathsf R^{-1}[D^nC]=\sum_k\frac{U^k}{k!}D^{k+n}C$ contains only positive derivatives of $C$, $F_\omega\equiv\mathsf R^{-1}[\omega]$ lies in the ideal generated by the $D^nC$ with $n\ge1$, which by \eqref{eq:Hnl} is the ideal generated by the $\gamma_j$. By covariance $F_\omega$ has no explicit $U$, so it is a function of $A_j$, $\gamma_j$, $V$ and the scalars, and $\hat sF_\omega=\mathsf R^{-1}[s_1\omega]=0$. Since $\tilde\Pi F_\omega=0$, \eqref{eq:Htilde} gives $\hat s\,\tilde{\mathsf H}F_\omega=F_\omega$, so
\begin{equation}
s_1\,\mathsf R\big[\tilde{\mathsf H}F_\omega\big]=\omega .
\end{equation}
$\mathsf R[\tilde{\mathsf H}F_\omega]$ is ghost free, since $F_\omega$ has ghost number one and lies in the ideal of the $\gamma_j$, it lies in the module, and it is covariant, since $\tilde{\mathsf H}F_\omega$ has no explicit $U$. Two ghost-free primitives of $\omega$ in the module differ by a ghost-free $s_1$-closed operator of the module, which is a function of the invariants \eqref{eq:invariants} and is covariant. Hence every primitive is covariant, which proves part (ii).
\end{proof}

The proof of part (ii) uses that the sources contain no undifferentiated ghost. The covariant subcomplex has non-trivial cohomology at ghost number one: covariant operators are $\mathsf R[F]$ with $F$ independent of the undifferentiated $U$, on which $s_1$ acts as $\hat s$, the Koszul differential in $(A_j,\gamma_j)$ with $C$, $V$ and the scalars inert, so by \eqref{eq:Htilde} its classes at ghost number one are $\mathsf R[C\,F]$ with $F$ a function of $V$ and the scalars. For example $s_1\mathsf R[U\,P^{-\bar h}\Phi]=\mathsf R[C\,P^{-\bar h}\Phi]$ is covariant and closed, but it has no covariant primitive, since the image of $\hat s$ lies in the ideal of the $\gamma_j$; the primitive $\mathsf R[UP^{-\bar h}\Phi]$ is not covariant, $\mathcal C\,\mathsf R[UP^{-\bar h}\Phi]=\Odr$ by \eqref{eq:CR}. The operators $s_2\mathcal O_m$ lie in the ideal of the $\gamma_j$ and have no component along these classes.

By induction from $\mathcal O_0=\no{\Odr}$, part (ii) implies that every closed completion as in Theorem~\ref{thm:closure} is covariant; in particular so is the completion $\mathcal O_{m+1}=-\mathsf H\,s_2\,\mathcal O_m$ constructed by the homotopy in the proof of Theorem~\ref{thm:closure}, at every order.

\subsection{Non-triviality}

A closed operator that is also exact has vanishing correlators with closed operators (Proposition~\ref{prop:decoupling}), so it remains to check that $\mathcal O$ is not exact.

\begin{theorem}[Non-triviality]\label{thm:nontriv}
Let $O\neq0$ and let $\mathcal O$ be a closed completion as in Theorem~\ref{thm:closure}. Then $\mathcal O$ is not exact for $Q_L+\bar Q$ in the complex of local operators about the regular clock background, formal in the free clock and ghost fields, which contains both antighosts and allows primitives with a pole of finite order in $a=\lambda/2$. Hence $[\mathcal O]\neq0$ in ghost number zero.
\end{theorem}

The complex includes the primitives written with the original antighosts $b$ and $\bar b$, which have a pole of order one in $a$ in the rescaled variables of the proof. The statement concerns the cohomology of $Q_L+\bar Q$ itself; in particular it excludes a right primitive that is itself left-closed, which would make $\mathcal O$ exact for the sum of the charges. Its proof uses $Q_B^2=0$ on operators that contain antighosts, hence $\alpha=-k/2$ and $\bar c=24$.

\begin{proof}
We use the OPE normalization and the notation \eqref{eq:notation}, with $C\equiv\bar c$ and $t=a\alpha^{\rm OPE}=-\frac{k\lambda}4$, and rescale the antighosts,
\begin{equation}
B_L\equiv a\,b,\qquad B_R\equiv a\,\bar b,\qquad s_\tot\equiv\big[Q_L+\bar Q,\,\cdot\,\big\},
\end{equation}
where the bracket is graded.

\paragraph{Step 1: the complex.} The independent local variables are $U$, $V$ and their pure left and right derivatives (mixed derivatives vanish by the free equations of the clocks), the jets $\partial^rc$, $D^rC$, $\partial^rB_L$, $D^rB_R$ ($Dc=\partial C=DB_L=\partial B_R=0$), and the seed operators, which enter as coefficients, with the seed null relations imposed. Operators are Wick symbols, completed in the number of free clock and ghost factors, with finitely many jets in each homogeneous coefficient, and with coefficients that are formal Laurent series in $a$ with a finite lower bound.

\paragraph{Step 2: the charges.} With $X^+=U-tV$, \eqref{eq:QLope} and \eqref{eq:Qbope} become
\begin{align}
Q_L&=\oint\dz\;c\,\Big(J+\frac{-\partial U+2t\,\partial V}{a}\Big),\\
\bar Q&=\oint\dzb\;\Big[C\,\bar T+\frac1a\Big(-C\no{P\,DV}+t\,C\no{(DV)^2}-\no{C\,B_R\,DC}\Big)\Big],
\end{align}
where the $1$ in $P=1+DU$ comes from the background $X^+_{\rm full}=\bar z+X^+$. All free contractions carry at least one power of $a$:
\begin{equation}
B_L(z)\,c(w)\sim\frac{a}{z-w},\qquad B_R(\bar z)\,C(\bar w)\sim\frac{a}{\bar z-\bar w},\qquad \langle X^-(z)X^+(w)\rangle=-a\log|z-w|^2 .
\end{equation}
Every contribution of a term with an explicit $a^{-1}$ uses at least one such contraction, and double free contractions start at order $a$. The action of $c\,J+C\,\bar T$ on seed fields is given by the exact seed OPEs, and its terms with a free contraction start at order $a$. Hence
\begin{equation}
s_\tot=d_0+O(a),
\end{equation}
with only non-negative powers of $a$, and $s_\tot^2=0$ gives $d_0^2=0$.

\paragraph{Step 3: the leading differential.} At $a=0$, $t=0$, and the single contractions give
\begin{gather}
d_0V=c+C\,DV,\qquad d_0U=C\,P,\qquad d_0c=0,\qquad d_0C=C\,DC,\label{eq:d0a}\\
d_0B_L=-\partial U,\qquad d_0B_R=-P\,DV+2(DC)\,B_R+C\,DB_R .\label{eq:d0b}
\end{gather}
In $d_0B_L$ the seed term $aJ$ of $[Q_L,B_L]=aK$ drops out at this order, and likewise the term $a\bar T$ in $d_0B_R$. The ghost terms of $d_0B_R$ come from the OPE of $-a^{-1}\no{C\,B_R\,DC}$ with $B_R$: the simple pole gives $-B_R\,DC$ and the double pole $D(C\,B_R)$, with sum $2(DC)B_R+C\,DB_R$. On a seed primary, $d_0O=q\,c\,O+C\,DO+\bar h\,(DC)\,O$, and similarly on its descendants: every $d_0$-variation of a seed field contains a ghost.

\paragraph{Step 4: degree and homotopy.} Assign degree one to each free factor, i.e.\ to each clock, ghost or antighost and to each of its derivatives, and degree zero to the seed operators. Write $d_0=\delta+\Delta$, where $\delta$ preserves the degree and $\Delta$ raises it by at least one; $\Delta$ contains the non-linear terms of \eqref{eq:d0a}--\eqref{eq:d0b} and the action on seed fields. At order $a^0$ the action on the free sector is by single contractions and extends to Wick symbols by the graded Leibniz rule, so $\delta$ is a derivation, fixed by
\begin{equation}
\delta V=c,\qquad \delta U=C,\qquad \delta B_L=-\partial U,\qquad \delta B_R=-DV,\qquad \delta c=\delta C=0,
\end{equation}
commuting with $\partial$ and $D$ and vanishing on seed coefficients. The free generators fall into the pairs $(A,\delta A)$, with $r\ge0$:
\begin{equation}
\big(\partial^rV,\ \partial^rc\big),\qquad \big(D^rU,\ D^rC\big),\qquad \big(\partial^rB_L,\ -\partial^{r+1}U\big),\qquad \big(D^rB_R,\ -D^{r+1}V\big).
\end{equation}
Every free generator appears exactly once, and the second entries are $\delta$-closed; for the last two pairs this uses $\partial C=0$ and $Dc=0$. Define the graded derivation $\mathsf h$ by $\mathsf h(\delta A)=A$ and $\mathsf h A=0$ on each pair, and $\mathsf h=0$ on seed coefficients. Then $\delta\mathsf h+\mathsf h\delta$ is an even derivation equal to the identity on every free generator, hence the counting operator of free factors:
\begin{equation}
\delta\mathsf h+\mathsf h\delta=N .
\end{equation}
If a homogeneous $F_n$ of degree $n>0$ satisfies $\delta F_n=0$, then $F_n=\delta(\mathsf h F_n/n)$.

\paragraph{Step 5: two properties of $d_0$.} (a) $H^{-1}(d_0)=0$. Let $F$ be $d_0$-closed of ghost number $-1$. Every term contains an antighost, since seed coefficients have ghost number zero, so its lowest-degree component $F_n$ has $n>0$. At lowest degree $d_0F=0$ gives $\delta F_n=0$, and $F-d_0(\mathsf h F_n/n)$ is $d_0$-closed and starts at degree $n+1$. The iteration converges in the completion and gives $F=d_0G$, with $G$ of ghost number $-2$.

(b) $\pi\,d_0=0$, where $\pi$ is the projection onto degree zero: $\delta$ vanishes on degree zero and preserves every positive degree, while $\Delta$ raises the degree.

\paragraph{Step 6: the dressing at $a=0$.} By \eqref{eq:series}, the $n=0$ term of $\no{\Odr}$ is $\no{P^r\Phi}$, whose degree-zero part is $O$; for $n\ge1$ the terms contain at least $n$ clock factors, since differentiation preserves the degree. The corrections $\mathcal O_m$, $m\ge1$, are regular in $a$ and start at order $a$: each contains at least one $s_2$, which carries a factor $a$, and the homotopy uses the regular inverse of $P$ and no inverse power of $a$. Hence
\begin{equation}\label{eq:piO}
\pi\big(\mathcal O|_{a=0}\big)=O .
\end{equation}

\paragraph{Step 7: non-exactness.} Suppose first that $\mathcal O=s_\tot R$, with $R$ of ghost number $-1$ and regular in $a$. At order $a^0$, $\mathcal O|_{a=0}=d_0R_0$. Applying $\pi$, the right-hand side vanishes by (b), while the left-hand side is $O$ by \eqref{eq:piO}, a contradiction since $O\neq0$.

Suppose next that $R=a^{-m}R_{-m}+a^{-m+1}R_{-m+1}+\dots$ with $m>0$. The coefficient of $a^{-m}$ in $s_\tot R=\mathcal O$ is $d_0R_{-m}=0$, since $\mathcal O$ is regular. By (a), $R_{-m}=d_0G_{-m}$ with $G_{-m}$ of ghost number $-2$. Then $R'\equiv R-s_\tot\big(a^{-m}G_{-m}\big)$ satisfies $s_\tot R'=\mathcal O$ by nilpotency, and its term of order $a^{-m}$ vanishes. After finitely many steps one obtains a regular primitive, which is excluded.
\end{proof}

The argument uses only the regularity of $\mathcal O$ in $a$ and its degree-zero part at $a=0$, so it applies to every closed completion of Theorem~\ref{thm:closure}. The primitives written with $b=B_L/a$ and $\bar b=B_R/a$ have poles of finite order and are covered.

\section{The cylinder}\label{sec:cyl}

We now compute the physical states of the deformed theory. We put the coupled theory on a circle of length $L$, where the spectrum can be compared with the known one. The physical states are the BRST cohomology on the space of the seed, the clocks and the ghosts. The oscillators of the clocks and ghosts drop out of it, and the constraints on their zero modes fix the energies. The result is Theorem~\ref{thm:cyl}.

\subsection{The sector}\label{sec:sector}

The constraints do not fix how the clocks wind around the circle, so we first have to say which winding describes the deformed theory. The worldsheet is the cylinder $\sigma\sim\sigma+L$. The clocks take values in $\mathbb R$ and can be twisted:
\begin{equation}\label{eq:twist}
X^\pm(\tau,\sigma+L)=X^\pm(\tau,\sigma)+w^\pm .
\end{equation}
On shell $X^\pm=x^\pm+p^\pm_L\,z+p^\pm_R\,\bar z+(\text{oscillators})$, and the twists and the momenta conjugate to the zero modes are
\begin{equation}\label{eq:zeromodes}
w^\pm=L\big(p^\pm_R-p^\pm_L\big),\qquad P_\pm\equiv\int_0^Ld\sigma\,\Pi_\pm=\frac{L}{2\pi\lambda}\big(p^\mp_L+p^\mp_R\big),\qquad [x^\pm,P_\pm]=i .
\end{equation}

The sector is fixed by the periodicity of the deformed theory. Under $\sigma\to\sigma+L$, $(z,\bar z)\to(z-L,\bar z+L)$, $X^-\to X^-+w^-$ and $\hat X^+\to\hat X^++\hat w^+$, with $\hat w^+=w^+-\frac{\pi\kappa\lambda}2w^-$. For a periodic seed field $O$ of charge $Q_O$, the relational operator $\Odr(z,\hat u)$ of \eqref{eq:dress}, built from $O$ at the point where $\hat X^+=\hat u$ and multiplied by the charge compensator, which in the canonical normalization is $e^{iQ_OX^-}$ (Section~\ref{sec:match}), therefore satisfies
\begin{equation}\label{eq:periodicity}
\Odr(z-L,\hat u+\hat w^+)=e^{iQ_Ow^-}\,\Odr(z,\hat u).
\end{equation}
The deformed theory on a circle of length $L$, with periodic boundary conditions for charged fields, requires
\begin{equation}\label{eq:sector}
w^+=L,\qquad w^-=0 .
\end{equation}
This is the background of Section~\ref{sec:canonical} on the circle: $X^+=\bar z=\tau+\sigma$ winds once, and the fluctuations are periodic. A nonzero $w^-$ gives the deformed theory with a $U(1)$-twisted boundary condition (Section~\ref{sec:future}). In the sector \eqref{eq:sector},
\begin{equation}\label{eq:pLR}
p^+_L=\frac{\pi\lambda}{L}P_--\frac12,\qquad p^+_R=\frac{\pi\lambda}{L}P_-+\frac12,\qquad p^-_L=p^-_R=\frac{\pi\lambda}{L}P_+ .
\end{equation}
The zero modes of the relational clock are $\hat p^+_{L,R}\equiv p^+_{L,R}-\frac{\pi\kappa\lambda}{2}p^-_{L,R}$.

\subsection{Modes}\label{sec:modes}

To compute the cohomology we expand the constraints in modes. Left-moving fields are expanded in $e^{-2\pi inz/L}$ and right-moving ones in $e^{-2\pi in\bar z/L}$, so that positive modes are annihilation operators:
\begin{gather}
J=\frac1L\sum_nJ_n\,e^{-2\pi inz/L},\qquad \partial X^\pm=\frac1L\sum_na^\pm_n\,e^{-2\pi inz/L},\qquad \bar\partial X^\pm=\frac1L\sum_n\bar a^\pm_n\,e^{-2\pi in\bar z/L},\nonumber\\
c=\sum_nc_n\,e^{-2\pi inz/L},\qquad b=\frac1L\sum_nb_n\,e^{-2\pi inz/L},\qquad
\bar T=\frac{2\pi}{L^2}\sum_n\Big(\bar L_n-\frac{\bar c}{24}\delta_{n,0}\Big)e^{-2\pi in\bar z/L},
\end{gather}
and similarly for $T$, with $L_n$. From \eqref{eq:JJ} and \eqref{eq:clockPB},
\begin{gather}
[J_m,J_n]=-2\pi\kappa\,m\,\delta_{m+n,0},\qquad [a^+_m,a^-_n]=[\bar a^+_m,\bar a^-_n]=2\pi^2\lambda\,m\,\delta_{m+n,0},\nonumber\\
\{c_m,b_n\}=\{\bar c_m,\bar b_n\}=\delta_{m+n,0},\label{eq:modes}
\end{gather}
all other commutators of oscillators vanish, and the zero modes are
\begin{equation}
J_0=Q,\qquad a^\pm_0=Lp^\pm_L,\qquad \bar a^\pm_0=Lp^\pm_R .
\end{equation}
The clock stress tensors $T_X=\frac1{\pi\lambda}\partial X^+\partial X^-$ and $\bar T_X=\frac1{\pi\lambda}\bar\partial X^+\bar\partial X^-$ have Virasoro modes
\begin{equation}\label{eq:LX}
L^X_n=\frac1{2\pi^2\lambda}\sum_m\no{a^+_{n-m}a^-_m},\qquad \bar L^X_n=\frac1{2\pi^2\lambda}\sum_m\no{\bar a^+_{n-m}\bar a^-_m},
\end{equation}
with central charge $2$; the background enters $\bar L^X_n$ through $\bar a^+_0=Lp^+_R$.

\subsection{BRST charge}\label{sec:Qcyl}

The BRST charge is $Q_B=Q_L+\bar Q$, with
\begin{equation}\label{eq:QL}
Q_L=\int_0^Ld\sigma\,c\,K=\sum_nc_{-n}K_n,\qquad K_n=J_n-\frac1{\pi\lambda}\,a^+_n+\alpha\,a^-_n,
\end{equation}
and $\bar Q$ the Virasoro BRST charge of the matter modes $\bar L^{\rm m}_n=\bar L^\CFT_n+\bar L^X_n$,
\begin{equation}\label{eq:Qb}
\bar Q=\sum_n\bar c_n\,\bar L^{\rm m}_{-n}+\sum_{m,n}\frac{m-n}2\no{\bar c_m\bar c_n\bar b_{-m-n}}-\bar c_0 .
\end{equation}
The following properties are used.
\begin{enumerate}[label=(\alph*)]
\item $[K_m,K_n]=-2\pi(\kappa+2\alpha)\,m\,\delta_{m+n,0}=0$ by \eqref{eq:alpha}, so $Q_L^2=0$.
\item $\bar Q^2=0$, since the matter central charge is $\bar c+2=26$.
\item $\{Q_L,\bar Q\}=0$: the two act on different oscillators, and on the zero modes only through $p^\pm_L$ and $p^\pm_R$, which are functions of the commuting operators $P_\pm$.
\item $Q_B$ contains $P_\pm$ but not $x^\pm$, so $[Q_B,P_\pm]=0$.
\item $\{Q_B,b_0\}=K_0$ and $\{Q_B,\bar b_0\}=\bar L^\tot_0\equiv\bar L^{\rm m}_0+\bar L^{\rm gh}_0$, with
\begin{gather}
K_0=Q-P_-+\frac{L}{2\pi\lambda}-\frac{\pi\kappa\lambda}{2}\,P_+,\label{eq:K0}\\
\frac{2\pi}{L}\,\bar L^\tot_0=E^{(0)}_R+\frac{\pi\lambda}{L}\,P_+\Big(P_-+\frac{L}{2\pi\lambda}\Big)+\frac{2\pi}{L}\,\bar N\label{eq:Lb0}
\end{gather}
on states $|\Phi\rangle\otimes|\text{osc}\rangle\otimes|P_+,P_-\rangle\otimes|\!\downarrow\rangle_R$, where $\bar N$ is the level of the right-moving clock and ghost oscillators. In \eqref{eq:Lb0}, $\bar L^{\rm gh}_0|\!\downarrow\rangle_R=-|\!\downarrow\rangle_R$ combines with $\bar L^\CFT_0$ into $\frac{L}{2\pi}E^{(0)}_R$, because $\bar c=24$, and $\frac{2\pi}L\bar L^X_0=\frac{L}{\pi\lambda}p^+_Rp^-_R+\frac{2\pi}{L}\bar N^X$ was evaluated with \eqref{eq:pLR}.
\end{enumerate}
The left energy operator is
\begin{equation}\label{eq:EL}
\frac{2\pi}{L}\Big(L^\tot_0-\frac{c}{24}\Big)=E^{(0)}_L+\frac{L}{\pi\lambda}\,p^+_Lp^-_L+\frac{2\pi}{L}\big(N^X+N^{bc}\big)
\end{equation}
on the same states, where $L^\tot_0=L^\CFT_0+L^X_0+L^{bc}_0$; the Casimir energies of the clocks ($c=2$) and of the weight-$(1,0)$ ghosts ($c=-2$) cancel, and $L^{bc}_0$ vanishes on the ghost vacuum.

The ghost vacua satisfy $b_n|\!\downarrow\rangle_L=0$ for $n\ge0$, $c_n|\!\downarrow\rangle_L=0$ for $n\ge1$, and the same for $(\bar b,\bar c)$. Since $[Q_B,P_\pm]=0$, the total space decomposes as a direct integral $\int^\oplus dP_+\,dP_-\,\mathcal H_P$, with
\begin{equation}\label{eq:CP}
\mathcal H_P=\mathcal H_\CFT\otimes\mathcal F(a^\pm_{n\neq0})\otimes\mathcal F(\bar a^\pm_{n\neq0})\otimes\mathcal F(b,c)\otimes\mathcal F(\bar b,\bar c),
\end{equation}
and $Q_B$ acts fiberwise as $Q_{B,P}$.

The ghost zero modes double the cohomology: on states with $K_0=0$, every class appears once with $|\!\downarrow\rangle_L$ and once with $c_0|\!\downarrow\rangle_L$, and both describe the same physical state. The condition $b_0\psi=0$ keeps one of them. By (e), $Q_B$ preserves this condition only if $K_0\psi=0$ is imposed too. The same holds on the right with $\bar b_0$ and $\bar L^\tot_0$. We therefore use the relative complex of each fiber, $\mathcal C_P=\{\psi\in\mathcal H_P:\ b_0\psi=\bar b_0\psi=0,\ K_0\psi=\bar L^\tot_0\psi=0\}$, and write $\Hrel(Q_B)\equiv\bigoplus_P\Hrel(Q_{B,P})$.

\subsection{The theorem}

In the theorem, the energy $E_R$ generates translations of the relational coordinate (Section~\ref{sec:energies}), $\mathcal Q$ is the charge of the chiral current of the deformed theory, and $\Delta_\Phi$ is the discriminant of the quadratic equation for $E_R$.

\begin{theorem}[BRST cohomology on the cylinder]\label{thm:cyl}
Let the seed be a CFT with $\bar c=24$, a holomorphic weight-$(1,0)$ primary current with Schwinger coefficient $\kappa$, and discrete spectrum with $J_0$, $L_0$, $\bar L_0$ diagonal; let $\alpha=-\kappa/2$, and consider the sector \eqref{eq:sector}. Define
\begin{equation}\label{eq:defs}
E_R\equiv-P_+,\qquad \mathcal Q\equiv\int_0^Ld\sigma\,\big(J-\kappa\,\partial X^-\big),\qquad
\Delta_\Phi\equiv(L+\pi\lambda Q)^2+2\pi^2\kappa\lambda^2L\,E^{(0)}_R .
\end{equation}
\begin{enumerate}[label=(\roman*)]
\item $\Hrel(Q_B)$ is concentrated at the ghost number of $|\!\downarrow\rangle_L\otimes|\!\downarrow\rangle_R$.
\item Each seed eigenstate $|\Phi\rangle$ with $\Delta_\Phi>0$ gives exactly two physical states $|\Phi,\pm\rangle$, with
\begin{equation}\label{eq:ERpm}
E_R^{\pm}=\frac{\pm\sqrt{\Delta_\Phi}-(L+\pi\lambda Q)}{\pi^2\kappa\lambda^2},\qquad L\,\hat p^+_R=\pm\sqrt{\Delta_\Phi} ;
\end{equation}
a seed eigenstate with $\Delta_\Phi<0$ gives none.
\item On the subspace $\hat p^+_R>0$, which is preserved by $Q_B$ and by the operators in (iv), $\Hrel(Q_B)\cong\mathcal H_\CFT^{\Delta>0}$ through $|\Phi\rangle\mapsto|\Phi,+\rangle$, and the physical inner product is the seed inner product times $1/\hat p^+_R$. The energy $E_R^+$ is the branch that tends to $E^{(0)}_R$ as $\lambda\to0$.
\item On $|\Phi,\pm\rangle$ the BRST-invariant operators take the values
\begin{gather}
E_R=-P_+,\qquad E_L=E^{(0)}_L-E^{(0)}_R+E_R,\qquad J_0=Q,\nonumber\\
\mathcal Q=Q+\pi\kappa\lambda\,E_R,\qquad P_--\frac{L}{2\pi\lambda}=Q+\frac{\pi\kappa\lambda}{2}\,E_R=\frac{Q+\mathcal Q}{2}.\label{eq:values}
\end{gather}
\end{enumerate}
\end{theorem}

Both square-root branches of the spectrum are discussed in \cite{AharonyEtAl2019JTbar}. Here the two states differ in the orientation of the relational clock, which is the sign of $\hat p^+_R$. Only the state $|\Phi,+\rangle$ is connected to the seed at $\lambda=0$, and it is the one we use from Section~\ref{sec:spectrum} on. For $\kappa\to0$ the second branch moves to infinity and $E_R^+\to LE^{(0)}_R/(L+\pi\lambda Q)$.

\subsection{Proof}\label{sec:proof}

The zero modes and the oscillators are treated separately. Step~1 reduces the problem to fixed momenta. Steps~2 and~3 show that the clock and ghost oscillators cancel in the left and in the right sector, and Step~4 combines the two. Step~5 solves the conditions on the zero modes, which give the energies. Steps~6 and~7 give the inner product and the charges.

\paragraph{Step 1: zero modes.} On $\mathcal H_P$ the zero modes \eqref{eq:pLR} are numbers. If a closed $\psi\in\mathcal H_P$ with $b_0\psi=\bar b_0\psi=0$ has $K_0\psi=k_0\psi$ with $k_0\neq0$, then $\psi=Q_B(b_0\psi)/k_0$, and similarly for $\bar L^\tot_0$. Hence $\Hrel(Q_{B,P})$ vanishes unless $(P_+,P_-)$ solves $K_0=\bar L^\tot_0=0$, and at such $P$ it is the cohomology of
\begin{equation}
Q^{\rm osc}_L+\hat{\bar Q},\qquad Q^{\rm osc}_L\equiv\sum_{n\neq0}c_{-n}K_n ,
\end{equation}
on $\mathcal C_P$, where $\hat{\bar Q}$ is \eqref{eq:Qb} with the terms containing $\bar c_0$ or $\bar b_0$ removed.

\paragraph{Step 2: left sector.} Define
\begin{equation}\label{eq:S}
S\equiv\frac1{2\pi}\sum_{n\neq0}\frac1n\,J_{-n}\,a^-_n,\qquad U_S\equiv e^S .
\end{equation}
Since $X^-_{L}=\sum_{n\neq0}\frac{i\,a^-_n}{2\pi n}e^{-2\pi inz/L}+\dots$, one has $S=-i\int_0^Ld\sigma\,J\,X^-_{L,\rm osc}$: $U_S$ is the $U(1)$ rotation of the seed by the oscillator part of the left-moving half of the Stückelberg field. From \eqref{eq:modes}, for $m\neq0$,
\begin{equation}
[S,J_m]=\kappa\,a^-_m,\qquad [S,a^+_m]=\pi\lambda\,J_m,\qquad [S,a^-_m]=0 ,
\end{equation}
and the series for $U_S(\cdot)U_S^{-1}$ terminate at second order:
\begin{equation}\label{eq:conj}
U_SK_mU_S^{-1}=-\frac1{\pi\lambda}\,a^+_m,\qquad U_S\big(J_m-\kappa\,a^-_m\big)U_S^{-1}=J_m,\qquad U_Sa^-_mU_S^{-1}=a^-_m\qquad(m\neq0).
\end{equation}
In the first relation the terms in $J_m$ cancel identically, and the terms in $a^-_m$ cancel because $\alpha=-\kappa/2$. $S$ involves no zero modes and no ghosts, so $U_S$ commutes with $K_0$, the ghosts and all right-moving operators. It is unitary, since $S^\dagger=-S$, and it is a finite sum on each eigenspace of the oscillator level, since $S$ raises $N_{a^-}-N_{a^+}$ by one. Therefore
\begin{equation}\label{eq:QLconj}
d_L\equiv U_S\,Q^{\rm osc}_L\,U_S^{-1}=-\frac1{\pi\lambda}\sum_{n\neq0}c_{-n}\,a^+_n ,
\end{equation}
which acts only on $\mathcal F(a^\pm)\otimes\mathcal F(b,c)$. With
\begin{equation}
R_L\equiv-\sum_{n\neq0}\frac1{2\pi|n|}\,a^-_{-n}\,b_n ,
\end{equation}
\eqref{eq:modes} gives
\begin{equation}
\{d_L,R_L\}=\sum_{n\neq0}\Big(\frac{n}{|n|}\,c_{-n}b_n+\frac1{2\pi^2\lambda|n|}\,a^-_{-n}a^+_n\Big)=N_L ,
\end{equation}
where $N_L$ is the total number of $a^\pm$, $b$ and $c$ oscillators (the constants from reordering the terms with $n<0$ cancel between the ghosts and the clocks). Since $d_L^2=0$, $N_L=\{d_L,R_L\}$ commutes with $d_L$, so the complex decomposes into eigenspaces of $N_L$ preserved by $d_L$. If $d_L\psi=0$ and $N_L\psi=N\psi$ with $N\neq0$, then $\psi=\frac1N\{d_L,R_L\}\psi=d_L\big(R_L\psi/N\big)$ is exact. The states with $N_L=0$ are annihilated by $d_L$, and they are not exact, because $d_L$ preserves $N_L$ and vanishes on the eigenspace $N_L=0$. Hence $H(d_L)=\mathcal H_\CFT\otimes|0\rangle_a\otimes|0\rangle_{bc}$, and since $U_S$ conjugates $Q^{\rm osc}_L$ into $d_L$,
\begin{equation}\label{eq:HL}
H\big(Q^{\rm osc}_L\big)=U_S^{-1}\big(\mathcal H_\CFT\otimes|0\rangle_a\otimes|0\rangle_{bc}\big)
\end{equation}
for every value of the zero modes and every $\kappa$.

\paragraph{Step 3: right sector.} Assign to the oscillators with $n\neq0$ the degrees
\begin{equation}
\deg\bar a^+_n=\deg\bar c_n=+1,\qquad \deg\bar a^-_n=\deg\bar b_n=-1 ,
\end{equation}
and degree zero to the zero modes and to the seed. By \eqref{eq:LX} and \eqref{eq:Qb}, $\hat{\bar Q}=d_0+d_1+d_2$ with $\deg d_j=j$:
\begin{equation}
d_0=\frac{Lp^+_R}{2\pi^2\lambda}\sum_{n\neq0}\bar c_{-n}\,\bar a^-_n,\qquad d_2=\frac{Lp^-_R}{2\pi^2\lambda}\sum_{n\neq0}\bar c_{-n}\,\bar a^+_n ,
\end{equation}
where $d_0$ comes from the terms $\bar a^+_0\bar a^-_n$ of $\bar L^X_n$, and $d_1$ contains $\bar c_{-n}\bar L^\CFT_n$, the clock terms with two oscillators and the ghost terms. On the relative complex $\hat{\bar Q}^2=0$, which gives $d_0^2=0$, $\{d_0,d_1\}=0$, $d_1^2+\{d_0,d_2\}=0$ and $\{d_1,d_2\}=d_2^2=0$. For $p^+_R\neq0$, let
\begin{equation}
R_R\equiv\frac1{Lp^+_R}\sum_{n\neq0}\frac1{|n|}\,\bar a^+_{-n}\,\bar b_n .
\end{equation}
Then $\{d_0,R_R\}=\bar N$, the total number of $\bar a^\pm$, $\bar b$, $\bar c$ oscillators, by the same computation as in Step~2. Hence $H(d_0)=\bar{\mathcal H}_\CFT\otimes|0\rangle_{\bar a}\otimes|0\rangle_{\bar b\bar c}$, concentrated in degree zero. On each eigenspace of the total right level, which commutes with $\hat{\bar Q}$, the degree is bounded. Let $\psi=\sum_{j\ge j_0}\psi_j$ be $\hat{\bar Q}$-closed, with $\psi_j$ of degree $j$. Its lowest component is $d_0$-closed; if $j_0\neq0$ it is $d_0$-exact, $\psi_{j_0}=d_0\chi$, and $\psi-\hat{\bar Q}\chi$ has lowest degree $j_0+1$. Repeating, every closed state is cohomologous to one whose lowest component has degree zero, and is exact if this component is $d_0$-exact. Conversely, every $d_0$-closed $\psi_0$ of degree zero extends to a closed $\psi=\psi_0+\psi_1+\psi_2+\dots$ by solving
\begin{equation}\label{eq:extension}
d_0\psi_j=-d_1\psi_{j-1}-d_2\psi_{j-2}\qquad(j\ge1),
\end{equation}
whose right-hand side is $d_0$-closed by the relations above and has degree $j\ge1$, where $H(d_0)=0$; the extension terminates because the degree is bounded. Hence $H(\hat{\bar Q})\cong H(d_0)$. If $p^+_R=0$ but $p^-_R\neq0$, the same argument holds with the roles of $\bar a^+$ and $\bar a^-$ exchanged. This is the no-ghost theorem \cite{Goddard:1972iy,Kato:1982im,Frenkel:1986dg} with the right-moving seed, of central charge $24$, in the role of the transverse sector and $\bar\partial X^+$ in the role of the light-cone direction.

\paragraph{Step 4: assembly.} $U_S$ commutes with $\hat{\bar Q}$. On each summand $\mathcal H_i\otimes\bar{\mathcal H}_{\bar j}$ of the seed, $U_S(Q^{\rm osc}_L+\hat{\bar Q})U_S^{-1}$ is the sum of anticommuting differentials acting on different tensor factors, and the Künneth theorem gives one copy of $\mathcal H_\CFT$ at each solution $P$ of the zero-mode conditions, with representatives
\begin{equation}\label{eq:reps}
|\Phi\rangle_{\rm phys}=U_S^{-1}\big(\psi_0+\psi_1+\psi_2+\dots\big),\qquad \psi_0=|\Phi\rangle\otimes|0\rangle_{\rm osc}\otimes|P_+,P_-\rangle\otimes|\!\downarrow\rangle_L\otimes|\!\downarrow\rangle_R .
\end{equation}
This proves (i).

\paragraph{Step 5: zero-mode conditions.} The zero-mode parts of $K_0$ and $\bar L^\tot_0$ are the same on all components of \eqref{eq:reps}, and on $\psi_0$, where $\bar N=0$ and the seed contributes $Q$ and $E^{(0)}_R$, \eqref{eq:K0} and \eqref{eq:Lb0} give, with $E_R=-P_+$,
\begin{equation}\label{eq:zm}
P_--\frac{L}{2\pi\lambda}=Q+\frac{\pi\kappa\lambda}{2}\,E_R,\qquad E^{(0)}_R=p^+_R\,E_R=E_R\Big(1+\frac{\pi\lambda}{L}\Big(P_--\frac{L}{2\pi\lambda}\Big)\Big).
\end{equation}
Eliminating $P_-$,
\begin{equation}\label{eq:quadratic}
\frac{\pi^2\kappa\lambda^2}{2}\,E_R^2+(L+\pi\lambda Q)\,E_R-L\,E^{(0)}_R=0 .
\end{equation}
Using the first relation in \eqref{eq:zm}, the zero modes of the relational clock are
\begin{equation}\label{eq:phat}
L\hat p^+_L=\pi\lambda\,\mathcal Q,\qquad L\hat p^+_R=L+\pi\lambda\,\mathcal Q,\qquad \mathcal Q=Q-\kappa\,Lp^-_L=Q+\pi\kappa\lambda\,E_R ,
\end{equation}
and on the two roots of \eqref{eq:quadratic}, $L+\pi\lambda\mathcal Q=\pm\sqrt{\Delta_\Phi}$. The Jacobian of the zero-mode conditions is
\begin{equation}\label{eq:FP}
\det\frac{\partial\big(K_0,\frac{2\pi}{L}\bar L^\tot_0\big)}{\partial(P_+,P_-)}=\hat p^+_R ,
\end{equation}
which is also the Faddeev--Popov determinant of the zero-mode gauge $x^\pm=$ const. The solutions are real if and only if $\Delta_\Phi\ge0$, and distinct and non-degenerate if and only if $\Delta_\Phi>0$. If $p^+_R=p^-_R=0$, then $E_R=0$ by \eqref{eq:pLR} and $\hat p^+_R=0$; hence on $\Delta_\Phi>0$ at least one of $p^\pm_R$ is nonzero and Step~3 applies. This proves (ii).

On the branch with the upper sign, $\hat p^+_R>0$, $p^+_R=1+O(\lambda)$ and $E_R=LE^{(0)}_R/(L+\pi\lambda Q)+O(\lambda^2)$: the state is a perturbation of the background. On the other branch, $\hat p^+_R<0$, $p^+_L=-1+O(\lambda)$ and $E_R=-2(L+\pi\lambda Q)/(\pi^2\kappa\lambda^2)+O(1)$: the background is $X^+\simeq-z$, which also winds once, and the relational clock reverses orientation. Since $\hat p^+_R$ is a function of $P_\pm$, it commutes with $Q_B$ and with the operators in (iv), which therefore preserve the subspace $\hat p^+_R>0$.

\paragraph{Step 6: inner product.} $U_S$ is unitary. The components $\psi_{j\ge1}$ in \eqref{eq:reps} have degree $j\ge1$, and the Fock inner product pairs $\bar a^\pm_n$ with $\bar a^\mp_{-n}$ and $\bar c_n$ with $\bar b_{-n}$, so it is nonzero only between components of opposite degree; hence the oscillator part of the norm of \eqref{eq:reps} is $\langle\Phi|\Phi'\rangle$. With the standard insertion of the ghost zero modes $c_0\bar c_0$, the zero-mode states are plane waves in $x^\pm$; averaging over the zero-mode gauge orbits generated by $K_0$ and $\bar L^\tot_0$ gives the factor $1/|\hat p^+_R|$ by \eqref{eq:FP}. The physical inner product is therefore positive on the branch $\hat p^+_R>0$, which proves (iii).

\paragraph{Step 7: generators.} $E_R$, $J_0$ and $P_-$ commute with $Q_B$ by (d) and by $[K_m,J_0]=0$. The current $J-\kappa\,\partial X^-$ commutes with $Q_L$, since $[K_m,J_n-\kappa a^-_n]=\big(-2\pi\kappa+\frac{\kappa}{\pi\lambda}\,2\pi^2\lambda\big)m\,\delta_{m+n,0}=0$, and with $\bar Q$, since $\partial X^-$ is holomorphic and a right scalar. Their values follow from \eqref{eq:zm} and \eqref{eq:phat}. $L^\tot_0$ commutes with $Q_B$, since the left BRST current $cK$ has weight one ($J$ and $\partial X^\pm$ are weight-one primaries and $c$ has weight zero) and $\bar Q$ contains only right movers, and it commutes with $S$, which has level zero, so \eqref{eq:EL} on $\psi_0$ gives $E_L=E^{(0)}_L+\frac{L}{\pi\lambda}p^+_Lp^-_L=E^{(0)}_L-p^+_LE_R$, and by \eqref{eq:zm} and $p^+_R-p^+_L=1$ this is $E^{(0)}_L-E^{(0)}_R+E_R$. This proves (iv). \hfill$\square$

\section{Spectrum and charges}\label{sec:spectrum}

Theorem~\ref{thm:cyl} gives the values of the BRST-invariant operators on the physical states. In this section we identify them with the energies and $U(1)$ charges of the deformed theory, compare the spectrum with the known one, and compare the BRST result with the reduction in which the constraints are solved.

\subsection{Energies}\label{sec:energies}

The deformed right-moving energy is the generator of translations of the relational coordinate $\hat u$. A target translation $x^+\to x^++b$ shifts $\hat X^+$ by $b$, so a relational operator $\Odr(z,\hat u)$, evaluated where $\hat X^+=\hat u$, goes to $\Odr(z,\hat u-b)$; with $[x^+,P_+]=i$ this identifies $E_R=-P_+$. The deformed left-moving energy is the generator of translations of $z$ at fixed $\hat u$; by the relational definition, a worldsheet translation $z\to z+a$ maps $\Odr(z,\hat u)$ to $\Odr(z+a,\hat u)$, so it is $\frac{2\pi}{L}(L^\tot_0-\frac c{24})$. By Theorem~\ref{thm:cyl}, on the branch $\hat p^+_R>0$,
\begin{equation}\label{eq:spectrum}
E_R=\frac{\sqrt{(L+\pi\lambda Q)^2+2\pi^2\kappa\lambda^2L\,E^{(0)}_R}-(L+\pi\lambda Q)}{\pi^2\kappa\lambda^2},\qquad E_L-E_R=E^{(0)}_L-E^{(0)}_R .
\end{equation}
For a unitary seed, $\kappa<0$, and
\begin{equation}
E_R=\frac{(L+\pi\lambda Q)-\sqrt{(L+\pi\lambda Q)^2-2\pi^2|\kappa|\lambda^2L\,E^{(0)}_R}}{\pi^2|\kappa|\lambda^2} .
\end{equation}
The seed states with $E^{(0)}_R>(L+\pi\lambda Q)^2/(2\pi^2|\kappa|\lambda^2L)$ have no physical counterpart.

This is the $\JTb$ spectrum of \cite{Guica:2017lia,Chakraborty:2018vja,AharonyEtAl2019JTbar}. In the conventions of \cite{Guica:2019corr} it is written as
\[
\Big(R-\mu q-\frac{k_{\rm lit}\,\mu^2}{8\pi}E_R\Big)E_R=R\,E^{(0)}_R ,
\]
which is \eqref{eq:quadratic} with $R=L$, $q=Q$, $\mu=-\pi\lambda$ and $k_{\rm lit}=-4\pi\kappa$. Equivalently, by \eqref{eq:zm},
\begin{equation}\label{eq:circumference}
E_R\,\big(L+\pi\lambda\,Q_\lambda\big)=L\,E^{(0)}_R,\qquad Q_\lambda\equiv\frac{Q+\mathcal Q}{2}=P_--\frac{L}{2\pi\lambda},
\end{equation}
where $L+\pi\lambda Q_\lambda=Lp^+_R=\int_0^Ld\sigma\,\bar\partial X^+$.

In Section~\ref{sec:2pt} the same data appear as the weights of an operator of momentum $\bar p$. To compare the two we write the energies as those of a CFT with weights that depend on the energy: \eqref{eq:quadratic} and \eqref{eq:values} read
\begin{equation}\label{eq:hpcyl}
E_R=\frac{2\pi}{L}\big(\bar h_{E_R}-1\big),\qquad E_L=\frac{2\pi}{L}\Big(h_{E_R}-\frac{c}{24}\Big),\qquad
h_{\bar p}-h=\bar h_{\bar p}-\bar h=\delta_{\rm cyl}(\bar p)\equiv-\frac{\lambda}{2}\,Q\,\bar p-\frac{\pi\kappa\lambda^2}{4}\,\bar p^2 .
\end{equation}

\subsection{$U(1)$ charges}\label{sec:charges}

For $\kappa\neq0$ the seed current is not gauge invariant, so the charge of the seed and the charge of the deformed current are different. Three BRST-invariant $U(1)$ charges act on the physical states:

\begin{center}
\begin{tabular}{lll}
\toprule
Generator & Action & Value on $|\Phi,\pm\rangle$\\
\midrule
$J_0=\int J$ & $\delta x^-=\epsilon$, $\delta x^+=\frac{\pi\kappa\lambda}{2}\epsilon$ (so $\delta\hat X^+=0$) & $Q$\\
$\mathcal Q=\int(J-\kappa\,\partial X^-)$ & charge of a gauge-invariant holomorphic current & $Q+\pi\kappa\lambda\,E_R$\\
$P_--\frac{L}{2\pi\lambda}$ & $\delta x^-=\epsilon$ & $Q+\frac{\pi\kappa\lambda}{2}\,E_R$\\
\bottomrule
\end{tabular}
\end{center}

On physical states $J_0=\frac{L}{\pi\lambda}p^+_L-\alpha Lp^-_L=P_-+\frac{\pi\kappa\lambda}{2}P_+-\frac{L}{2\pi\lambda}$, which generates the target translation of $X^-$ at fixed $\hat X^+$: on a relational operator it acts as a pure $U(1)$ rotation, and its value is the undeformed seed charge. $\mathcal Q$ is the charge of the local, holomorphic, gauge-invariant current $J-\kappa\,\partial X^-$, the chiral current of the deformed theory. $P_-$ generates target translations of $X^-$ alone, which by \eqref{eq:Xhat} also translate $\hat u$ by $-\frac{\pi\kappa\lambda}2\epsilon$; its value, up to the constant $\frac L{2\pi\lambda}$, is the charge $Q_\lambda$ of \eqref{eq:circumference}. Its shift is half of the shift of $\mathcal Q$, because $Q_\lambda=\frac12(Q+\mathcal Q)$. For the free boson the relation $\mathcal Q-Q=\pi\kappa\lambda E_R$ can be checked on the classical solutions of Appendix~\ref{app:momwind}.

\subsection{Unitary gauge on the cylinder}\label{sec:unitary}

The deformed theory can also be defined by solving the constraints before quantizing. We compare its spectrum with that of the BRST cohomology. On the plane the constraints are solved in the gauge $\partial X^-=0$, $\bar\partial X^+=1$; Appendix~\ref{app:solving} does this for the classical theory and Section~\ref{sec:unitarystatement} for the quantum one. This gauge is not reachable on the cylinder: $p^-_L=-\frac{\pi\lambda}{L}E_R$ cannot be changed by a periodic $\epsilon(z)$, and the zero mode $p^+_R$ is invariant under the reparametrizations of the circle and fixed by \eqref{eq:zm}. The cylinder gauge removes only the oscillators,
\begin{equation}\label{eq:cylgauge}
\partial X^-=p^-_L,\qquad \bar\partial X^+=p^+_R,\qquad x^\pm\ \text{fixed},
\end{equation}
with Faddeev--Popov determinant \eqref{eq:FP} for the zero modes. The constraints \eqref{eq:constraints} become
\begin{equation}
\partial X^+=\pi\lambda\big(J+\alpha\,p^-_L\big),\qquad \bar\partial X^-=-\frac{\pi\lambda}{p^+_R}\,\bar T ,
\end{equation}
whose zero modes are \eqref{eq:zm}. The reduced phase space is the phase space of the seed, the deformed energies are functions of the commuting operators $J_0$ and $\bar L_0$, and the reduced Hilbert space $\mathcal H_{\rm red}$ is $\mathcal H_\CFT$ with the spectrum \eqref{eq:spectrum} and the charges of Section~\ref{sec:charges}. Hence:

\begin{corollary}[Gauge independence of the spectrum]\label{cor:red}
There is an isomorphism $\iota:\Hrel(Q_B)\big|_{\hat p^+_R>0}\to\mathcal H_{\rm red}$ that preserves $E_L$, $E_R$, $J_0$, $\mathcal Q$ and $P_-$, and the inner product up to the normalization $1/\hat p^+_R$.
\end{corollary}

In this gauge the relational coordinate is
\begin{equation}\label{eq:uhatcyl}
\hat u=\hat x^++g(\bar z)+\pi\lambda\,\tilde\Phi(z),\qquad g(\bar z)=p^+_R\,\bar z-\frac{\pi^2\lambda^2\alpha}{p^+_R}\int^{\bar z}\bar T,\qquad \tilde\Phi'=J-\kappa\,p^-_L=J+\frac{\pi\kappa\lambda}{L}E_R ,
\end{equation}
which for $p^+_R=1$, $p^-_L=0$ is the relational coordinate on the plane (Section~\ref{sec:unitarystatement}). Using $E^{(0)}_R=p^+_RE_R$, the monodromies are
\begin{equation}
g(\bar z+L)-g(\bar z)=L+\pi\lambda\,\mathcal Q,\qquad \pi\lambda\big(\tilde\Phi(z-L)-\tilde\Phi(z)\big)=-\pi\lambda\,\mathcal Q ,
\end{equation}
so $\hat u$ is periodic with period $L$: the twisted periodicity of the local map is carried by the clock zero modes $p^-_L$ and $p^+_R$, which are fixed by the zero-mode constraints, and the deformed theory lives on the untwisted circle.

\subsection{Free boson}\label{sec:boson}

The two branches of Theorem~\ref{thm:cyl} can be seen in the classical theory of a free boson. Take $J=\partial\phi$, with $\kappa=-\pi$, and $\phi=\phi_L(z)+\phi_R(\bar z)$ on shell. Solving the constraints gives the coordinate $\bar u=\bar z+\pi\lambda\,\phi_L(z)$, and the seed field in this coordinate, $\psi(z,\bar u)=\phi_L(z)+\phi_R\big(\bar u-\pi\lambda\,\phi_L(z)\big)$, solves the equations of motion of
\begin{equation}\label{eq:Lboson}
\mathcal L_\lambda=\frac1\pi\,\frac{\partial_z\psi\,\partial_{\bar u}\psi}{1-\pi\lambda\,\partial_{\bar u}\psi} ,
\end{equation}
which is the $\JTb$-deformed free boson \cite{Guica:2017lia,Aguilera-Damia:2019tpe} (Appendix~\ref{app:Lboson}). At fixed momentum and winding it has two classical solutions, which coincide with the two branches of Theorem~\ref{thm:cyl}, including $E_L$ and the chiral charge $\mathcal Q$ (Appendix~\ref{app:momwind}). The branch $\hat p^+_R>0$ is the one with $1-\pi\lambda\,\partial_{\bar u}\psi>0$, on the same side of the singularity of \eqref{eq:Lboson} as $\lambda=0$; for $\Delta_\Phi<0$ the classical solutions are complex.

\section{Correlators and the two-point function}\label{sec:2pt}

Sections~\ref{sec:cyl} and~\ref{sec:spectrum} gave the energies. We now compute correlators on the plane of the operators of Section~\ref{sec:dressing}. Section~\ref{sec:corrfun} defines a BRST-invariant correlation functional. In momentum space for $\bar z$ (Section~\ref{sec:momentum}) the left symmetries fix the dependence on $z$ (Section~\ref{sec:left}), and free-field contractions give the rest (Section~\ref{sec:2ptthm}). Sections~\ref{sec:second} and~\ref{sec:position} give explicit expressions. Section~\ref{sec:match} relates the weights to the spectrum, and Section~\ref{sec:literature} compares the results with the literature. We use the OPE normalization of Section~\ref{sec:ope} and the notation \eqref{eq:notation}--\eqref{eq:R}.

\subsection{The correlation functional}\label{sec:corrfun}

The quantum theory of Sections~\ref{sec:setup}--\ref{sec:dressing} is the larger theory with its gauge field set to zero: the Lagrange multipliers of $K$ and $\bar T_\tot$ vanish, the seed is undeformed, the clocks are free, and the residual gauge symmetries are chiral, $\epsilon(z)$ and $\bar\epsilon(\bar z)$, with ghosts $(b,c)$ and $(\bar b,\bar c)$. We call this the \emph{chiral gauge}. The correlators of this section are defined in it.

Correlators must depend only on BRST classes, so the out-state must be annihilated by $Q_B$. The $SL(2)$-invariant vacuum is not: the term of $\bar Q$ produced by the background, the first one in \eqref{eq:Qbope}, leaves a contribution at infinity. We therefore have to construct the out-state.

We use the mode expansions $c(z)=\sum_nc_nz^{-n}$, $\bar c(\bar z)=\sum_n\bar c_n\bar z^{-n+1}$ and $D V(\bar z)=\sum_m\alpha^-_m\bar z^{-m-1}$, $DX^+(\bar z)=\sum_m\alpha^+_m\bar z^{-m-1}$. In the SL(2)-invariant vacuum $\langle0|\bar c_n=0$ for $n\le-2$ and $\langle0|c_n=0$ for $n\le-1$. Since $\langle X^-X^+\rangle\neq0$ and $\langle X^\pm X^\pm\rangle=0$, $\alpha^-_0$ generates shifts of the zero mode $x^+$ and $\alpha^+_0$ generates shifts of $x^-$. On the sphere $c$ has the zero mode $c_0$ and $\bar c$ has the three zero modes $\bar c_1,\bar c_0,\bar c_{-1}$, conjugate to $\bar L_{-1},\bar L_0,\bar L_1$.

The background $\bar\partial X^+_{\rm full}=1$ is regular at $0$ and grows at $\infty$. Under the residual transformations $\delta X^+_{\rm full}=\bar\epsilon\,\bar\partial X^+_{\rm full}$ with $\bar\epsilon\in\{1,\bar z,\bar z^2\}$, $\bar\epsilon=1$ shifts $x^+$, which is compensated by a translation of the labels, while $\bar\epsilon=\bar z,\bar z^2$ change the behaviour of $X^+_{\rm full}$ at $\infty$. The condition $\bar\partial X^+_{\rm full}\to1$ at $\infty$ therefore fixes dilatations and special conformal transformations, and $x^+$ fixes translations; the ghost zero modes are saturated at $\infty$, where the background is sourced.

\begin{definition}[Correlators]\label{def:corr}
For local operators $\mathcal A_i$ of any ghost content,
\begin{equation}\label{eq:corrdef}
\big\langle\mathcal A_1\cdots\mathcal A_n\big\rangle\equiv\langle\Omega|\,\mathrm R\{\mathcal A_1\cdots\mathcal A_n\}\,|0\rangle,\qquad
\langle\Omega|\equiv\langle x^+{=}0|\otimes\int dx^-\,\langle x^-|\otimes\langle0|\,c_0\,\bar c_{-1}\bar c_0\bar c_1 ,
\end{equation}
where $\mathrm R$ is radial ordering, $|0\rangle$ is the Fock vacuum of the fluctuations, ghosts and seed with $\alpha^\pm_0|0\rangle=0$, and $\langle0|c_0\bar c_{-1}\bar c_0\bar c_1|0\rangle=1$. Up to normalization, $\langle\Omega|$ is the insertion of $c\cdot\frac12\bar c\,\bar\partial\bar c\,\bar\partial^2\bar c$ at $\infty$, with the zero mode of $X^+$ fixed and that of $X^-$ integrated. We write $\langle\Omega_{x^-}|$ for the same state before the integration over $x^-$.
\end{definition}

An operator is \emph{admissible} if, at each order in $\lambda$, it is a finite sum of terms polynomial in $x^\pm$ times $e^{-qx^-}$ with $q\in i\mathbb R$. The dressed operators and their completions are admissible.

\begin{proposition}[Decoupling]\label{prop:decoupling}
\begin{enumerate}[label=(\roman*)]
\item $Q_B|0\rangle=0$, $\langle\Omega|Q_B=0$ and $\langle\Omega_{x^-}|\bar Q=0$.
\item For $Q_B$-closed $\mathcal O_2,\dots,\mathcal O_n$ and admissible $\Lambda$, $\big\langle[Q_B,\Lambda\}\,\mathcal O_2\cdots\mathcal O_n\big\rangle=0$. For $\bar Q$ the same holds at fixed $x^-$ when the $\mathcal O_i$ are $\bar Q$-closed.
\item For a radially ordered product $\mathcal X$ of separated $\bar Q$-closed operators, $\langle\Omega_{x^-}|\,\alpha^-_0\,\mathcal X\,|0\rangle=0$.
\item For ghost-free insertions the ghost factor is $1$, the zero mode of $X^+$ is not integrated, and the integral over $x^-$ imposes conservation of the charges $q$.
\end{enumerate}
\end{proposition}

\begin{proof}
(i) Write $\bar Q=\sum_n\bar c_n\,\bar L^{\rm m}_{-n}+\bar Q_{\rm gh}$. Here $\bar L^{\rm m}_{-n}$ contains the seed part, the linear term $-a^{-1}\alpha^-_{1-n}$ coming from $-\frac2\lambda\oint\bar c\,\bar\partial X^-$, and the clock part $-a^{-1}\sum_j\no{\alpha^+_{-n-j}\alpha^-_j}$. For $n\le-2$ the term vanishes on the out-state because $\langle0|\bar c_n=0$; for $n=-1,0,1$ because $\bar c_n$ already appears in it. For $n\ge2$ every term of $\bar L^{\rm m}_{-n}$ contains a mode of negative mode number that can be placed against the out-vacuum: the seed modes, the linear term, of mode number $1-n\le-1$, and the normal-ordered clock terms, whose mode numbers add up to $-n<0$; when the other factor is a clock zero mode the two commute. This holds at fixed $x^-$. In the normal-ordered ghost part, a term whose leftmost mode is a ket-creation operator vanishes: $\bar c_m$ with $m\le1$ by the vacuum or by the saturated zero modes, and $\bar b_m$ with $m\le-2$ because it anticommutes through $\bar c_{-1}\bar c_0\bar c_1$ without contraction and $\langle0|\bar b_m=0$. The remaining terms would be $\bar c_m\bar c_n\bar b_p$ with $m,n\ge2$, $p\ge-1$ and $m+n+p=0$, which is impossible. For $Q_L=\sum_nc_nK_{-n}$, $n\le-1$ vanishes by the vacuum, $n=0$ by $c_0$, and for $n\ge1$ the mode $K_{-n}$ annihilates the out-vacuum. On the ket, the standard parts of $Q_B$ annihilate $|0\rangle$, and in the linear term $\bar c_n\alpha^-_{1-n}$ either $\bar c_n$ ($n\ge2$) or $\alpha^-_{1-n}$ ($n\le1$, including $\alpha^-_0|0\rangle=0$) annihilates $|0\rangle$.

(ii) Deforming the contour of the BRST current, the variation of $\Lambda$ equals\[\langle\Omega|Q_B\,\mathrm R\{\Lambda\textstyle\prod\mathcal O\}|0\rangle\mp\langle\Omega|\mathrm R\{\Lambda\textstyle\prod\mathcal O\}Q_B|0\rangle,\]which vanishes by (i). The argument of (i) holds at fixed $x^-$, so the identity holds before the integral over $x^-$, which is taken afterwards as a distribution in the charges; no integration by parts in $x^\pm$ is used.

(iii) $\{\bar Q,\bar b_{-1}\}=\bar L^{\rm std}_{-1}-a^{-1}\alpha^-_0$, where $\bar L^{\rm std}$ contains the seed, fluctuation and ghost parts. The matter part of $\bar L^{\rm std}_{-1}$ annihilates $\langle\Omega_{x^-}|$ by the negative-mode argument of (i). For the ghost part, $[\bar L^{\rm gh}_m,\bar c_n]=(-2m-n)\,\bar c_{m+n}$, so commuting $\bar L^{\rm gh}_{-1}$ to the left through $\bar c_{-1}\bar c_0\bar c_1$ gives either a repeated zero mode or $\bar c_{-2}$ against the vacuum. Hence $\langle\Omega_{x^-}|\bar L^{\rm std}_{-1}=0$, and $0=\langle\Omega_{x^-}|\{\bar Q,\bar b_{-1}\}\mathcal X|0\rangle=-a^{-1}\langle\Omega_{x^-}|\alpha^-_0\mathcal X|0\rangle$ by (i) and $\bar Q\mathcal X|0\rangle=0$.

(iv) For ghost-free insertions the ghost sector factorizes and gives $\langle0|c_0\bar c_{-1}\bar c_0\bar c_1|0\rangle=1$; the zero-mode factors are read off from \eqref{eq:corrdef}.
\end{proof}

With the zero modes at $\infty$, $\langle\Omega|\bar c(\bar z)=O(\bar z^{-1})$ rather than $O(\bar z^2)$, so the weight-zero term $\bar c\,\bar\partial X^-$ of the BRST current falls off at infinity. The placement is necessary. With the plain out-vacuum, $\langle0|\oint\bar c\,\bar\partial X^-\propto\langle0|(\bar c_0\alpha^-_1+\bar c_{-1}\alpha^-_2)\neq0$, a boundary term along the dilatation and special-conformal ghost zero modes; with only $\bar c_{-1}$ at $\infty$ the term $\langle0|\bar c_{-1}\bar c_0\alpha^-_1$ remains. Ghost-number counting does not remove these terms, and $\alpha^-_{1,2}$ contract with the $X^+$ fluctuations inside the dressed operators. The physical reason is that $\lambda$ is dimensionful: right-moving dilatations and special conformal transformations are not symmetries of the deformed theory, while translations are, and (iii) is their Ward identity.

By (ii), correlators of closed operators depend only on their BRST classes: two closed completions that differ by an exact operator have the same correlators, and the remaining freedom is mixing with functions of the relational invariants. By (iv), for ghost-free insertions the functional \eqref{eq:corrdef} is the rule used below. Correlators are Wightman functions, with $z_{12}\to z_{12}-i\epsilon$ and $\bar z_{12}\to\bar z_{12}-i\epsilon$ understood.

\subsection{Momentum space and covariance}\label{sec:momentum}

The dressing shifts $\bar z$ by an operator, so in position space it is a series in derivatives. In momentum space the shift becomes the exponential $e^{\nu U}$, and its contractions can be computed in closed form.

For an operator $\mathcal O(z,\bar z)$ define
\begin{equation}\label{eq:FT}
\tilde{\mathcal O}_{\bar p}(z)\equiv\int d\bar z\,e^{i\bar p\bar z}\,\mathcal O(z,\bar z),\qquad \nu\equiv i\bar p .
\end{equation}
If $\mathcal O=\mathsf R[F]$, the change of variables $\bar z=Y(\bar w)\equiv\bar w+U(z,\bar w)$, with $dY=P\,d\bar w$, gives
\begin{equation}\label{eq:FTR}
\tilde{\mathcal O}_{\bar p}(z)=\int d\bar w\,e^{\nu Y}\,P\,F(z,\bar w) ,
\end{equation}
as an identity of formal series: expanding $e^{\nu U}$, each power of $\nu$ is a derivative of the delta function that selects the relational point, which reproduces \eqref{eq:R}, as in the proof of Theorem~\ref{thm:closure}. In particular
\begin{equation}\label{eq:Odrp}
\tilde O^{\rm dr}_{\bar p}(z)=\int d\bar w\,\no{P^{1-\bar h}\,e^{\nu Y}\,e^{-qV}\,O}(z,\bar w).
\end{equation}

In momentum space all the operators of Section~\ref{sec:dressing} have the same form, an exponential of the clocks times a function of their derivatives. We treat them together, so that the results hold for every choice of the corrections.

\begin{definition}[Covariant class]\label{def:M}
For a seed primary $O$ of charge $q$, $\mathcal M_{\bar p}[O]$ is the space of operators
\begin{equation}\label{eq:M}
\int d\bar w\,\no{e^{\nu Y}e^{-qV}\,G}(z,\bar w),
\end{equation}
where $G$ is a formal series in the jets $U_i$ $(i\ge1)$, $V_j$ $(j\ge1)$ and $D^jO$, linear in the $D^jO$, with coefficients polynomial in $\nu$, and with finitely many derivatives at each order in the clocks.
\end{definition}

Equivalently, $\mathcal M[O]$ consists of the relational evaluations $\mathsf R[e^{-qV}F]$ with $F$ a function of the same jets: by \eqref{eq:FTR} the two descriptions differ by the factor $P$, and polynomial dependence on $\nu$ is traded for derivatives by $\int d\bar w\,e^{\nu Y}\nu\,G=-\int d\bar w\,e^{\nu Y}D(G/P)$.

\begin{lemma}[Covariance]\label{lem:cov}
Every element of $\mathcal M[O]$ is covariant in the sense of \eqref{eq:cov}, equivalently $\mathsf T_b\,\tilde{\mathcal O}_{\bar p}\,\mathsf T_b^{-1}=e^{i\bar pb}\,\tilde{\mathcal O}_{\bar p}$. Conversely, the Fourier transform of every covariant ghost-free operator of the module \eqref{eq:leftmodule} belongs to $\mathcal M[O]$. In particular $\no{\Odr}$, $\mathcal O_1$ of \eqref{eq:O1}, every ghost-free $s_1$-closed operator of the module, and every closed completion as in Theorem~\ref{thm:closure} belong to $\mathcal M[O]$.
\end{lemma}

\begin{proof}
$\mathsf T_b$ shifts $U$ by $b$ and leaves its jets and $V$ invariant, so in \eqref{eq:M} it multiplies $e^{\nu Y}$ by $e^{\nu b}$ and acts trivially on $G$. Conversely, by Section~\ref{sec:covariance} a covariant ghost-free operator of the module is $\mathsf R[e^{-qV}F]$ with $F$ a function of the jets $U_{i\ge1}$, $V_{j\ge1}$ and $D^jO$, and by \eqref{eq:FTR} its Fourier transform is \eqref{eq:M} with $G=PF$. The operators listed are covariant by Section~\ref{sec:covariance} and Theorem~\ref{thm:covariant}.
\end{proof}

\subsection{Left-moving structure}\label{sec:left}

The left symmetries of the deformed theory are local, so they fix the dependence of the correlators on $z$. We compute the weight and the charge of the operators under them.

Let
\begin{equation}\label{eq:delta}
\delta_\nu\equiv a\,q\,\nu-a\,t\,\nu^2=\frac\lambda2\,q\,\nu+\frac{k\lambda^2}{8}\,\nu^2,
\end{equation}
which is the coefficient $w_p$ of \eqref{eq:Bp}, and let $\tilde J\equiv J-k\,\partial X^-$.

\begin{proposition}[Left primaries]\label{prop:left}
$\tilde J$ is BRST closed, holomorphic, of weight $(1,0)$ and level $k$. Every element of $\mathcal M_{\bar p}[O]$ is a primary of the left Virasoro algebra generated by \eqref{eq:TL} and of the current algebra of $\tilde J$, with
\begin{equation}\label{eq:hnu}
h_\nu=h+\delta_\nu,\qquad \tilde q_\nu=q+\frac{k\lambda}{2}\,\nu,\qquad h_\nu-\frac{\tilde q_\nu^{\,2}}{2k}=h-\frac{q^2}{2k} .
\end{equation}
\end{proposition}

\begin{proof}
$[Q_L,J]=k\,\partial c$ and $[Q_L,\partial X^-]=\partial c$, so $[Q_L,\tilde J]=0$; $\bar Q$ acts on $\partial X^-$ by transport, $\partial(\bar c\,\bar\partial X^-)=0$, and the double contractions of $\bar T_X$ with $\partial X^-$ vanish since $\langle\bar\partial X^\pm(\bar z)\,\partial X^\mp(w)\rangle$ has no singular part. Since $\partial X^-$ is null, $\tilde J$ has the level $k$ of $J$. In \eqref{eq:M} the jets $U_i$, $V_j$ with $i,j\ge1$ are antiholomorphic and have no singular OPE with $\partial X^\pm$, and $D^jO$ is a left primary of weight $h$ and charge $q$. The only left OPEs are therefore those of $T_L$ and $\tilde J$ with $e^{\nu U-qV}$ and with $O$. With $L\equiv\nu U-qV$, \eqref{eq:OPE} gives $\langle\partial X^+(z)L(w)\rangle=\frac{a(q-\nu t)}{z-w}$ and $\langle\partial X^-(z)L(w)\rangle=-\frac{a\nu}{z-w}$, so the double pole of $-\frac2\lambda\no{\partial X^+\partial X^-}$ with $\no{e^L}$ is $\frac{a\nu(q-\nu t)}{(z-w)^2}=\frac{\delta_\nu}{(z-w)^2}$, and the simple pole of $-k\,\partial X^-$ with $\no{e^L}$ is $\frac{k\lambda\nu/2}{z-w}$. The last relation in \eqref{eq:hnu} follows from $t=-\frac{k\lambda}4$.
\end{proof}

\subsection{The two-point function}\label{sec:2ptthm}

The exponentials of the two operators contract to a power of $z_{12}\bar z_{12}$, which shifts the two weights by the same amount. The derivatives of the clocks give only inverse powers of $\bar z_{12}$, which become a polynomial in $\bar p$.

Let $\mathcal C_s\equiv2\pi e^{i\pi s/2}/\Gamma(s)$, so that $\int d\bar w\,e^{i\bar p\bar w}(\bar w-i\epsilon)^{-s}=\mathcal C_s\,\bar p^{\,s-1}\theta(\bar p)$, and let $O^\dagger$ be the conjugate primary, of charge $-q$.

\begin{theorem}[Two-point function in the mixed representation]\label{thm:2pt}
For $\mathcal A\in\mathcal M_{\bar p}[O]$ and $\mathcal B\in\mathcal M_{\bar p'}[O^\dagger]$,
\begin{equation}\label{eq:2pt}
\big\langle\mathcal A(z_1)\,\mathcal B(z_2)\big\rangle=2\pi\,\delta(\bar p+\bar p')\;\mu^{-4\delta_\nu}\,z_{12}^{-2h_\nu}\;\mathcal C_{2\bar h_\nu}\,\bar p^{\,2\bar h_\nu-1}\,R_{\mathcal{AB}}(\bar p),\qquad
\bar h_\nu\equiv\bar h+\delta_\nu ,
\end{equation}
with $h_\nu$ as in \eqref{eq:hnu}, where $R_{\mathcal{AB}}$ is a formal power series in $\lambda$ whose coefficients are polynomials in $\bar p$, with $R_{\mathcal{AB}}=1+O(\lambda)$ when the leading terms of $\mathcal A$ and $\mathcal B$ are the undressed $\int d\bar w\,e^{\nu\bar w}O$ and its conjugate.
\end{theorem}

\begin{proof}
Write $\mathcal A=\int d\bar w_1\no{e^{\nu\bar w_1}e^{L_1}G_1}$ and $\mathcal B=\int d\bar w_2\no{e^{\nu'\bar w_2}e^{L_2}G_2}$, with $L_1=\nu U-qV$ and $L_2=\nu'U+qV$. By Wick's theorem for normal-ordered products of free fields,
\begin{equation}
\big\langle\no{e^{L_1}G_1}\no{e^{L_2}G_2}\big\rangle=e^{\langle L_1L_2\rangle}\,\big\langle G_1\big(\mathbf j_1+\langle\mathbf j_1L_2\rangle\big)\,G_2\big(\mathbf j_2+\langle\mathbf j_2L_1\rangle\big)\big\rangle_{\rm jets},
\end{equation}
where $\mathbf j_{1,2}$ denote the clock jets of the two insertions and $\langle\cdots\rangle_{\rm jets}$ contains only contractions between the jets of different insertions and the seed two-point function. By \eqref{eq:UVprop}, $\langle L_1L_2\rangle=-\big(2at\nu\nu'+aq(\nu-\nu')\big)\,\ell$; on the support $\nu'=-\nu$ this is $-2\delta_\nu\,\ell$, and $e^{-2\delta_\nu\ell}=\mu^{-4\delta_\nu}(z_{12}\bar w_{12})^{-2\delta_\nu}$. Every other contraction involves at least one jet, i.e.\ at least one antiholomorphic derivative of $\ell$, and is a polynomial in $1/\bar w_{12}$ with coefficients polynomial in $\nu$; the seed gives $\langle D^iO\,D^jO^\dagger\rangle=D_1^iD_2^j\big(z_{12}^{-2h}\bar w_{12}^{-2\bar h}\big)$, which is $z_{12}^{-2h}\bar w_{12}^{-2\bar h}$ times a polynomial in $1/\bar w_{12}$. At each order in $\lambda$ the integrand is therefore
\begin{equation}\label{eq:integrand}
\mu^{-4\delta_\nu}\,z_{12}^{-2h-2\delta_\nu}\;e^{\nu\bar w_1+\nu'\bar w_2}\;\bar w_{12}^{-2\bar h-2\delta_\nu}\;\mathcal K_{\mathcal{AB}}(\bar w_{12}),\qquad \mathcal K_{\mathcal{AB}}=\sum_{m\ge0}\kappa_m(\nu)\,\bar w_{12}^{-m},
\end{equation}
with finitely many $m$ at each order and $\kappa_m$ polynomial in $\nu$. The integral over $\bar w_1+\bar w_2$ gives $2\pi\delta(\bar p+\bar p')$, and term by term
\begin{equation}
\int d\bar w\,e^{i\bar p\bar w}\,\bar w^{-s-m}=\mathcal C_{s+m}\,\bar p^{\,s+m-1}=\mathcal C_s\,\bar p^{\,s-1}\,\frac{\nu^m}{(s)_m},\qquad s=2\bar h+2\delta_\nu ,
\end{equation}
where $(s)_m$ is the Pochhammer symbol. Hence $R_{\mathcal{AB}}=\sum_m\kappa_m\nu^m/(s)_m$, and since $\delta_\nu$ is a polynomial in $\nu$ of order $\lambda$, $1/(s)_m$ is a formal power series in $\lambda$ with polynomial coefficients.
\end{proof}

\begin{remark}[Normalization]\label{rem:R}
If $\mathcal O(z,\bar z)$ is closed for all $\bar z$, so is $\partial_{\bar z}\mathcal O$, which is in $\mathcal M[O]$ when $\mathcal O$ is and corresponds to multiplication of $\tilde{\mathcal O}_{\bar p}$ by $-i\bar p$. A factor $R_{\mathcal{AB}}$ polynomial in $\bar p$ at each order in $\lambda$ is therefore changed, or removed, by the local redefinition $\mathcal O\to\sum_nc_n(\lambda)\,\partial_{\bar z}^n\mathcal O$. The factor $\mu^{-4\delta_\nu}$ is of the same type. The data of \eqref{eq:2pt} that do not depend on such redefinitions are the weights
\begin{equation}\label{eq:weights}
h_\nu=h+\delta_\nu,\qquad \bar h_\nu=\bar h+\delta_\nu,\qquad h_\nu-\bar h_\nu=h-\bar h .
\end{equation}
\end{remark}

\subsection{Closed operators through second order}\label{sec:second}

The weights are the same for every closed operator, but the polynomial $R$ is not. We compute it through second order for the operator of Theorem~\ref{thm:closure}.

\begin{proposition}[Two-point function through $O(\lambda^2)$]\label{prop:second}
Let $\mathcal O$ be a closed completion of $\no{\Odr}$ as in Theorem~\ref{thm:closure}, with first correction \eqref{eq:O1}. Through order $\lambda^2$, its two-point function with the corresponding completion for $O^\dagger$ is \eqref{eq:2pt} with
\begin{equation}\label{eq:R2}
R(\bar p)=1+\frac{(\bar h-1)\lambda q\,\nu}{2\bar h}
+\frac{\lambda^2\nu^2\big[k\,\bar h(\bar h-1)(5\bar h+1)+2q^2(\bar h^3-\bar h^2+2\bar h+1)\big]}{8\bar h^2(2\bar h+1)}+O(\lambda^3),\qquad \nu=i\bar p .
\end{equation}
Any other closed completion of the module gives the same weights and differs only in $R$ at this order.
\end{proposition}

\begin{proof}
$\mathcal O_m$ for $m\ge2$ is of order $\lambda^2$ and contains at least one clock, so it contributes to the two-point function from order $\lambda^3$. Through order $\lambda^2$ the two-point function is therefore that of $\no{\Odr}+\mathcal O_1$, which belongs to $\mathcal M[O]$ by Lemma~\ref{lem:cov}, and Theorem~\ref{thm:2pt} applies. For the explicit form, the exponents of the two insertions are $L_1=\nu U-qV$ and $L_2=-\nu U+qV$, and by \eqref{eq:UVprop}
\begin{equation}
\langle U_i^{(1)}L_2\rangle=\epsilon\,D_1^i\ell,\qquad \langle U_i^{(2)}L_1\rangle=-\epsilon\,D_2^i\ell,\qquad \epsilon\equiv2at\nu-aq ,
\end{equation}
so that $U^{(1)}_1\to U^{(1)}_1+\frac{\epsilon}{\bar w}$, $U^{(1)}_2\to U^{(1)}_2-\frac{\epsilon}{\bar w^2}$ and $U^{(2)}_1\to U^{(2)}_1+\frac{\epsilon}{\bar w}$, $U^{(2)}_2\to U^{(2)}_2+\frac{\epsilon}{\bar w^2}$, with $\bar w\equiv\bar w_{12}$. The coefficients of \eqref{eq:Bp} are $w_p=\delta_\nu$ and $b_p=-\frac r2\epsilon$ for the first insertion and $w_p=\delta_\nu$, $b_p=\frac r2\epsilon$ for the second, and $d_p=O(\lambda^2)$. The only jet--jet contraction at this order is $r^2\langle U^{(1)}_1U^{(2)}_1\rangle=-2atr^2/\bar w^2$. Collecting,
\begin{equation}\label{eq:K2}
\mathcal K(\bar w)=\Big(1+\frac{\epsilon}{\bar w}\Big)^{2r}-\frac{2\delta_\nu\epsilon}{\bar w}-\frac{r\epsilon^2+2atr^2}{\bar w^2}+O(\lambda^3),
\end{equation}
and $R=\sum_m\kappa_m\nu^m/(s)_m$ with $s=2\bar h+2\delta_\nu$ gives \eqref{eq:R2}. The other completions differ by closed operators which, at order $\lambda$, are $s_1$-closed and hence in $\mathcal M[O]$ by Lemma~\ref{lem:cov}.
\end{proof}

The computation of \eqref{eq:K2} and \eqref{eq:R2} was checked by computer algebra, by expanding the normal-ordered composites and performing the contractions directly. $R$ is invariant under $(\nu,q)\to(-\nu,-q)$, so it can be removed symmetrically by Remark~\ref{rem:R}.

\begin{corollary}[All orders]\label{cor:allorders}
Let $\mathcal O$ be a closed completion of $\no{\Odr}$ as in Theorem~\ref{thm:closure}, and $\mathcal O'$ one of $\no{O^{\dagger\,\rm dr}}$. Their Fourier transforms belong to $\mathcal M[O]$ and $\mathcal M[O^\dagger]$, and Theorem~\ref{thm:2pt} applies to them to all orders in $\lambda$: their two-point function is \eqref{eq:2pt}, with the weights $h_\nu=h+\delta_\nu$ and $\bar h_\nu=\bar h+\delta_\nu$ exact and $R$ a formal power series in $\lambda$ whose coefficients are polynomials in $\bar p$.
\end{corollary}

\begin{proof}
By Theorem~\ref{thm:covariant} and the remark following it, $\mathcal O$ and $\mathcal O'$ are covariant, hence in $\mathcal M[O]$ and $\mathcal M[O^\dagger]$ by Lemma~\ref{lem:cov}. At each order in $\lambda$ only finitely many $\mathcal O_m$ contribute, and the proof of Theorem~\ref{thm:2pt} applies order by order.
\end{proof}

\subsection{Position space at first order}\label{sec:position}

We compare the result with conformal perturbation theory, which is formulated in position space.

Fourier transforming \eqref{eq:2pt} back with \eqref{eq:R2} at first order, using $\int\frac{d\bar p}{2\pi}e^{-i\bar p\bar z}\,\mathcal C_s\bar p^{\,s-1}=\bar z^{-s}$, $\bar p\,\mathcal C_s\bar p^{\,s-1}\leftrightarrow-is\,\bar z^{-s-1}$ and $\partial_s(\mathcal C_s\bar p^{\,s-1})\leftrightarrow-\bar z^{-s}\log\bar z$, gives
\begin{equation}\label{eq:pos1}
\big\langle\Odr(z_1,\bar z_1)\,O^{\dagger\,\rm dr}(z_2,\bar z_2)\big\rangle=z_{12}^{-2h}\bar z_{12}^{-2\bar h}\Big[1-\frac{\lambda\,q\,\bar h}{\bar z_{12}}\Big(2\log\big(\mu^2z_{12}\bar z_{12}\big)-1\Big)+O(\lambda^2)\Big].
\end{equation}
The three contributions are: $-\frac{2\lambda q\bar h}{\bar z_{12}}\log z_{12}$ from $z_{12}^{-2\delta_\nu}$; $\frac{\lambda q}{\bar z_{12}}\big(1-2\bar h\log\bar z_{12}\big)$ from the $\nu$-dependence of $\mathcal C_{2\bar h_\nu}\bar p^{\,2\bar h_\nu-1}$; and $\frac{(\bar h-1)\lambda q}{\bar z_{12}}$ from $R$. Eq.~\eqref{eq:pos1} agrees with conformal perturbation theory. Deform the seed by $S\to S+g\int d^2x\,J\bar T$, with $d^2x=dx\,dy$, and let $G_0=\langle O(w)O^\dagger(z)\rangle$. At first order the Ward identities of $J$ and $\bar T$ factorize,
\begin{equation}
\langle J(x)\cdots\rangle\to\frac{q\,(w-z)}{(x-w)(x-z)},\qquad \langle\bar T(\bar x)\cdots\rangle\to\frac{\bar h\,(\bar w-\bar z)^2}{(\bar x-\bar w)^2(\bar x-\bar z)^2}\,G_0 ,
\end{equation}
and with $\int d^2x\,|x-w|^{-2}|x-z|^{-2}=4\pi\mathcal L/|w-z|^2$, $\mathcal L=\log(|w-z|/\varepsilon)$, discs of radius $\varepsilon$ excised around $w$ and $z$, and the integrand written as $\partial_{\bar w}\partial_{\bar z}$ of this one,
\begin{equation}
\delta G=-g\int d^2x\,\langle J\bar T(x)\,O(w)O^\dagger(z)\rangle=\frac{2\pi g\,q\,\bar h}{\bar w-\bar z}\,(4\mathcal L-3)\,G_0 .
\end{equation}
For $g=-\lambda/2\pi$ this is $-\frac{\lambda q\bar h}{\bar z_{12}}\big(2\log(z_{12}\bar z_{12}/\varepsilon^2)-3\big)G_0$ with $w=z_1$, $z=z_2$: the coefficient of the logarithm is that of \eqref{eq:pos1} with $\mu=1/\varepsilon$, while the constant and the contact terms are scheme dependent. Correlators of $J\bar T$-deformed CFTs were computed in conformal perturbation theory in \cite{Guica:2019corr,He:2019corr}.

\subsection{Relation to the cylinder spectrum}\label{sec:match}

The weights of Theorem~\ref{thm:2pt} were obtained on the plane, without using the spectrum. We now show that they are the weights \eqref{eq:hpcyl} of the cylinder.

The canonical and OPE normalizations are related by $k=2\pi\kappa$ and by the following two identifications.
\begin{itemize}
\item \emph{Charge.} In the canonical normalization, $[\int\epsilon K,X^-]=i\epsilon$ and $[\int\epsilon K,O]=\epsilon\,Q_OO$ for an operator of charge $Q_O$, so the left-closed dressing is $e^{iQ_OX^-}O$. In the OPE normalization it is $e^{-qX^-}O$, hence $q=-iQ_O$.
\item \emph{Momentum.} $\nu=i\bar p$, by \eqref{eq:FT}.
\end{itemize}
Then
\begin{equation}
\delta_\nu=\frac\lambda2\,Q_O\,\bar p-\frac{\pi\kappa\lambda^2}{4}\,\bar p^{\,2},\qquad \tilde q_\nu=-i\big(Q_O-\pi\kappa\lambda\,\bar p\big).
\end{equation}
In the Wightman function \eqref{eq:2pt} the intermediate states are created by $O^\dagger$: they have charge $Q=-Q_O$ and, by the support $\bar p>0$, right-moving energy $E_R=\bar p$. In terms of these,
\begin{equation}\label{eq:match}
\delta_\nu=-\frac\lambda2\,Q\,E_R-\frac{\pi\kappa\lambda^2}{4}\,E_R^2=\delta_{\rm cyl}(E_R),\qquad i\,\tilde q^{\,\dagger}_\nu=Q+\pi\kappa\lambda\,E_R=\mathcal Q ,
\end{equation}
where $\tilde q^{\,\dagger}_\nu=-\tilde q_\nu$ is the $\tilde J$-charge of the conjugate insertion and $i\,\tilde q^{\,\dagger}_\nu$ its value in the canonical normalization. The weights \eqref{eq:weights} of the plane correlator, which are exact by Corollary~\ref{cor:allorders}, are therefore, to all orders in $\lambda$, the momentum-dependent weights \eqref{eq:hpcyl} that determine the cylinder spectrum, $E_R=\frac{2\pi}{L}(\bar h_{E_R}-1)$ and $E_L=\frac{2\pi}{L}(h_{E_R}-\frac c{24})$, and the $\tilde J$-charge is the chiral charge $\mathcal Q$ of Theorem~\ref{thm:cyl}. By \eqref{eq:hnu}, the weight of the coset of $\tilde J$ is unchanged, $h_\nu-\tilde q_\nu^{\,2}/2k=h-q^2/2k$: the deformation acts on the left as a spectral flow of $\tilde J$ by $\frac{k\lambda}2\nu$.

\subsection{Comparison with the literature}\label{sec:literature}

Two other definitions of operators in $\JTb$-deformed CFTs lead to exact or resummed two-point functions, and we compare them with Theorem~\ref{thm:2pt}. In all cases the left weight is the same, $h_\nu=h+\delta_\nu$, consistent with Proposition~\ref{prop:left}. The differences are in the right-moving sector, where the symmetries are non-local and do not single out one definition.

We start with the operators of \cite{Guica:2021def}. For a seed with a left and a right current, with charges $q$ and $\bar q$ and equal levels, that paper proposes operators that are primary under the left symmetries and whose commutators with the generators of the non-local right-moving symmetries take the form of CFT Ward identities when the length of the circle goes to infinity. In this limit their correlators are those of a CFT in momentum space with shifted weights. The left weight is $h_\nu$, but the linear term in the shift of the right weight is proportional to $\bar q$ \cite[eq.~(3.33)]{Guica:2021def}, while in \eqref{eq:weights} it is proportional to $q$. The reason is that the operators are different, as we now explain.

First, the left Ward identities fix only the dependence of the mixed two-point function on $z_{12}$. Its dependence on $\bar p$ changes with a momentum-dependent normalization of the operators, as is emphasized in \cite{Guica:2021def}, so the right weight is part of the definition of the operator. For $\bar q\neq q$ the normalization that relates the two two-point functions contains $\bar p\log\bar p$ at first order in $\lambda$. It is not polynomial in $\bar p$, so it is not a redefinition by right derivatives (Remark~\ref{rem:R}), and the operators of \cite{Guica:2021def} are not in the class $\mathcal M[O]$.

Second, the two right weights encode the same spectrum. In the conventions of \cite{Guica:2021def}, where $R$ is the length of the circle, $H_R$ the right-moving energy and $\tilde{\bar L}_0$ the undeformed zero mode,
\begin{equation}\label{eq:Rv}
R\,H_R=\tilde{\bar L}_0+\lambda q\,H_R+\frac{\lambda^2k}{4}H_R^2,\qquad
R_v\,H_R=\tilde{\bar L}_0+\lambda\bar q\,H_R+\frac{\lambda^2k}{4}H_R^2,\qquad R_v=R-\lambda(J_0-\bar J_0),
\end{equation}
where $R_v$ is the field-dependent length of the right-moving coordinate on which the non-local symmetries act. The weight \eqref{eq:weights} corresponds to the first relation, which is the relation \eqref{eq:hpcyl} for the energies on the circle, and that of \cite{Guica:2021def} to the second, whose left-hand side is the zero mode $\bar L_0$ of the non-local symmetry. It is also noted there that the right weight with $\bar q$ does not follow from the energies on the cylinder, which involve $q$.

In our construction the two shifts are equal because the clocks are non-chiral fields: the exponents of the dressing contract with $\ell=\log(\mu^2|z_{12}|^2)$, which gives $h_\nu-\bar h_\nu=h-\bar h$. In position space the logarithms are then functions of $|z_{12}|^2$ at each order in $\lambda$, as in conformal perturbation theory at first order (Section~\ref{sec:position}), where only the charge $q$ of $J$ enters. For $\bar q\neq q$ the weights of \cite{Guica:2021def} give instead the combination $q\log z_{12}+\bar q\log\bar z_{12}$ at first order. The distinction between these operators and those discussed next was also drawn in \cite[Appendix~D]{Chen:2025sym}.

The operators of \cite{Guica:2021def} are adapted to the non-local right-moving symmetries, and all their correlation functions are known in the infinite-length limit: they are determined by those of the seed and are crossing symmetric. The operators of this paper are classes of the BRST cohomology and local at each order in $\lambda$, and they require only the left current $J$ in the seed; here we compute explicitly only their two-point functions.

Chen, Du and Song \cite{Chen:2025sym} define ``physical operators'' by dressing a seed operator with the primitives of $J$ and $\bar T$. Their operators are closely related to ours. With $\lambda_{\rm there}=-\pi\lambda$ and the same $k$, $q$ and $\bar p$, the exponent of their dressing \cite[eq.~(6.3)]{Chen:2025sym} is
\begin{equation}
\nu U-qV=a\nu\,\varphi+a\,(t\nu-q)\,\Sigma
\end{equation}
evaluated on the solution of the constraints in the unitary gauge, where $\partial X^+=aJ$ and $\bar\partial X^-=a\bar T$, with the primitives $\partial\varphi=J$ and $\bar\partial\Sigma=\bar T$ (Section~\ref{sec:unitarystatement}). The two definitions differ only by the factor $P^{1-\bar h}$ of \eqref{eq:Odrp}, which is absent for $\bar h=1$. The main results of \cite{Chen:2025sym} agree with ours: the exact left factor $z_{12}^{-2\delta_\nu}$, the first-order correction, and the resummed leading logarithms, which give $\bar h_\nu=\bar h+\delta_\nu$.

The explicit subleading terms at second order require a comment. With $\mu=1$ and up to terms independent of $\theta$, write the right-moving integrand of \eqref{eq:2pt} as $\bar z^{-2\bar h}\big[1-2\delta_\nu A_1(\theta)+\frac12(2\delta_\nu)^2A_2(\theta)+\dots\big]$, where $\theta\equiv\log\bar z$, as in \cite[eq.~(6.13)]{Chen:2025sym}, and $A_n$ is a polynomial of degree $n$ with unit leading coefficient. Since $R$ in \eqref{eq:R2} does not depend on $\theta$, the coefficient of $\theta$ in $A_2$ is twice the constant term of $A_1$:
\begin{equation}\label{eq:A1A2}
A_1=\theta-\frac{\bar h-1}{2\bar h},\qquad A_2=\theta^2-\frac{\bar h-1}{\bar h}\,\theta+\text{const}.
\end{equation}
The polynomial $A_1$ is that of \cite{Chen:2025sym}. For $A_2$, the coefficient of $\theta$ printed in \cite[eq.~(6.15)]{Chen:2025sym} (version 2) is instead $\frac{6\bar h^2+11\bar h+4}{2\bar h(2\bar h+1)}$. The difference cannot be absorbed in the definition of the operators, because redefinitions by right derivatives and changes of the scale $\mu$ preserve the relation between the two coefficients in \eqref{eq:A1A2}. It would give a term proportional to $\lambda^2q^2\bar p^2\log\bar p$ in addition to the shift of the weights.

We therefore repeated the calculation of \cite{Chen:2025sym} with their method, and we believe that the difference comes from the coefficient of a single term in an intermediate formula. The contraction of two dressings at separated points can be checked as follows. Let $G=\bar z^{-2\bar h}$, with $\bar z=\bar z_{12}$, and split the points by $\varepsilon_1$ and $\varepsilon_2$. The OPE
\begin{equation}
\Sigma(\bar w)\,O(\bar z)\sim-\frac{\bar h}{\bar w-\bar z}\,O(\bar z)+\log(\bar w-\bar z)\,\bar\partial O(\bar z)
\end{equation}
shows that the coefficient of $\log\varepsilon_1$ in $\langle\Sigma O(\bar z_1+\varepsilon_1,\bar z_1)\,\Sigma O^\dagger(\bar z_2+\varepsilon_2,\bar z_2)\rangle$ is a correlator with a single $\Sigma$, whose finite part follows from the Ward identity of one $\bar T$:
\begin{equation}
\big\langle\bar\partial O(\bar z_1)\,\no{\Sigma O^\dagger}(\bar z_2)\big\rangle=\bar\partial_1\Big[\frac{\bar h-2\bar h\,\theta}{\bar z}\,G\Big]=\frac{G}{\bar z^2}\Big[2\bar h(2\bar h+1)\,\theta-\bar h(2\bar h+3)\Big].
\end{equation}
The same holds for $\log\varepsilon_2$, and the coefficient of $\log\varepsilon_1\log\varepsilon_2$ is $\bar\partial_1\bar\partial_2G=-2\bar h(2\bar h+1)\,G/\bar z^2$. By scale covariance the logarithms enter only through $\log\varepsilon_i-\theta$, so these coefficients determine the dependence of the finite part on $\theta$:
\begin{equation}\label{eq:SigmaSigma}
\big\langle\no{\Sigma O}(\bar z_1)\,\no{\Sigma O^\dagger}(\bar z_2)\big\rangle=\frac{G}{\bar z^2}\Big[-2\bar h(2\bar h+1)\,\theta^2+2\bar h(2\bar h+3)\,\theta+\text{const}\Big].
\end{equation}
In the notation of \cite[eqs.~(A.3)--(A.4)]{Chen:2025sym}, where $h$ is our $\bar h$, this corresponds to the term $2h\log\bar x_{12}/\bar x_{12}^2$ in place of $4h\log\bar x_{12}/\bar x_{12}^2$. We checked \eqref{eq:SigmaSigma} against the two-stress-tensor Ward identity, both analytically and by numerical integration. With this coefficient, together with their eqs.~(A.5)--(A.6), which we reproduce, the integration by parts that leads to their eq.~(A.8) gives $A_2$ as in \eqref{eq:A1A2}. In this last step, from their eq.~(A.7) to eq.~(A.8), we also obtain a different coefficient of $\theta$.

The two calculations then agree. If the finite parts are defined by the prescription $\mathrm{FP}$ of Section~\ref{sec:FP}, the factor $P^{1-\bar h}$ is included and $\bar c=24$, the method of \cite{Chen:2025sym} also reproduces the polynomial \eqref{eq:R2} through order $\lambda^2$. The change affects only the subleading terms at second order. The construction of \cite{Chen:2025sym}, the exact shift of the left weight and the resummation of the leading logarithms do not depend on it.

\section{Gauge independence on the plane}\label{sec:gauge}

So far the constraints were imposed through the BRST cohomology, with the gauge field set to zero: this is the chiral gauge of Section~\ref{sec:corrfun}. In the usual reduction, as in Appendix~\ref{app:boson}, they are solved in the unitary gauge, and the observables are seed operators at field-dependent points. If the deformed theory does not depend on the gauge, both must give the same correlators. This section proves it on the plane. The operators of the unitary gauge contain products at coincident points, so the comparison requires a common prescription for them.

We use the OPE normalization and the notation \eqref{eq:notation}, with $D=\bar\partial$, $C\equiv\bar c$, $s=[\bar Q,\cdot\,\}$, odd ghost factors on the left, and charge integrals that include their $1/2\pi i$. All statements are formal in $\lambda$, about the invertible background $P\neq0$, at distinct labels and on a common continuation of the radially ordered correlators.

\subsection{The unitary gauge and the statement}\label{sec:unitarystatement}

The unitary gauge fixes the residual chiral symmetries of the chiral gauge by conditions on the clocks,
\begin{equation}\label{eq:ugauge}
\partial X^-=0,\qquad DX^+=0\quad(\text{fluctuation, i.e. }DX^+_{\rm full}=1).
\end{equation}
Both conditions are chiral and preserved by the free evolution, so the multipliers stay zero and the seed stays undeformed; the conditions remove the left oscillators of $X^-$ and the right oscillators of $X^+$. On the slice, $\delta_\epsilon(\partial X^-)=-\partial\epsilon$ and $\delta_{\bar\epsilon}(DX^+_{\rm full})=D\bar\epsilon$, while $\delta_\epsilon(DX^+)=0$ and $\delta_{\bar\epsilon}(\partial X^-)=0$ by chirality: the Faddeev--Popov operator is diagonal and field independent, and the non-zero-mode ghosts decouple. The residual symmetries are $\epsilon={\rm const}$, paired with $x^-$, and $\bar\epsilon={\rm const}$, paired with $x^+$; dilatations and special conformal transformations are fixed by \eqref{eq:ugauge}. The constraints $K=0$ and $\bar T_\tot=0$ become $\partial X^+=a\,J$ and $DV=a\,\bar T$. With the primitives
\begin{equation}
\partial\varphi=J,\qquad D\Sigma=\bar T,\qquad \Sigma(\bar w)=\int_\infty^{\bar w}d\bar u\,\bar T(\bar u),
\end{equation}
based at infinity, the clocks in the unitary gauge are
\begin{equation}\label{eq:uclocks}
V=x^-+a\,\Sigma,\qquad U=\hat x^++a\,\varphi+ta\,\Sigma,\qquad P=1+ta\,\bar T ,
\end{equation}
and the dressed operator becomes a seed operator at a field-dependent point, with a non-local factor,
\begin{equation}\label{eq:Ou}
\mathcal O^{\rm u}(z,\bar z)=\Big[P^{-\bar h}\,e^{-qV}\,O\Big](z,\bar w_*),\qquad \bar w_*+U(z,\bar w_*)=\bar z .
\end{equation}
A correlator in the unitary gauge is a correlator of the seed CFT of these non-local operators, with $x^-$ integrated and $\hat x^+=0$. Both sides need a prescription for coincident points: \eqref{eq:Ou} contains $J$, $\bar T$ and $O$ at the same, field-dependent point. The prescription used below is the finite-part operation $\mathrm{FP}$ of Section~\ref{sec:FP}, applied in the same way on both sides.

\begin{theorem}[Gauge equivalence on the plane]\label{thm:gauge}
For each seed primary $O$ there is a closed, covariant completion $\mathcal O^{\rm ref}$ of $\no{\Odr}$ in the module \eqref{eq:leftmodule}, local and with finitely many derivatives at each order in $\lambda$ and in the clocks, such that for separated insertions
\begin{equation}\label{eq:gaugeeq}
\langle\Omega|\,\mathrm R\big\{\mathcal O^{\rm ref}_1(z_1,\bar z_1)\cdots\mathcal O^{\rm ref}_n(z_n,\bar z_n)\big\}\,|0\rangle=\int dx^-\,\big\langle0\big|\,\mathrm R\big\{\mathcal O^{\rm u}_1\cdots\mathcal O^{\rm u}_n\big\}\,\big|0\big\rangle_{\rm seed}\Big|_{\hat x^+=0},
\end{equation}
where on the right the operators \eqref{eq:Ou} are defined with the prescription $\mathrm{FP}$ and the primitives $\varphi$, $\Sigma$ based at infinity, and the scale of the logarithms is the scale $\mu$ of \eqref{eq:OPE}. Every other closed covariant completion in the module satisfies \eqref{eq:gaugeeq} with $\mathcal O^{\rm u}$ replaced by the image of its finite mixing with $\mathcal O^{\rm ref}$.
\end{theorem}

The proof occupies the rest of this section. Section~\ref{sec:nullcoord} dresses with respect to the null clock $X^+$ and derives a local identity between the derivative of a dressed clock and a dressed stress tensor, Section~\ref{sec:leftred} reduces the left sector, Section~\ref{sec:ordered} reduces the ordered correlators, and Section~\ref{sec:FP} constructs $\mathcal O^{\rm ref}$ and completes the proof.

\subsection{Dressing in the null coordinate}\label{sec:nullcoord}

The relational clock $U$ contracts with itself when $k\neq0$, which complicates products of dressed operators. The clock $X^+$ does not. We therefore dress first with respect to $X^+$, and change to $U$ at the end, in Section~\ref{sec:FP}.

Introduce the intermediate coordinate and its Jacobian
\begin{equation}
Y_{\rm n}\equiv\bar w+X^+,\qquad P_{\rm n}\equiv DY_{\rm n}=1+DX^+,\qquad \Gamma_{\rm n}\equiv D\log P_{\rm n},\qquad S_{\rm n}\equiv D\Gamma_{\rm n}-\tfrac12\Gamma_{\rm n}^2 ,
\end{equation}
and write $\mathsf R_{\rm n}[G]$ for the evaluation at $Y_{\rm n}=y$,
\begin{equation}\label{eq:Rn}
\mathsf R_{\rm n}[G](y)=\int d\bar w\,P_{\rm n}\,G\,\delta(y-Y_{\rm n})=\sum_{n\ge0}\frac{(-1)^n}{n!}D^n\big[(X^+)^nP_{\rm n}G\big]\Big|_{\bar w=y},\qquad \partial_y\mathsf R_{\rm n}[G]=\mathsf R_{\rm n}\big[P_{\rm n}^{-1}DG\big].
\end{equation}
The delta function stands for its Taylor expansion, and a Fourier density of $\mathsf R_{\rm n}[G]$ is $e^{\nu Y_{\rm n}}P_{\rm n}G$; a total derivative in this density does not contribute. Define the Wick-ordered local series
\begin{equation}\label{eq:nullfields}
\mathcal O_{\rm n}\equiv\no{\mathsf R_{\rm n}\big[P_{\rm n}^{-\bar h}O\big]},\quad \mathcal T_{\rm n}\equiv\no{\mathsf R_{\rm n}\big[P_{\rm n}^{-2}(\bar T-2S_{\rm n})\big]},\quad \mathcal V_{\rm n}\equiv\no{\mathsf R_{\rm n}\big[V-\tfrac a2\,\Gamma_{\rm n}/P_{\rm n}\big]},\quad \mathcal B_{\rm n}\equiv\no{\mathsf R_{\rm n}\big[P_{\rm n}^{-2}\bar b\big]}.
\end{equation}
Since $X^+$ is null, $\mathcal O_{\rm n}$ and $\mathcal T_{\rm n}$ have no double clock contractions with $\bar Q$; $\mathcal V_{\rm n}$ does, through the pair $DX^+$, $V$, and the term $-\frac a2\Gamma_{\rm n}/P_{\rm n}$ is its quantum correction.

\begin{lemma}[Right closure and the clock identity]\label{lem:clock}
$\mathcal O_{\rm n}$, $\mathcal T_{\rm n}$ and $\mathcal V_{\rm n}$ are $\bar Q$-closed, and
\begin{equation}\label{eq:clockid}
\partial_y\mathcal V_{\rm n}=a\,\mathcal T_{\rm n}-a\,[\bar Q,\mathcal B_{\rm n}\} .
\end{equation}
\end{lemma}

\begin{proof}
We write $C\equiv\bar c$. The single-contraction part $s_1$ of $s=[\bar Q,\cdot\,\}$ obeys $s_1Y_{\rm n}=CP_{\rm n}$, $s_1P_{\rm n}=D(CP_{\rm n})$ and $s_1V=C\,DV$. On symbols let $\delta\equiv s_1-C\,D$; since $[\delta,D]=(DC)\,D$,
\begin{equation}
\delta\log P_{\rm n}=DC,\qquad \delta\big(\Gamma_{\rm n}/P_{\rm n}\big)=D^2C/P_{\rm n},\qquad \delta S_{\rm n}=2(DC)\,S_{\rm n}+D^3C .
\end{equation}
A density $e^{\nu Y_{\rm n}}P_{\rm n}G$ with $\delta G=0$ has $s_1$-variation $D(Ce^{\nu Y_{\rm n}}P_{\rm n}G)$, which does not contribute.

\paragraph{Step 1: $\mathcal O_{\rm n}$ and $\mathcal T_{\rm n}$ are closed.} $P_{\rm n}^{-\bar h}O$ is a scalar for $s_1$. For the seed stress tensor, $s_1\bar T=C\,D\bar T+2(DC)\bar T+\frac{\bar c}{12}D^3C$, and $\frac{\bar c}{12}D^3C=2D^3C$ is cancelled by $-2\,\delta S_{\rm n}$, so $P_{\rm n}^{-2}(\bar T-2S_{\rm n})$ is a scalar. Since $X^+$ is null and neither operator contains $V$, there are no double contractions, and both are $\bar Q$-closed.

\paragraph{Step 2: $\mathcal V_{\rm n}$ is closed.} For the density $e^{\nu Y_{\rm n}}P_{\rm n}V$ the single contractions give a total derivative. The double contraction comes from the term $-a^{-1}C\,DX^+DV$ of the BRST current, with the poles $DX^+(\bar z)V(\bar w)\sim-a/(\bar z-\bar w)$ and $DV(\bar z)X^+(\bar w)\sim-a/(\bar z-\bar w)$, the derivative of the latter acting on $P_{\rm n}$:
\begin{equation}
-a\,e^{\nu Y_{\rm n}}\Big(\nu P_{\rm n}\,DC+\tfrac12D^2C\Big)\equiv\frac a2\,e^{\nu Y_{\rm n}}D^2C\pmod D,
\end{equation}
using $\nu P_{\rm n}e^{\nu Y_{\rm n}}=De^{\nu Y_{\rm n}}$. The correction $-\frac a2\Gamma_{\rm n}/P_{\rm n}$ has no double contractions, and its single-contraction variation in the density is $-\frac a2e^{\nu Y_{\rm n}}D^2C$, which cancels the displayed term. Hence $\mathcal V_{\rm n}$ is $\bar Q$-closed.

\paragraph{Step 3: the identity.} The Fourier density of $\mathcal B_{\rm n}$ is $\no{F\bar b}$ with $F\equiv e^{\nu Y_{\rm n}}/P_{\rm n}$, a density of weight $-1$: $s_1F=C\,DF-(DC)F$. The single contractions give $\{\bar Q,\bar b\}=\bar T-a^{-1}P_{\rm n}DV+C\,D\bar b+2(DC)\bar b$, and together with $s_1F$,
\begin{equation}
F\big(\bar T-a^{-1}P_{\rm n}DV\big)+D\big(CF\bar b\big).
\end{equation}
The only double contraction pairs $C$ with $\bar b$ and $DV$ with $F$; the coefficient $-a^{-1}$ of the current cancels the $-a$ of the clock pole, leaving
\begin{equation}
(DP_{\rm n})\,\partial_{X^+}F+\tfrac12(D^2P_{\rm n})\,\partial_{P_{\rm n}}F=F\Big(\nu\,DP_{\rm n}-\frac{D^2P_{\rm n}}{2P_{\rm n}}\Big)\equiv F\Big(-\tfrac32D\Gamma_{\rm n}+\tfrac12\Gamma_{\rm n}^2\Big)\pmod D .
\end{equation}
Since $-\frac32D\Gamma_{\rm n}+\frac12\Gamma_{\rm n}^2=-2S_{\rm n}+\frac{P_{\rm n}}2D(\Gamma_{\rm n}/P_{\rm n})$,
\begin{equation}
s\no{F\bar b}\equiv\no{F\Big[\bar T-2S_{\rm n}-a^{-1}P_{\rm n}DV+\frac{P_{\rm n}}2D\big(\Gamma_{\rm n}/P_{\rm n}\big)\Big]}\pmod D .
\end{equation}
Multiplying by $-a$ and adding the density $aF(\bar T-2S_{\rm n})$ of $a\mathcal T_{\rm n}$ gives $e^{\nu Y_{\rm n}}D\big(V-\frac a2\Gamma_{\rm n}/P_{\rm n}\big)$, which by the derivative rule in \eqref{eq:Rn} is the density of $\partial_y\mathcal V_{\rm n}$. This is \eqref{eq:clockid}. The variations of $\log P_{\rm n}$, $\Gamma_{\rm n}/P_{\rm n}$ and $S_{\rm n}$ were checked by computer algebra, and the integrations by parts numerically on periodic test functions.
\end{proof}

In correlators of closed operators the exact term drops out, so \eqref{eq:clockid} replaces the derivative of the dressed clock by the stress tensor. This is the quantum form of the constraint $DV=a\,\bar T$. Classically, \eqref{eq:clockid} is the constraint $\bar T_\tot=\bar T-a^{-1}P_{\rm n}DV$ evaluated in the null coordinate. Quantum mechanically, the central term of the seed, $(\bar c/12)D^3C=2D^3C$, is cancelled by the term $-2S_{\rm n}$ of $\mathcal T_{\rm n}$, and the double contraction of $\bar Q$ with $\mathcal V_{\rm n}$ by its correction term; both use $\bar c=24$ only through the first cancellation.

\subsection{The left sector}\label{sec:leftred}

We first eliminate the left-moving clocks. The left constraint is linear in the free fields, so a linear change of variables is enough: in the new variables $K$ contains only a clock.

In this subsection all fields are left-moving parts. For $k\neq0$ bosonize $J=\partial\varphi$, $\varphi(z)\varphi(w)\sim k\log(z-w)$, and write a charged seed field as $O=e^{\frac qk\varphi}\hat O$, with $\hat O$ in the coset that commutes with $J$. The free bosons $(X^+,X^-,\varphi)$ span a target with metric $\langle X^+X^-\rangle=-a$, $\langle\varphi\varphi\rangle=k$ and all other pairings zero, in units of $\log(z-w)$.

\begin{proposition}[A null rotation that removes the seed from $K$]\label{prop:nullrot}
Define
\begin{equation}\label{eq:primed}
\begin{gathered}
X'^+=X^+-a\,\varphi+\frac{ak}2\,X^-,\qquad X'^-=X^-,\qquad \varphi'=\varphi-k\,X^-,\\
J'=\partial\varphi'=J-k\,\partial X^-,\qquad O'=e^{-qX^-}O .
\end{gathered}
\end{equation}
\begin{enumerate}[label=(\roman*)]
\item The map is an isometry of the target metric, with inverse $X^+=X'^++a\varphi'+\frac{ak}2X'^-$, $\varphi=\varphi'+kX'^-$. It is an isomorphism of the left chiral algebra that preserves the vacuum and the mode numbers.
\item $O'=e^{\frac qk\varphi'}\hat O$, and $J'$, $O'$ and the coset fields form a copy of the seed algebra with no singular OPE with $X'^\pm$.
\item $K=J-a^{-1}\partial X^+-\frac k2\partial X^-=-a^{-1}\partial X'^+$.
\item $U=X^++tX^-=X'^++a\varphi'$, $e^{-qX^-}O=e^{-qX^-_R}O'$, and $\langle UU\rangle=a^2k=-2at$.
\end{enumerate}
\end{proposition}

\begin{proof}
Linear algebra in the target: $\langle X'^+X'^+\rangle=a^2k-a^2k=0$, $\langle\varphi'\varphi'\rangle=k$, $\langle\varphi'X'^+\rangle=-ak+ak=0$, $\langle\varphi'X'^-\rangle=0$, $\langle X'^+X'^-\rangle=-a$; $\frac qk\varphi-qX^-=\frac qk\varphi'$; (iii) by substitution; and $X^++tX^-=X'^++a\varphi'+(\frac{ak}2+t)X^-$ with $t=-\frac{ak}2$. These identities were also checked by computer algebra.
\end{proof}

$J'$ is the current $\tilde J$ of Proposition~\ref{prop:left}. For $n\neq0$, $K_n\propto\alpha'^+_n$, so a ghost-free operator commutes with all $K_{n\neq0}$ if and only if it does not depend on the left oscillators of $X'^-$. Closed insertions are therefore functions of the primed seed fields, of $X'^+_L$ and of right-moving fields, and the oscillators of $X'^+_L$ contract with nothing. Equivalently, in a generating expression with $\nu_iU_L-q_iV_L$ at the point $z_i$, the left clock contractions give
\begin{equation}\label{eq:leftkernel}
\exp\Big(\sum_{i<j}\big[a(\nu_iq_j+\nu_jq_i)+a^2k\,\nu_i\nu_j\big]\log z_{ij}\Big),
\end{equation}
from $\langle U_LV_L\rangle=-a\log z$, $\langle U_LU_L\rangle=a^2k\log z$ and $\langle V_LV_L\rangle=0$; the same kernel follows from $U_L\to a\varphi$, $V_L\to0$ and the abelian Ward identity of $J$, whose poles with charged fields have residues $q_i$ and whose double poles have coefficient $k$. This argument also covers $k=0$, and derivatives in $\nu_i$ recover polynomial clock dependence. Hence the left sector of the chiral gauge is the left unitary gauge,
\begin{equation}\label{eq:leftred}
X^-_L\to0,\qquad U_L\to a\,\varphi,\qquad e^{-qX^-}O\to e^{-qX^-_R}O,
\end{equation}
with canonical ordering: the free-field normal ordering of $e^{\nu U}$ becomes the current-algebra normal ordering of $e^{\nu a\varphi}$, since $\langle U_LU_L\rangle=a^2\langle\varphi\varphi\rangle$.

\subsection{Reduction of ordered correlators}\label{sec:ordered}

The right constraint is not linear, so this argument does not apply to it. We use the identity \eqref{eq:clockid} instead, integrated from infinity, where the out-state of Section~\ref{sec:corrfun} fixes the boundary value.

We first find the boundary value of $\mathcal V_{\rm n}$ at infinity, treating the left pieces as spectators. In the exterior radial expansion, $\mathcal V_{\rm n}(y)$ has the non-decaying terms $V_{\rm const}+\alpha^-_0\log y$ in out-matrix elements, where $V_{\rm const}=x^-$ after the left reduction \eqref{eq:leftred}; the negative right oscillators of $V$ annihilate the out-state and the positive ones decay. In the series \eqref{eq:Rn} for $\mathsf R_{\rm n}[V]$, every term beyond $V$ contains a derivative of $V$ and powers of $X^+$, and at fixed degree gives inverse powers of $y$ times powers of $\log y$; the same holds for the correction $\Gamma_{\rm n}/P_{\rm n}$. By Proposition~\ref{prop:decoupling}(iii) the term $\alpha^-_0\log y$ does not contribute. The boundary value of $\mathcal V_{\rm n}$ at infinity in correlators of separated closed insertions is therefore $x^-$.

We now integrate from this boundary value. Let $\mathcal X$ be a product of closed insertions at fixed, separated positions. By Proposition~\ref{prop:decoupling}(ii) at fixed $x^-$ and Lemma~\ref{lem:clock},
\begin{equation}\label{eq:dVT}
\partial_y\big\langle\mathcal V_{\rm n}(y)\,\mathcal X\big\rangle=a\,\big\langle\mathcal T_{\rm n}(y)\,\mathcal X\big\rangle .
\end{equation}
Take analytic primitives of the radially ordered correlators along paths from the exterior point at infinity that avoid the other labels, and the same continuation and paths on the reduced side. Equation \eqref{eq:dVT} with the boundary value $x^-$ determines every correlator with one $\mathcal V_{\rm n}$. For several $\mathcal V_{\rm n}$, induction on their number gives the replacement: differentiating one insertion gives a correlator with one fewer $\mathcal V_{\rm n}$ and an additional $\mathcal T_{\rm n}$, and its integration constant at infinity is the correlator with that insertion replaced by $x^-$, also covered by the induction. This keeps the order of the stress-tensor insertions and their central term.

After this replacement only correlators of $\mathcal T_{\rm n}$ and $\mathcal O_{\rm n}$ remain. These contain right clocks only through $X^+$, which is null and, after the replacement of the $\mathcal V_{\rm n}$, has nothing to contract with; its right zero momentum commutes through the null clock factors to the ket. Hence $P_{\rm n}$ takes its background value, $S_{\rm n}$ drops out, and the remaining constant left shift translates every right argument. With the left reduction \eqref{eq:leftred} and the ordered integration, the substitutions in the null coordinate are
\begin{equation}\label{eq:nullred}
\mathcal O_{\rm n}(z,y)\mapsto O\big(z,y-\ell(z)\big),\qquad \mathcal T_{\rm n}(z,y)\mapsto\bar T\big(z,y-\ell(z)\big),\qquad \mathcal V_{\rm n}(z,y)\mapsto x^-+a\,\Sigma\big(z,y-\ell(z)\big),
\end{equation}
where $\ell(z)=x^++a\varphi(z)$ is the left shift of $X^+$ with the left ordering of Section~\ref{sec:leftred}, and the primitive $\Sigma$ is taken inside ordered correlators as above. The scale of the logarithms in finite parts is the scale $\mu$ of the clock propagator; in a Ward decomposition, the exterior logarithms of isolated simple poles cancel in the full correlator by the translation Ward identity of Proposition~\ref{prop:decoupling}(iii).

\subsection{The reference completion and the proof}\label{sec:FP}

The substitutions \eqref{eq:nullred} hold at separated points. The operator \eqref{eq:Ou} has $J$, $\bar T$ and $O$ at the same point. We need a prescription for this product, and a BRST-closed operator that reduces to it.

The prescription for coincident points is the following. At a given $z$, fix an order for the factors of each monomial, separate their right arguments, and fuse them by a fixed nested radial fusion in that order. At each fusion take the coefficient of $\epsilon^0(\log\mu\epsilon)^0$ in the expansion in the right separation $\epsilon$, with the common scale $\mu$. We denote this operation, together with left Wick ordering at fixed $z$, by $\mathrm{FP}$. It is defined term by term, allowing the powers and logarithms produced by the free clock OPE and by the ordered stress-tensor integrals; derivatives written outside a fused expression act on its common label. The same prescription is used on both sides of \eqref{eq:nullred}, and equality of the separated correlators implies equality of their finite parts.

With this prescription we define, at the target label $\zeta$, the operator
\begin{equation}\label{eq:Oref}
\mathcal O^{\rm ref}(z,\zeta)=\sum_{n\ge0}\frac{(-t)^n}{n!}\,\partial_y^n\,\mathrm{FP}\Big[\mathcal V_{\rm n}^{\,n}\,\big(1+t\,\partial_y\mathcal V_{\rm n}\big)^{1-\bar h}e^{-q\mathcal V_{\rm n}}\,\mathcal O_{\rm n}\Big]\Big|_{y=\zeta} .
\end{equation}
This is the evaluation in the coordinate $y+t\mathcal V_{\rm n}$, by the Lagrange formula as in \eqref{eq:Rn}, with the Jacobian of a right primary. When contractions and quantum corrections are suppressed, $\mathcal V_{\rm n}(y)=V(\bar w_*)$ with $Y_{\rm n}(\bar w_*)=y$, so that $y+t\mathcal V_{\rm n}=\bar w_*+U(\bar w_*)$ and $P_{\rm n}(1+t\partial_y\mathcal V_{\rm n})=1+DU$: the classical symbol of \eqref{eq:Oref} is $\Odr$.

We check that this operator is BRST closed. At separated arguments all ingredients of \eqref{eq:Oref} are $\bar Q$-closed by Lemma~\ref{lem:clock}; $\bar Q$ acts at fixed labels and commutes with the extraction of coefficients, so right closure survives the fusion. For the left charge, $[Q_L,V]=c$ and $[Q_L,X^+]=-tc$, and a constant shift of $X^+$ shifts the argument of $\mathsf R_{\rm n}$ by the opposite amount, so at common left coordinate $z$
\begin{equation}
[Q_L,\mathcal V_{\rm n}(y)]=c(z)+t\,c(z)\,\partial_y\mathcal V_{\rm n}(y),\qquad [Q_L,\mathcal O_{\rm n}(y)]=q\,c(z)\,\mathcal O_{\rm n}(y)+t\,c(z)\,\partial_y\mathcal O_{\rm n}(y),
\end{equation}
and the term $\Gamma_{\rm n}/P_{\rm n}$ contributes only the shift of the argument. Since the separations are fixed, the common $tc\,\partial_y$ acts on every factor before fusion. In the Fourier density of \eqref{eq:Oref} the terms $qc$ cancel between the compensator and $\mathcal O_{\rm n}$, and $[Q_L,y+t\mathcal V_{\rm n}]=tc\,\partial_y(y+t\mathcal V_{\rm n})$, so the variation of the density is $tc$ times a total derivative. Hence $\mathcal O^{\rm ref}$ is closed under $Q_L$ and $\bar Q$.

It is also local and covariant. All operations can be expanded in the full fields at one base point. At fixed order in $a$ and in the fluctuations only finitely many Taylor and Wick terms contribute: each free contraction carries a power of $a$ and removes at most two clocks, and each step of the expansion in $y+t\mathcal V_{\rm n}$ carries a factor $t=O(a)$; the compensating exponential can be kept factored. The auxiliary clock factors contain no seed field, so $\mathcal O^{\rm ref}$ lies in the module \eqref{eq:leftmodule}. A constant target shift translates all right labels and leaves the separations unchanged, so $\mathcal O^{\rm ref}$ is covariant.

\begin{proof}[Proof of Theorem~\ref{thm:gauge}]
Apply \eqref{eq:nullred} inside \eqref{eq:Oref}. The target coordinate becomes $\bar w+x^++tx^-+a\varphi(z)+ta\Sigma(z,\bar w)$ and the Jacobian $1+ta\bar T$, which are \eqref{eq:uclocks}, so \eqref{eq:Oref} becomes \eqref{eq:Ou} with the prescription $\mathrm{FP}$. By Proposition~\ref{prop:decoupling}(iii) the common choice $\hat x^+=0$ can be made after the reduction, and the integral over $x^-$ is the same distributional integral on both sides. This proves \eqref{eq:gaugeeq} for $\mathcal O^{\rm ref}$.

For another closed completion with the same classical symbol, compare its coefficients with those of $\mathcal O^{\rm ref}$ at the first order in $a$ where they differ. There the difference is closed under the single-contraction differential, hence, as in the proof of Theorem~\ref{thm:closure}, a function of the relational invariants: the dressed primary and its right derivatives, with coefficients depending on the positive relational derivatives of $V$. The dressed primary lifts to \eqref{eq:Oref}; the positive relational derivatives of $V$ lift to positive $\zeta$-derivatives of $\mathcal V_{\rm n}$ evaluated in $y+t\mathcal V_{\rm n}$ with the same prescription, which are left closed since the left action on the evaluated $\mathcal V_{\rm n}$ is the constant $c(z)$. Fusing these lifts gives a closed lift of the finite mixing; subtracting it moves the difference to higher order, and iteration proves the last assertion. By Proposition~\ref{prop:decoupling}(ii), exact changes of representative do not affect the correlators.
\end{proof}

\subsection{Checks}\label{sec:gaugechecks}

We check the theorem at lowest order in three terms, which depend on the central charge, the level and the charge.

The central term first appears at order $a^2$. To this order the right part of $\mathcal V_{\rm n}$ relevant for its connected two-point function is $V-X^+DV-\frac a2D^2X^+$. With $x=y_1-y_2$, $\langle X^+_1DV_2\rangle=a/x$ and $\langle DV_1X^+_2\rangle=-a/x$, so the bilinears give $-a^2/x^2$, and each pairing of $V$ with the correction gives $-a^2/(2x^2)$:
\begin{equation}
\big\langle\mathcal V_{\rm n}(y_1)\,\mathcal V_{\rm n}(y_2)\big\rangle_{\rm conn}=-\frac{2a^2}{x^2}+O(a^3).
\end{equation}
On the reduced side, $\langle\bar T_1\bar T_2\rangle=\bar c/(2x^4)$ gives $a^2\langle\Sigma_1\Sigma_2\rangle=-a^2\bar c/(12x^2)$. The two agree for $\bar c=24$. Consistently, $a\langle\mathcal T_{\rm n}(y_1)\mathcal V_{\rm n}(y_2)\rangle=-2a\,\partial_{y_1}^3\langle X^+_1V_2\rangle=4a^2/x^3=\partial_{y_1}\langle\mathcal V_{\rm n}\mathcal V_{\rm n}\rangle$, as required by \eqref{eq:dVT}.

For the level, consider the neutral channel $q_i=0$, with $h_i=\bar h_i$, $D_i=\partial_{y_i}$ and $G$ the seed correlator. In the chiral gauge, the contraction between the first clock variations $-U_iD_iO_i-h_i(DU_i)O_i$ of two insertions gives
\begin{equation}\label{eq:levelcheck}
-2at\Big((\log x)\,D_1D_2+\frac{h_1}xD_2-\frac{h_2}xD_1+\frac{h_1h_2}{x^2}\Big)G .
\end{equation}
In the unitary gauge the first variation of insertion $1$ is $-ta(\Sigma_1D_1O_1+h_1\bar T_1O_1)$. The Ward action of $\Sigma_1$ on $O_2$ gives $(\log x)D_2-h_2/x$ and that of $\bar T_1$ gives $D_2/x+h_2/x^2$, which reproduces the bracket of \eqref{eq:levelcheck} with coefficient $-ta$; exchanging the insertions gives the other half, with the chosen continuation of the logarithm.

For the charge, take $k=0$. The term of first order in $a$ in which $e^{-q_2V}$ at $\bar w_2$ acts on the dressing of $O_1$ at the label $\bar z_1$ is the same in both gauges. In the chiral gauge the contraction shifts $U\to U+aq_2\log(\mu\bar w_{12})$, which moves the relational point to $\bar z_1-aq_2\log(\mu\bar z_{12})$ and multiplies by $(1+aq_2/\bar z_{12})^{-\bar h_1}$. In the unitary gauge, $e^{-q_2a\Sigma(\bar w_2)}$ acts on $O_1(\bar z_1)$ through the $\bar TO$ OPE,
\begin{equation}
-q_2a\int_\infty^{\bar w_2}d\bar u\,\bar T(\bar u)\,O_1(\bar z_1)\sim-q_2a\Big[\log\big(\mu(\bar w_2-\bar z_1)\big)\,DO_1(\bar z_1)-\frac{\bar h_1}{\bar w_2-\bar z_1}\,O_1(\bar z_1)\Big],
\end{equation}
the same translation and Jacobian at this order, with the scale fixed as in Theorem~\ref{thm:gauge} and the continuation of the logarithm as above.

\section{Gauge equivalence on the cylinder}\label{sec:gaugecyl}

On the plane the zero modes of the clocks enter only through the out-state. On the cylinder they carry the energies, and an operator with charge or momentum changes them, so the constraints have different solutions before and after the insertion. The gauge of Section~\ref{sec:unitary} cannot be continued through it. We therefore reduce the states on each side, and then the operator between them.

The reduction applies to the regular sectors, defined below. The two zero-mode constraints give the reduced measure; an explicit contraction of the non-zero oscillators gives a finite seed-operator kernel between each incoming and outgoing sector; the zero-mode Weyl operator joins the two sectors and fixes which momenta enter each contraction; and products of kernels reproduce products of BRST classes. The statement uses relative BRST cohomology and specifies an oscillator ordering of the reduced insertions.

\subsection{Conventions and statement}\label{sec:cylconv}

The sectors are labelled by the slopes of the two clocks. We fix the notation for them and state the theorem.

We use the OPE normalization, $a=\lambda/2$, $t=-ka/2$, $Y=X^++tX^-$, on a Euclidean cylinder of circumference $2\pi$ with right coordinate $\bar w$ and $\xi=e^{\bar w}$; for a cylinder of circumference $L$ the coordinates are rescaled by $2\pi/L$ before the mode formulas are used. Here $X^\pm$ are the full clocks, so the affine slope is included in the zero modes. The mode expansions are
\begin{equation}\label{eq:cylmodes}
\begin{gathered}
DX^\pm=p^\pm_R+\sum_{n\neq0}\alpha^\pm_{R,n}e^{-n\bar w},\qquad \partial X^\pm=p^\pm_L+\sum_{n\neq0}\alpha^\pm_{L,n}e^{-nz},\\
[\alpha^+_{R,m},\alpha^-_{R,n}]=[\alpha^+_{L,m},\alpha^-_{L,n}]=-am\,\delta_{m+n,0},
\end{gathered}
\end{equation}
in the residue convention of \eqref{eq:OPE}; in Lorentzian signature momenta and Fourier parameters are continued together. The positions $x^\pm$ commute, and the zero modes are represented by the common position--momentum Fourier pairing with $[p^\pm_R,x^\mp]=[p^\pm_L,x^\mp]=-a$. We fix a winding sector
\begin{equation}
\mathsf w^\pm\equiv p^\pm_R-p^\pm_L ,
\end{equation}
so that the full clock shifts by $2\pi i\,\mathsf w^\pm$ around the spatial cycle, and write
\begin{equation}
\mathsf p\equiv p^+_R,\qquad \mathsf m\equiv p^-_R,\qquad \hat{\mathsf p}\equiv\mathsf p+t\,\mathsf m,\qquad \mathsf e\equiv\bar L^{\rm seed}_0-1,
\end{equation}
with $j$ the $U(1)$ charge of the seed state. $\hat{\mathsf p}$ is the right slope of $Y$; it is the relational momentum $\hat p^+_R$ of Section~\ref{sec:cyl} in this normalization. The relative ghosts satisfy $b_0=\bar b_0=0$ on states, with the ghost-number vacuum of each chirality; in the right sector it is $C_1|0\rangle_{\rm gh}$, $C\equiv\bar c$, of plane ghost weight $-1$.

\begin{theorem}[Regular cylinder reduction]\label{thm:cylred}
Let $\mathsf p\neq0$ and $\hat{\mathsf p}>0$ in every external and intermediate sector used, with the BRST complex of Section~\ref{sec:setup}, the relative vacuum above and the common zero-mode measure.
\begin{enumerate}[label=(\roman*)]
\item The relative cohomology of each sector is identified, by the explicit maps \eqref{eq:perturbed}, with the seed states obeying
\begin{equation}\label{eq:cylshell}
\mathsf p-t\,\mathsf m=\mathsf w^+-t\,\mathsf w^-+a\,j,\qquad \mathsf p\,\mathsf m=a\,\mathsf e ,
\end{equation}
and the physical norm is the reduced metric $G=1/\hat{\mathsf p}$.
\item A ghost-free closed dressed component of left charge $q$, with Fourier factor $e^{\nu Y-qX^-}$, maps the sector $(\mathsf p,\mathsf m)$ to $(\mathsf p+a(q-t\nu),\,\mathsf m-a\nu)$. Its reduced kernel \eqref{eq:Au}, in the oscillator ordering defined there, is a finite contraction on every block of fixed level.
\item Reduced kernels compose as the BRST operators compose, BRST-exact operators have zero kernel, and for unrescaled reduced vectors $\langle\mathbb I_{\mathfrak s'}\phi'|A|\mathbb I_{\mathfrak s}\phi\rangle_{\rm phys}=\langle\phi'|G_{\mathfrak s'}A^u_{\mathfrak s'\mathfrak s}|\phi\rangle_{\rm seed}$ with $G_{\mathfrak s'}=1/\hat{\mathsf p}_{\rm out}$.
\end{enumerate}
\end{theorem}

We work with non-winding dressed vertices and compatible spatial boundary characters. The statements at fixed level hold on seed modules of positive energy with each grading bounded below. No common homogeneous clock gauge across a charged insertion is used. In the regular expansion about the background of Section~\ref{sec:gauge}, $\mathsf p$ has a non-zero undeformed value; the condition $\hat{\mathsf p}>0$ alone would allow $\mathsf p=0$, where the gauge used for $X^+$ below is singular.

\subsection{Zero-mode constraints and their measure}\label{sec:cylzm}

We first solve the constraints on the zero modes in a fixed winding sector. Their Jacobian gives the norm of the physical states.

The left relative constraint is $K_0=0$, with, from $K=J-a^{-1}\partial X^+-\frac k2\partial X^-$ and $-\frac k2=t/a$,
\begin{equation}\label{eq:cylK0}
K_0=j-a^{-1}\big(p^+_L-t\,p^-_L\big)=j-a^{-1}\big(\mathsf p-\mathsf w^+-t(\mathsf m-\mathsf w^-)\big).
\end{equation}
The right relative condition is $\bar L^\tot_0=0$. On the vacuum of the longitudinal and ghost oscillators it becomes
\begin{equation}\label{eq:cylLred}
L_{\rm red}\equiv\mathsf e-\mathsf p\,\mathsf m/a=0 ,
\end{equation}
since the clock stress tensor $-a^{-1}\no{DX^+DX^-}$ contributes $-\mathsf p\mathsf m/a$ and the relative right ghost vacuum contributes $-1$; equivalently, $1=\bar c/24$ for the seed in the cylindrical convention. The relative contraction of Section~\ref{sec:cylcontr} shows that the discarded oscillators add no physical states on the regular branch.

Let $\mathsf l_j\equiv\mathsf w^+-t\mathsf w^-+aj$. The energy equation is $\mathsf m(\mathsf l_j+t\mathsf m)=a\mathsf e$, and on the shell $\partial_{\mathsf m}\big(\mathsf m(\mathsf l_j+t\mathsf m)\big)=\mathsf l_j+2t\mathsf m=\hat{\mathsf p}$, so the constraint surface is a regular graph over the seed charges when $\hat{\mathsf p}\neq0$. With continuous zero modes the two delta functions give the same result directly:
\begin{equation}\label{eq:cyljac}
\det\frac{\partial(K_0,L_{\rm red})}{\partial(\mathsf p,\mathsf m)}=\det\begin{pmatrix}-1/a&t/a\\-\mathsf m/a&-\mathsf p/a\end{pmatrix}=\frac{\hat{\mathsf p}}{a^2}.
\end{equation}
After a universal normalization of the two delta functions, the physical metric on the positive branch is $G=\hat{\mathsf p}^{-1}$, with no choice of incoming or outgoing ordering implicit; on another regular branch the density is $1/|\hat{\mathsf p}|$. This is the factor $1/\hat p^+_R$ of Corollary~\ref{cor:red} and the Faddeev--Popov determinant of Theorem~\ref{thm:cyl}. If the zero modes are discrete, their measure is additional input; \eqref{eq:cyljac} is the continuous measure used here.

To see what the constraints leave of the clocks, take the classical unitary gauge, $\partial X^-=p^-_L$ and $DX^+=\mathsf p$. The constraints become $\partial X^+=aJ+t\,p^-_L$ and $DX^-=(a/\mathsf p)\bar T_{\rm cyl}$, and integrating the non-zero modes,
\begin{gather}
V_{\rm slice}=x^-+p^-_Lz+\mathsf m\,\bar w+\frac a{\mathsf p}\,D^{-1}_{\neq0}\bar T_{{\rm cyl},\neq0},\label{eq:Vslice}\\
Y_{\rm slice}=x^++tx^-+\big(p^+_L+tp^-_L\big)z+\hat{\mathsf p}\,\bar w+a\,\partial^{-1}_{\neq0}J_{\neq0}+\frac{ta}{\mathsf p}\,D^{-1}_{\neq0}\bar T_{{\rm cyl},\neq0},\label{eq:Yslice}
\end{gather}
with $D^{-1}_{\neq0}e^{-n\bar w}=-e^{-n\bar w}/n$. These primitives have zero Fourier average, and their constants are the clock positions. In particular an operator such as $e^{-qV}$ requires the zero-mode Weyl factor of Section~\ref{sec:junction} even after the non-zero modes have been reduced.

The quantum version of these relations is again the identity \eqref{eq:clockid}, which also holds in a cylindrical chart, with the cylindrical stress tensor and the null intermediate coordinate $y=X^+$. Indeed $S_{\rm n}=D\Gamma_{\rm n}-\frac12\Gamma_{\rm n}^2$ is the Schwarzian $\{Y_{\rm n};\bar w\}$, and under a change of chart $\bar w\to\xi$ the stress tensor changes by $\frac{\bar c}{12}\{\xi;\bar w\}$ while $-2S_{\rm n}$ changes by $-2\{\xi;\bar w\}$, so that $\bar T-2S_{\rm n}$ transforms as a tensor for $\bar c=24$; the remaining ingredients of \eqref{eq:clockid} are local. For the non-zero Fourier modes, with wave number $m\neq0$ in the given sector and a periodic antighost primitive, \eqref{eq:clockid} gives in cohomology
\begin{equation}
[\mathcal V_{{\rm n},m}]=\frac a{im}\,[\mathcal T_{{\rm n},m}],
\end{equation}
and its cycle integral fixes the winding. The constant mode of $\mathcal V_{\rm n}$ is not determined by a periodic primitive; it is supplied by the junction of Section~\ref{sec:junction}.

\subsection{An explicit relative BRST contraction}\label{sec:cylcontr}

Section~\ref{sec:proof} showed that the oscillators drop out of the cohomology. To reduce operators we need more: explicit maps between the seed states and the BRST states.

We work with the relative complex. At fixed momenta let $C_{\mathfrak s}$ be the subspace
\begin{equation}
b_0=\bar b_0=K_0=\bar L^\tot_0=0 ,
\end{equation}
where $\mathfrak s$ labels the winding and the momenta, hence the shell. We use the subspace of fixed oscillator level, in seed modules whose grading is bounded below. The relative differential $d_{\mathfrak s}$ is $Q_L+\bar Q$ with the ghost zero modes removed on this subspace; it is nilpotent because the full charge is nilpotent and preserves the relative conditions. Its right oscillator part contains the Virasoro ghost terms and the constraint with matter stress tensor $\bar T_{\rm cyl}-a^{-1}\no{DX^+DX^-}$; its left part contains $c\,(J-a^{-1}\partial X^++t\,\partial X^-/a)$.

As in Step~3 of Section~\ref{sec:proof}, a grading isolates the part of the differential that pairs the oscillators. Assign degree $+1$ to $\alpha^+_R$ and $C$, and degree $-1$ to $\alpha^-_R$ and $\bar b$, for the non-zero modes; on the left, degree $+1$ to $\alpha^-_L$ and $c$, and degree $-1$ to $\alpha^+_L$ and $b$. Seed fields, momenta and the reference ghost vacua have degree zero. The assignment is consistent with all oscillator commutators, which pair opposite degrees. On the relative space write $d_{\mathfrak s}=d_{0,\mathfrak s}+\delta_{\mathfrak s}$, with
\begin{equation}\label{eq:cyld0}
d_{0,\mathfrak s}=-\frac1a\sum_{n\neq0}c_{-n}\,\alpha^+_{L,n}-\frac{\mathsf p}a\sum_{n\neq0}C_{-n}\,\alpha^-_{R,n}.
\end{equation}
$d_{0,\mathfrak s}$ has degree zero and $d_{0,\mathfrak s}^2=0$. Every term of $\delta_{\mathfrak s}$ raises the degree: on the right $C\bar L^{\rm seed}_n$, the non-zero quadratic clock term and the ghost cubic raise it by one, and the term $\mathsf m\,C\alpha^+_R$ by two; on the left $cJ_n$ raises it by one and $c\,\alpha^-_L$ by two. The omitted ghost-zero-mode terms vanish on the relative subspace. Since each non-zero-mode creator costs at least one unit of level, these degrees give a bounded filtration at fixed level.

The leading part $d_{0,\mathfrak s}$ has an explicit homotopy. For $n>0$, the pairs under $d_{0,\mathfrak s}$, on creators acting on the relative vacuum, are
\begin{equation}\label{eq:quartets}
\begin{array}{c|c@{\qquad\qquad}c|c}
\text{left creator}&d_{0,\mathfrak s}&\text{right creator}&d_{0,\mathfrak s}\\\hline
\alpha^-_{L,-n}&n\,c_{-n}&\alpha^+_{R,-n}&\mathsf p\,n\,C_{-n}\\
b_{-n}&-a^{-1}\alpha^+_{L,-n}&\bar b_{-n}&-(\mathsf p/a)\,\alpha^-_{R,-n}
\end{array}
\end{equation}
For example $[-\frac{\mathsf p}a\,C_{-n}\alpha^-_{R,n},\alpha^+_{R,-n}]=\mathsf p\,n\,C_{-n}$ by \eqref{eq:cylmodes}, and $\{d_{0,\mathfrak s},b_{-n}\}=-a^{-1}\alpha^+_{L,-n}$ by $\{b_m,c_n\}=\delta_{m+n,0}$. The second member of each pair is $d_{0,\mathfrak s}$-closed, the relative vacuum is annihilated by $d_{0,\mathfrak s}$, and each pair has members of opposite parity. Define the odd derivation $\rho_{\mathfrak s}$ on the creator algebra by sending the second member of each pair, with the inverse of the displayed coefficient, back to its first member, and annihilating the first members. With $N$ the quartet number, put $h_{\mathfrak s}=\rho_{\mathfrak s}/N$ on $N>0$ and $h_{\mathfrak s}=0$ at $N=0$. If $i_{\mathfrak s}$ and $\pi_{\mathfrak s}$ include and project onto the quartet vacuum, then
\begin{equation}\label{eq:cylhom}
d_{0,\mathfrak s}h_{\mathfrak s}+h_{\mathfrak s}d_{0,\mathfrak s}=1-i_{\mathfrak s}\pi_{\mathfrak s},\qquad h_{\mathfrak s}^2=\pi_{\mathfrak s}h_{\mathfrak s}=h_{\mathfrak s}i_{\mathfrak s}=0,
\end{equation}
which is the Koszul identity, checked on generators and extended by counting; it requires $\mathsf p\neq0$. Each pair preserves both excitation levels, so all these maps preserve the relative constraints. The range of $\pi_{\mathfrak s}$ is the seed space on \eqref{eq:cylK0}--\eqref{eq:cylLred}.

The full differential is a perturbation of $d_{0,\mathfrak s}$, and its maps follow from those of $d_{0,\mathfrak s}$ by homological perturbation theory \cite{Crainic2004PerturbationLemma}. Define
\begin{equation}\label{eq:perturbed}
\mathbb I_{\mathfrak s}=(1+h_{\mathfrak s}\delta_{\mathfrak s})^{-1}i_{\mathfrak s},\qquad \mathbb P_{\mathfrak s}=\pi_{\mathfrak s}(1+\delta_{\mathfrak s}h_{\mathfrak s})^{-1},\qquad \mathbb H_{\mathfrak s}=(1+h_{\mathfrak s}\delta_{\mathfrak s})^{-1}h_{\mathfrak s}.
\end{equation}
The inverses are finite geometric sums at fixed level, since $h_{\mathfrak s}$ has degree zero and $\delta_{\mathfrak s}$ strictly raises the degree. The induced differential $\pi_{\mathfrak s}\delta_{\mathfrak s}(1+h_{\mathfrak s}\delta_{\mathfrak s})^{-1}i_{\mathfrak s}$ vanishes: before the projection it has strictly positive degree, while $\pi_{\mathfrak s}$ keeps only degree zero. Then
\begin{equation}\label{eq:cylHPL}
d_{\mathfrak s}\mathbb I_{\mathfrak s}=0,\qquad \mathbb P_{\mathfrak s}d_{\mathfrak s}=0,\qquad \mathbb P_{\mathfrak s}\mathbb I_{\mathfrak s}=1,\qquad 1-\mathbb I_{\mathfrak s}\mathbb P_{\mathfrak s}=d_{\mathfrak s}\mathbb H_{\mathfrak s}+\mathbb H_{\mathfrak s}d_{\mathfrak s}.
\end{equation}
We drop the label $\mathfrak s$ in the proof. Since $d^2=d_0^2=0$, $\delta d_0+d_0\delta=-\delta^2$ and $\delta d+d\delta=\delta^2$.
\begin{itemize}
\item From $\mathbb I=i-h\delta\mathbb I$ and $d_0i=0$, $d\,\mathbb I=-d_0h\delta\mathbb I+\delta\mathbb I=i\pi\delta\mathbb I+hd_0\delta\mathbb I=i\pi\delta\mathbb I-h\delta d\,\mathbb I$, so $(1+h\delta)\,d\,\mathbb I=i\pi\delta\mathbb I=0$ by the vanishing of the induced differential, and $d\,\mathbb I=0$.
\item In $\mathbb P\mathbb I=\pi(1+\delta h)^{-1}(1+h\delta)^{-1}i$, terms with perturbations on both sides vanish by $h^2=0$, and terms with one perturbed side vanish by $\pi h=hi=0$; hence $\mathbb P\mathbb I=\pi i=1$.
\item With $V_h=1+h\delta$ and $U_h=1+\delta h$, $V_h\mathbb H=h=\mathbb HU_h$, and
\begin{equation}
V_h(d\mathbb H+\mathbb Hd)U_h=dh+hd+h(\delta d+d\delta)h=1-i\pi+\delta h+h\delta+h\delta^2h=V_hU_h-i\pi ,
\end{equation}
so $d\mathbb H+\mathbb Hd=1-V_h^{-1}i\pi U_h^{-1}=1-\mathbb I\mathbb P$.
\item Applying $d$ on both sides of the last identity gives $d\,\mathbb I\mathbb P=\mathbb I\mathbb Pd$, hence $\mathbb I\mathbb Pd=0$, and $\mathbb Pd=0$ since $\mathbb P\mathbb I=1$.
\end{itemize}
This specifies the identification of Theorem~\ref{thm:cylred}(i) using only the oscillator algebra, and makes the isomorphism $\iota$ of Corollary~\ref{cor:red} explicit: $\iota^{-1}=\mathbb I_{\mathfrak s}$ on the shell. In particular the relative cohomology is the seed space on the shell, as in Theorem~\ref{thm:cyl}.

It remains to find the norm. The relative oscillator pairing pairs opposite degrees, with the ghost zero-mode insertions saturating the ghost vacuum. Since $\mathbb I_{\mathfrak s}-i_{\mathfrak s}$ has positive degree, the oscillator inner product of included seed states is unchanged, and with the delta functions of \eqref{eq:cyljac} the physical norm is the reduced metric $G$.

\subsection{The insertion and the zero-mode junction}\label{sec:junction}

An insertion changes the momenta of the clocks. We find by how much, and how the zero-mode part of the operator connects the two sectors.

As on the plane, a local Fourier component of a dressed primary of charge $q$ has its zero-mode dependence in
\begin{equation}
e^{\nu Y-qV}=\exp\big(\nu X^++(t\nu-q)X^-\big),
\end{equation}
equivalently the Fourier transform with $e^{\nu y}$ on the target label, so that $\partial_y$ acts on the component by $-\nu$. The commutators follow either from the local contour with the exponential or by differentiating the covariance identities under constant shifts of $X^\pm$, and are not affected by the Wick corrections, which are built from derivatives and seed descendants:
\begin{equation}\label{eq:cylshift}
[\mathsf p,\mathcal O_\nu]=a(q-t\nu)\,\mathcal O_\nu,\qquad [\mathsf m,\mathcal O_\nu]=-a\nu\,\mathcal O_\nu .
\end{equation}
The same shifts occur in $p^\pm_L$ for a non-winding vertex, so $\mathsf w^\pm$ are conserved and the incoming and outgoing sectors are related as in Theorem~\ref{thm:cylred}(ii). This is a statement about the eigencomponent of the local observable and does not require integrating a right chiral density around a right circle of state-independent period. As a check on both constraints, $j_{\rm out}-j_{\rm in}=q$ and
\begin{equation}\label{eq:cylchecks}
\Delta(\mathsf p-t\mathsf m)=aq,\qquad \Delta\hat{\mathsf p}=a(q-2t\nu),\qquad \mathsf e_{\rm out}-\mathsf e_{\rm in}=q\,\mathsf m-\nu\,\hat{\mathsf p}-aq\nu+at\nu^2 ,
\end{equation}
the last by expanding $\mathsf p_{\rm out}\mathsf m_{\rm out}/a-\mathsf p\mathsf m/a$; its quadratic term matters when two different sectors are compared. For $t=q=0$ the slope of $X^+$ is preserved and $\Delta\mathsf e=-\nu\,\mathsf p$, as for a fixed right period. These relations were checked by computer algebra.

In a given winding sector the spatial monodromy of the exponential is $\exp\big(2\pi i[\nu\mathsf w^++(t\nu-q)\mathsf w^-]\big)$. Combined with the boundary character of the seed field, it specifies which components have the required spatial character, so the admissible Fourier labels depend on the imposed spatial identifications. For the local operators, the point-splitting construction of Section~\ref{sec:FP} is used in a locally flat cylinder chart, with the cylindrical stress tensor and the same subtraction prescription. Both BRST identities are local pole identities, and translating the chart around the spatial cycle gives exactly the zero-mode character above, since the derivatives are periodic. One may work on the cover and project to the required character; integrating the total derivative of a quasiperiodic right chiral density around a common right circle is not valid.

The insertion itself is built as on the plane. Near an affine clock of non-zero slope, the null evaluation of Section~\ref{sec:nullcoord} gives the $\bar Q$-closed fields $\mathcal O_{\rm n}=\no{\mathsf R_{\rm n}[P_{\rm n}^{-\bar h}O]}$ and $\mathcal V_{\rm n}=\no{\mathsf R_{\rm n}[V-\frac a2\Gamma_{\rm n}/P_{\rm n}]}$, by the same residue computation in the affine cylinder chart. They are composed by the ordered Taylor series in $y+t\mathcal V_{\rm n}$ of \eqref{eq:Oref}, with the Jacobian $(1+t\partial_y\mathcal V_{\rm n})^{-\bar h}$ and the compensator $e^{-q\mathcal V_{\rm n}}$. The second clock is regular since its background Jacobian is $1+t\mathsf m/\mathsf p=\hat{\mathsf p}/\mathsf p$. The left variations are $c+tc\,\partial_y\mathcal V_{\rm n}$ and $qc\,\mathcal O_{\rm n}+tc\,\partial_y\mathcal O_{\rm n}$; the charge terms cancel and the transport cancels in the evaluation at fixed target label, and point splitting at fixed separations preserves these identities. The construction uses the Taylor formula for local evaluation on the cover and then the spatial character, so it requires no integration of a quasiperiodic density around a right circle.

The zero-mode part of the insertion is a Weyl operator, which connects the incoming sector to the outgoing one. Put
\begin{equation}\label{eq:Weyl}
E_{\nu,q}=\exp\big(\nu x^++(t\nu-q)x^-\big),\qquad (\Delta_{\mathsf p},\Delta_{\mathsf m})=\big(a(q-t\nu),\,-a\nu\big).
\end{equation}
In the chosen zero-mode representation $E_{\nu,q}|\mathsf p,\mathsf m\rangle=|\mathsf p+\Delta_{\mathsf p},\mathsf m+\Delta_{\mathsf m}\rangle$, by \eqref{eq:cylshift}, with the normalization fixed by representing the exponential as multiplication in position space. This is the zero-mode part of the junction, acting on the left and on the right at fixed winding. Since the positions commute, the Weyl factors compose by addition of $(\nu,q)$. Charge cocycles of the seed and any prescribed spatial character are kept as part of the seed vertex. We order all momentum functions to the right of $E_{\nu,q}$, so that they are evaluated in the incoming sector; moving a momentum function from the left uses the exact rule
\begin{equation}\label{eq:Weylorder}
f(\mathsf p,\mathsf m)\,E_{\nu,q}=E_{\nu,q}\,f(\mathsf p+\Delta_{\mathsf p},\mathsf m+\Delta_{\mathsf m}) .
\end{equation}
In particular $1/\mathsf p$ takes different values on the two sides of a charged insertion. A rephasing $\iota\to e^{if(\hat{\mathsf p})}\iota$ of the momentum eigenvectors changes the Weyl matrix by the corresponding endpoint phases; it is a change of basis in all kernels and not an ambiguity of the operator algebra.

The change of sector is visible in the clocks as a jump of their slope at the insertion. On the punctured $\xi$-plane the contours just before and after an insertion at $\xi_*$ differ by the contour around the puncture. The logarithmic part of the reference right clock, with no additional zero-residue terms, is
\begin{equation}
dX^+_{\log}=\Big(\frac{\mathsf p_{\rm in}}\xi+\frac{\mathsf p_{\rm out}-\mathsf p_{\rm in}}{\xi-\xi_*}\Big)\,d\xi ,
\end{equation}
and the same holds for $X^-$ with $\mathsf m$; the residues follow from \eqref{eq:cylshift}. This is the change of slope between the two ends. For $\mathsf p_{\rm out}\neq\mathsf p_{\rm in}$ the reference differential vanishes at $\xi=\mathsf p_{\rm in}\xi_*/\mathsf p_{\rm out}$, so a homogeneous coordinate is not globally invertible through the insertion; the proof uses separate regular oscillator gauges on the two ends and does not need one.

\subsection{The reduced kernel and its composition}\label{sec:cylkernel}

We now apply the maps of Section~\ref{sec:cylcontr} on the two sides of the insertion.

Let $A=\mathcal O_\nu$ be a ghost-free closed component in the local dressed module, with a fixed normalization of its finite parts. Being ghost free, it commutes with $b_0$ and $\bar b_0$; since it commutes with $Q_B$, the graded Jacobi identity gives $[K_0,A]=[\bar L^\tot_0,A]=0$, and it commutes with the ghost bilinears multiplying $b_0$, $\bar b_0$ in $Q_B$. It is therefore a chain map $C_{\mathfrak s}\to C_{\mathfrak s'}$, where $\mathfrak s'$ has the momenta shifted by \eqref{eq:cylshift}; if one of the two seed shells is empty, the corresponding block is zero. Write $A=E_{\nu,q}\tilde A_{\mathfrak s}$ on the incoming sector using \eqref{eq:Weylorder}. The clock and ghost oscillator factors of $\mathbb I_{\mathfrak s}$ and $\mathbb P_{\mathfrak s'}$ use the same Fock basis, with coefficients evaluated at the two different momenta. The reduced ordered operator at the junction is
\begin{equation}\label{eq:Au}
A^u_{\mathfrak s'\mathfrak s}=\mathbb P_{\mathfrak s'}A\,\mathbb I_{\mathfrak s}=\pi_{\mathfrak s'}\sum_{r,m\ge0}(-1)^{r+m}\big(\delta_{\mathfrak s'}h_{\mathfrak s'}\big)^r\,A_{\mathfrak s'\mathfrak s}\,\big(h_{\mathfrak s}\delta_{\mathfrak s}\big)^m\,i_{\mathfrak s} .
\end{equation}
Equivalently, one strips off the unit matrix element of $E_{\nu,q}$ and uses $\tilde A_{\mathfrak s}$ in the oscillator contraction, with the left factors at the outgoing momenta. Both sums terminate on the relevant blocks of external level. All the longitudinal and ghost contractions needed are free oscillator commutators, and the surviving operator contains the seed $J_n$, $\bar L_n$ and $O$ and the numerical momenta of the two shells. Thus \eqref{eq:Au} is a concrete prescription for the reduced composite: expand the two finite sums, normal order the longitudinal and ghost oscillators, and take the vacuum coefficient. At fixed level it requires neither a basis of the physical BRST states of the interacting complex nor the inverse of an unknown map of states.

Equations \eqref{eq:Vslice}--\eqref{eq:Yslice} give the locally constrained clocks; \eqref{eq:Au} specifies the quantum ordering of a chosen closed cylinder dressing on the reduced space, which a bare substitution into a classical expression does not. Changes of the reference completion are transferred by the same linear formula, and a BRST-exact change gives zero, since $\mathbb P_{\mathfrak s'}d_{\mathfrak s'}=0=d_{\mathfrak s}\mathbb I_{\mathfrak s}$.

\begin{proof}[Proof of Theorem~\ref{thm:cylred}]
Part (i) is \eqref{eq:cylK0}--\eqref{eq:cyljac}, \eqref{eq:cylHPL} and the norm statement of Section~\ref{sec:cylcontr}. Part (ii) is \eqref{eq:cylshift} and \eqref{eq:Au}. For (iii), let $A$ and $B$ be closed and $\mathfrak u$ an intermediate sector. By \eqref{eq:cylHPL},
\begin{equation}
\mathbb P_{\mathfrak s'}A\,\mathbb I_{\mathfrak u}\mathbb P_{\mathfrak u}\,B\,\mathbb I_{\mathfrak s}-\mathbb P_{\mathfrak s'}AB\,\mathbb I_{\mathfrak s}=-\mathbb P_{\mathfrak s'}A\big(d_{\mathfrak u}\mathbb H_{\mathfrak u}+\mathbb H_{\mathfrak u}d_{\mathfrak u}\big)B\,\mathbb I_{\mathfrak s}=-\mathbb P_{\mathfrak s'}d_{\mathfrak s'}A\mathbb H_{\mathfrak u}B\,\mathbb I_{\mathfrak s}-\mathbb P_{\mathfrak s'}A\mathbb H_{\mathfrak u}B\,d_{\mathfrak s}\mathbb I_{\mathfrak s}=0 ,
\end{equation}
since $A$ and $B$ are chain maps and the external maps annihilate exact states. This gives sewing and ordinary operator composition on the reduced space, with a sum or spectral integral over the allowed intermediate blocks; the zero-mode parts compose in the same way by \eqref{eq:Weyl}--\eqref{eq:Weylorder}. For the matrix elements, $A\,\mathbb I_{\mathfrak s}\phi=\mathbb I_{\mathfrak s'}A^u_{\mathfrak s'\mathfrak s}\phi+(1-\mathbb I_{\mathfrak s'}\mathbb P_{\mathfrak s'})A\,\mathbb I_{\mathfrak s}\phi$, and the second term is $d_{\mathfrak s'}\mathbb H_{\mathfrak s'}A\,\mathbb I_{\mathfrak s}\phi$, which is exact and has zero physical overlap with the closed state $\mathbb I_{\mathfrak s'}\phi'$. With the norm of part (i),
\begin{equation}\label{eq:cylme}
\langle\mathbb I_{\mathfrak s'}\phi'|A|\mathbb I_{\mathfrak s}\phi\rangle_{\rm phys}=\langle\phi'|G_{\mathfrak s'}A^u_{\mathfrak s'\mathfrak s}|\phi\rangle_{\rm seed},\qquad G_{\mathfrak s'}=1/\hat{\mathsf p}_{\rm out}.
\end{equation}
\end{proof}

In the isometric convention $A_{\rm iso}=G^{1/2}_{\mathfrak s'}A^u_{\mathfrak s'\mathfrak s}G^{-1/2}_{\mathfrak s}$, the same matrix element carries the factor $1/\sqrt{\hat{\mathsf p}_{\rm out}\hat{\mathsf p}_{\rm in}}$ outside the matrix of $A_{\rm iso}$. When matrices are sewn with the physical norm on the outgoing side, the intermediate inverse metric $G^{-1}_{\mathfrak u}$ appears once; this is the same statement as the composition of the unweighted $A^u$.

\subsection{Scope}\label{sec:cylscope}

The oscillator reduction, the Weyl junction and the metric give the cylinder version of gauge equivalence for the relative operator algebra on the regular branch, including transitions between sectors with different relational periods. The result is formal for the same local dressings as on the plane, and the formulas at fixed level never require sums over arbitrarily high quartet number inside a block. The ordering of the reduced operators is the one produced by \eqref{eq:Au}; a comparison with an independently chosen geometric prescription for products of stress-tensor primitives at an insertion, including its contact terms and finite mixings, is not part of the statement. The construction uses a fixed winding sector and the canonical physical pairing stated above. A cylinder path integral with a specified compactification of the clocks, winding-changing operators or a sum over multiplier holonomies requires the corresponding global measure and boundary data; the singular sectors with $\mathsf p=0$ require another gauge chart, and the degenerate constraint surface at $\hat{\mathsf p}=0$ a different analysis.

\section{Open questions}\label{sec:future}

We have worked with seeds of right-moving central charge $\bar c=24$ and, on the cylinder, with the winding \eqref{eq:sector}. The first two points below concern seeds and sectors outside these assumptions, where the same method applies with a modified clock theory or with other zero modes. The other three concern the action of the right-moving symmetries on the dressed operators, the reduction on the cylinder outside the regular sectors, and the derivation of the chiral gauge from the full gauge-fixed functional.

\paragraph{Seeds with $\bar c\neq24$.} The condition $\bar c=24$ is the critical value of the clock system used here: with two free clocks and the Virasoro ghosts, $\bar Q^2=0$ requires the total right-moving central charge to vanish. Theorem~\ref{thm:cyl} uses it through $\bar Q^2=0$, the no-ghost argument of Step~3 and the cancellation of the Casimir energy in \eqref{eq:Lb0}; Theorem~\ref{thm:nontriv}, Proposition~\ref{prop:decoupling} and Sections~\ref{sec:gauge} and~\ref{sec:gaugecyl} use it through $Q_B^2=0$ and through the cancellation of the central term in Lemma~\ref{lem:clock}; the closure of Theorem~\ref{thm:closure} concerns ghost-free operators and does not use it. Seeds with other central charges are reached by changing the clock theory: an improvement of the right-moving clock stress tensor by a term built from the projective connection of the Stückelberg clock, proportional to $\bar\partial^2\log\bar\partial X^+$, shifts its central charge so that the total vanishes. This is the modification that realizes $\TTb$ as a non-critical string \cite{Callebaut:2019omt}, and its $\mathcal N=(1,1)$ supersymmetric version, built from the super projective connection, realizes super $\TTb$ as a non-critical RNS superstring \cite{Barbosa:2026rns}. The same method applies with the modified clock sector; this extension is outside the scope of this paper.

\paragraph{Twisted sectors.} For $w^-\neq0$, \eqref{eq:periodicity} gives the deformed theory with the twisted boundary condition $O(\sigma+L)=e^{iQ_Ow^-}O(\sigma)$ for fields of charge $Q_O$, on a circle of length $L$ if $\hat w^+=L$, i.e.\ $w^+=L+\frac{\pi\kappa\lambda}2w^-$. The zero modes are then $p^\pm_{L,R}=\frac{\pi\lambda}LP_\mp\mp\frac{w^\pm}{2L}$, with $p^-_L\neq p^-_R$, and the zero-mode conditions \eqref{eq:zm} and the spectrum change accordingly. The computation of the twisted spectrum, and its relation to spectral flow of the seed, is left for future computation.

\paragraph{Non-local right-moving symmetries.} The $\JTb$ deformation has an infinite set of non-local right-moving symmetries \cite{GuicaMonten2021PseudoConformal}. Their quantum generators are constructed in \cite{Guica2021NonLocalCFTs}, where the ordering is treated through second order in the coupling, and the operators of \cite{Guica:2021def} satisfy Ward identities of CFT form with respect to them on the plane. We have not studied how the operators of this paper transform under them. By the comparison of Section~\ref{sec:literature} the two sets of operators are different when $\bar q\neq q$, so for our operators these Ward identities are expected to take another form. The next step is to construct the generators of these symmetries in the BRST cohomology and to compute their action on the dressed operators. This would also help to constrain the higher-point functions.

\paragraph{The cylinder beyond the regular reduction.} Theorem~\ref{thm:cylred} identifies the BRST operator algebra on the regular cylinder sectors with an explicitly ordered algebra on the reduced space. Two comparisons remain: that the leading term of the reduced kernel \eqref{eq:Au} is the classical substitution of the slice clocks \eqref{eq:Vslice}--\eqref{eq:Yslice}, and that its ordering agrees, up to finite mixing, with an independently chosen geometric prescription such as the point splitting of Section~\ref{sec:FP} in a cylinder chart. The singular sectors $\mathsf p=0$ and $\hat{\mathsf p}=0$, compactified clocks with discrete zero modes, and winding-changing insertions are not covered.

\paragraph{The chiral gauge itself.} Theorem~\ref{thm:gauge} compares two treatments of the residual chiral symmetry at fixed multipliers. If the extended canonical system has a nilpotent charge $Q_{\rm ext}$ and a BRST-invariant Hamiltonian, and $H_\Psi=H+[Q_{\rm ext},\Psi\}$ for a gauge-fixing fermion $\Psi$, a regular variation of $\Psi$ with fixed domain and boundary data changes the evolution by
\begin{equation}
\delta U_\Psi(t_f,t_i)=-i\Big[Q_{\rm ext},\int_{t_i}^{t_f}dt\,U_\Psi(t_f,t)\,\delta\Psi(t)\,U_\Psi(t,t_i)\Big\},
\end{equation}
which vanishes between closed states with closed insertions; the BV--BFV version uses fixed boundary data and the quantum master equation \cite{Cattaneo:2015vsa}. To identify the chiral condition on the multipliers with a gauge fixing of the full functional one must still specify the integration over the residual multiplier modes and the holonomy sectors, and exhibit the gauge-fixing relation in those sectors with boundary states and a measure that satisfy the quantum Ward identity.

\section*{Acknowledgements}
\addcontentsline{toc}{section}{Acknowledgements}

I thank João Pedro Gomide, Eggon Vianna, Horatiu Nastase and Dimitris Chatzis for useful comments. This study was fully financed by the São Paulo Research Foundation (FAPESP), Brasil. Process Number \#2022/05152-2.

\section*{Use of AI tools}
\addcontentsline{toc}{section}{Use of AI tools}

The AI assistant Claude (Anthropic) was used for drafting, for checks, for suggestions of references and for arguments on gauge invariance. ChatGPT (OpenAI) was used to check equations and statements and to help in the proofs of some theorems.

\appendix

\section{The second-order coefficient \texorpdfstring{$K_2$}{K2}}\label{app:K2}

This appendix gives the coefficient $K_2$ of Theorem~\ref{thm:covariant} in closed form. The notation is that of the proof of the theorem. Let
\begin{equation}
\beta\equiv a(q-2t\nu),\qquad \varpi\equiv-a\,t,\qquad\text{so that}\qquad b_p=\frac{r\beta}2,\qquad d_p=\frac{r(r-1)\varpi}6,
\end{equation}
with $w_p$, $b_p$, $d_p$ as in \eqref{eq:Bp}. In terms of jets,
\begin{equation}
B_p=w_p\log P+b_p\,\frac{U_2}{P^2}+d_p\Big(\frac{U_3}{P^3}-\frac{3U_2^2}{2P^4}\Big).
\end{equation}
With $M_i\equiv P^{-r}\partial_{U_i}(P^rB_p)$ and $M_{ij}\equiv P^{-r}\partial_{U_i}\partial_{U_j}(P^rB_p)$, where $\partial_{U_1}=\partial_P$,
\begin{equation}
\begin{aligned}
M_1&=\frac{w_p(1+r\log P)}P+\frac{(r-2)b_pU_2}{P^3}+\frac{(r-3)d_pU_3}{P^4}-\frac{3(r-4)d_pU_2^2}{2P^5},\\
M_2&=\frac{b_p}{P^2}-\frac{3d_pU_2}{P^4},\qquad M_3=\frac{d_p}{P^3},\\
M_{11}&=\frac{w_p[r(r-1)\log P+2r-1]}{P^2}+\frac{(r-2)(r-3)b_pU_2}{P^4}+\frac{(r-3)(r-4)d_pU_3}{P^5}\\
&\quad-\frac{3(r-4)(r-5)d_pU_2^2}{2P^6},\\
M_{12}&=\frac{(r-2)b_p}{P^3}-\frac{3(r-4)d_pU_2}{P^5},\qquad M_{13}=\frac{(r-3)d_p}{P^4},\qquad M_{22}=-\frac{3d_p}{P^4},\qquad M_{23}=M_{33}=0 .
\end{aligned}
\end{equation}
Then $\mathsf A_\nu B_p=\sum_{n=1}^5(D^nC)\,e_n$, where the terms of the quadratic sum with $i=0$ or $j=0$ combine with the linear sum into $\beta M_i/(i+1)$:
\begin{gather}
e_1=w_pB_p,\qquad e_2=\frac{\beta M_1}2,\qquad e_3=\frac{\beta M_2}3+\frac{\varpi M_{11}}6,\qquad e_4=\frac{\beta M_3}4+\frac{\varpi M_{12}}6,\nonumber\\
e_5=\varpi\Big(\frac{M_{13}}{10}+\frac{M_{22}}{30}\Big)=\frac{\varpi d_p(r-4)}{10P^4}.
\end{gather}
Since $K_1=-B_p$, the second equation is $\hat sK_2=\mathsf A_\nu B_p$, and by \eqref{eq:Hnl} it becomes
\begin{equation}
\frac{\partial K_2}{\partial A_\ell}=\sum_{n=\ell}^5e_n\,\Upsilon_{n\ell},\qquad \ell=1,\dots,5,
\end{equation}
whose integrability is $\hat s\mathsf A_\nu B_p=0$. Its solution vanishing at $A=0$ is unique and is the one given by \eqref{eq:Krec}. With $\Xi\equiv w_p\varpi[r(r-1)\log P+2r-1]$, $K_2$ is the sum of the following monomials times their coefficients:
\begin{center}
\begin{tabular}{ll@{\qquad}ll}
\toprule
Monomial & Coefficient & Monomial & Coefficient\\
\midrule
$1$ & $w_p^2(\log P)^2/2$ & $PA_4$ & $[2b_p\varpi(r-2)+3d_p\beta]/12$\\
$PA_2$ & $\beta w_p(1+r\log P)/2$ & $P^4A_2^4$ & $3d_p\varpi(r-4)(r+3)/16$\\
$P^2A_2^2$ & $(\Xi+b_p\beta r)/4$ & $P^3A_2^2A_3$ & $d_p\varpi(r-4)(r+5)/4$\\
$PA_3$ & $(\Xi+2b_p\beta)/6$ & $P^2A_3^2$ & $d_p\varpi(r-4)(r+3)/12$\\
$P^3A_2^3$ & $[2b_p\varpi(r^2-4)+3d_p\beta(r-1)]/12$ & $P^2A_2A_4$ & $d_p\varpi(r-4)/2$\\
$P^2A_2A_3$ & $[b_p\varpi(r^2+r-6)+3d_p\beta]/6$ & $PA_5$ & $d_p\varpi(r-4)/10$\\
\bottomrule
\end{tabular}
\end{center}
For $k=0$ one has $t=0$, hence $\varpi=d_p=0$ and $\beta=aq$, and
\begin{equation}
K_2\big|_{k=0}=\frac12B_p^2+\frac{aq}2\,w_p\,PA_2+\frac{aq}3\,b_p\,PA_3 .
\end{equation}

We checked by computer algebra, with $a,t,q,\nu,r$ and the jets at random rational values: $\hat sA_j=\gamma_j$ for $j\le4$; $\hat sB_p=\mathsf A_\nu1$; the coefficients $M_i$, $M_{ij}$ and $e_n$; $\hat sK_2=\mathsf A_\nu B_p$ for every ghost jet, including the vanishing of the coefficient of $C$; the reduction at $k=0$; the identities $\{\hat s,\mathsf A_\nu\}=0$ and $\mathsf A_\nu^2=0$ on test functions; and, at third order, that $\mathsf A_\nu K_2$ is $\hat s$-closed and free of $C$. We also checked the series \eqref{eq:Rforms} for $\mathsf R$ and its inverse against the exact relational evaluation, through fourth order in the clock.

\section{Classical reduction and the free boson}\label{app:boson}

This appendix solves the constraints in the classical theory on the plane, without BRST, and works out the free boson. We use the canonical normalization of Section~\ref{sec:canonical}.

\subsection{Solving the constraints}\label{app:solving}

On shell the clocks are free, so $\partial X^-$ is holomorphic and $\bar\partial X^+$ antiholomorphic. The residual $U(1)$ shifts $X^-$ by $\epsilon(z)$ and the residual reparametrizations act on $X^+$, so we can impose $\partial X^-=0$ and $\bar\partial X^+=1$, where $X^+$ includes the background. The constraints \eqref{eq:constraints} become linear,
\begin{equation}\label{eq:clsolved}
\partial X^+=\pi\lambda\,J,\qquad \bar\partial X^-=-\pi\lambda\,\bar T ,
\end{equation}
and are solved by
\begin{equation}\label{eq:clsolution}
X^+=\bar z+\pi\lambda\,\Phi_J(z),\qquad \Phi_J'=J,\qquad X^-=-\pi\lambda\int^{\bar z}\bar T .
\end{equation}
In this gauge the anomaly coefficient $\alpha$ drops out of the constraints. It enters through the relational clock \eqref{eq:Xhat}, which is
\begin{equation}\label{eq:clrel}
\hat X^+=g(\bar z)+\pi\lambda\,\Phi_J(z),\qquad g(\bar z)\equiv\bar z-\pi^2\lambda^2\alpha\int^{\bar z}\bar T .
\end{equation}

\begin{proposition}[Classical $\JTb$]\label{prop:classical}
Locally, the solutions of the deformed theory are the solutions of the seed written in the coordinates $(z,\hat u)$, with $\hat u=\hat X^+$ given by \eqref{eq:clrel}. The coordinate $\bar u\equiv\bar z+\pi\lambda\,\Phi_J(z)$ gives the same set of solutions.
\end{proposition}

\begin{proof}
The left conformal symmetry is not gauged, so $z$ remains a coordinate of the deformed theory. The right-moving reparametrizations are gauged, and the invariant right-moving coordinate is the value of the clock $\hat X^+$. A solution of the total theory is a solution of the seed together with the clocks \eqref{eq:clsolution}, and its invariant content is the seed fields at the point where $\hat X^+=\hat u$, which is the first statement. For the second, $g$ depends only on $\bar z$ and is invertible for small $\lambda$. Since the seed is conformal, a seed solution composed with $g^{-1}$ in its right-moving argument, with the Jacobian factors of the fields of nonzero right weight, is again a seed solution, with the same $J$ and $\Phi_J$. Written in terms of it, \eqref{eq:clrel} becomes $\hat u=\bar z+\pi\lambda\,\Phi_J(z)$.
\end{proof}

The deformation therefore moves only the right-moving coordinate, by an amount proportional to the integrated current. This is the classical form of the dressing \eqref{eq:dress}, which evaluates the seed operator at the point where $\hat X^+$ takes a given value. The statement is local. On the circle $\Phi_J$ and $\int^{\bar z}\bar T$ are not periodic, and the clock zero modes are needed, as in Section~\ref{sec:unitary}.

\subsection{The deformed Lagrangian of the free boson}\label{app:Lboson}

Take the seed $\frac1\pi\int\partial\phi\,\bar\partial\phi$ with $J=\partial\phi$, so that $\kappa=-\pi$, $\bar T=\frac1{2\pi}(\bar\partial\phi)^2$, and $\phi=\phi_L(z)+\phi_R(\bar z)$ on shell with $\Phi_J=\phi_L$. By Proposition~\ref{prop:classical} the deformed field is
\begin{equation}\label{eq:psi}
\psi(z,\bar u)=\phi_L(z)+\phi_R\big(\bar u-\pi\lambda\,\phi_L(z)\big).
\end{equation}

\begin{proposition}\label{prop:Lboson}
The field \eqref{eq:psi} solves the equations of motion of the Lagrangian \eqref{eq:Lboson}. The current $J_\lambda=\partial_z\psi/(1-\pi\lambda\,\partial_{\bar u}\psi)$ is chiral on shell, and the Lagrangian satisfies the $\JTb$ flow equation
\begin{equation}\label{eq:flow}
\frac{\partial\mathcal L_\lambda}{\partial\lambda}=\pi\,J_\lambda\,T^z{}_{\bar u},\qquad T^z{}_{\bar u}=\frac{\partial\mathcal L_\lambda}{\partial(\partial_z\psi)}\,\partial_{\bar u}\psi=\frac1\pi\,\frac{(\partial_{\bar u}\psi)^2}{1-\pi\lambda\,\partial_{\bar u}\psi} ,
\end{equation}
where $T^z{}_{\bar u}$ is a component of the canonical stress tensor, equal to $2\bar T$ at $\lambda=0$.
\end{proposition}

\begin{proof}
Let $a=\phi_L'(z)$ and $b=\phi_R'$, evaluated at $\bar u-\pi\lambda\,\phi_L(z)$. Then $\partial_{\bar u}\psi=b$ and $\partial_z\psi=a\,(1-\pi\lambda b)$, so $J_\lambda=a$ and $\partial_{\bar u}J_\lambda=0$. Since $b$ depends on $z$ and $\bar u$ only through $\bar u-\pi\lambda\,\phi_L(z)$, $\partial_zb+\pi\lambda a\,\partial_{\bar u}b=0$. The equation of motion of \eqref{eq:Lboson} is
\begin{equation}
\frac1\pi\Big\{\partial_z\Big[\frac{b}{1-\pi\lambda b}\Big]+\partial_{\bar u}\Big[\frac{a}{1-\pi\lambda b}\Big]\Big\}=\frac1\pi\,\frac{\partial_zb+\pi\lambda a\,\partial_{\bar u}b}{(1-\pi\lambda b)^2}=0 .
\end{equation}
The flow equation follows by differentiating \eqref{eq:Lboson} with respect to $\lambda$.
\end{proof}

At first order $\mathcal L_\lambda=\frac1\pi\partial\psi\,\bar\partial\psi+2\pi\lambda\,J\bar T+O(\lambda^2)$, so the reduction gives the $\JTb$ deformation with the coupling $2\pi\lambda$ in this normalization.

\subsection{Fixed momentum and winding}\label{app:momwind}

The deformed Lagrangian \eqref{eq:Lboson} is $\mathcal L_\lambda=\frac1\pi\,\frac{a\,b}{1-\pi\lambda b}$, with $a=\partial_z\psi$ and $b=\partial_{\bar u}\psi$ constant on the zero-mode solutions on a circle of length $L$. The canonical momentum, winding, right- and left-moving energies and chiral charge are
\begin{gather}
P=\frac L2\big(\partial_a\mathcal L_\lambda+\partial_b\mathcal L_\lambda\big),\qquad w=L(b-a),\qquad \mathcal Q=\frac{L\,a}{1-\pi\lambda b},\nonumber\\
E_R=L\Big(\Pi\,b-\frac{\mathcal L_\lambda}2\Big),\qquad E_L=L\Big(\Pi\,a-\frac{\mathcal L_\lambda}2\Big),
\end{gather}
with $\Pi=P/L$. The seed state with the same $P$ and $w$ has zero modes $p^{(0)}_{L,R}$ with $P=\frac L{2\pi}(p^{(0)}_L+p^{(0)}_R)$, $w=L(p^{(0)}_R-p^{(0)}_L)$, and $Q=Lp^{(0)}_L$, $E^{(0)}_{R,L}=\frac L{2\pi}(p^{(0)}_{R,L})^2$ (classically, without Casimir energies). For given $(P,w)$ the equations for $(a,b)$ have two solutions. With $L=2\pi$:

\begin{center}
\begin{tabular}{cccccc}
\toprule
$(\lambda,p^{(0)}_L,p^{(0)}_R)$ & branch & $E_R$ & $E_L$ & $\mathcal Q$ & $1-\pi\lambda b$\\
\midrule
$(\frac3{10},\frac13,\frac12)$ & $+$ & $0.1967789118$ & $0.0578900229$ & $1.5117560982$ & $>0$\\
 & $-$ & $5.7210954109$ & $5.5822065220$ & $-14.8450894315$ & $<0$\\
$(-\frac15,-\frac23,\frac14)$ & $+$ & $0.0441846569$ & $0.4261291013$ & $-4.1015731880$ & $>0$\\
 & $-$ & $14.3320655231$ & $14.7140099676$ & $24.1015731880$ & $<0$\\
$(\frac17,\frac32,-\frac13)$ & $+$ & $0.0665396632$ & $2.2054285521$ & $9.3309607960$ & $>0$\\
 & $-$ & $33.1614275504$ & $35.3003164393$ & $-37.3309607960$ & $<0$\\
\bottomrule
\end{tabular}
\end{center}

In every case both solutions agree, to the digits shown, with the two branches of \eqref{eq:ERpm}, \eqref{eq:values} for $\kappa=-\pi$. Solving exactly for 100 random states with $\Delta_\Phi>0$, the sign of $1-\pi\lambda b$ equals the branch sign in all cases. For $\Delta_\Phi<0$ the two solutions are complex.

\section{Fourier integrals}\label{app:fourier}

For $\bar p>0$ and $\epsilon\to0^+$,
\begin{equation}
\int_{-\infty}^\infty d\bar w\,e^{i\bar p\bar w}(\bar w-i\epsilon)^{-s}=\mathcal C_s\,\bar p^{\,s-1},\qquad \mathcal C_s=\frac{2\pi e^{i\pi s/2}}{\Gamma(s)},
\end{equation}
obtained by closing the contour in the upper half plane around the branch point at $\bar w=i\epsilon$; the integral vanishes for $\bar p<0$. Differentiating with respect to $\bar p$ gives $\mathcal C_{s+1}/\mathcal C_s=i/s$, hence $\mathcal C_{s+m}\bar p^{\,s+m-1}=\mathcal C_s\bar p^{\,s-1}\,(i\bar p)^m/(s)_m$, which is the relation used in the proof of Theorem~\ref{thm:2pt}. Differentiating with respect to $s$ gives the rule $\partial_s(\mathcal C_s\bar p^{\,s-1})\leftrightarrow-\bar z^{-s}\log\bar z$ used in Section~\ref{sec:position}.

\bibliographystyle{jtbar}
\bibliography{refs}

\begin{thebibliography}{99}\small

\bibitem{Smirnov:2016lqw}
F.~A. Smirnov and A.~B. Zamolodchikov, ``{On space of integrable quantum field
  theories},''
Nucl. Phys. B \textbf{915} (2017) 363,
\href{https://arxiv.org/abs/1608.05499}{arXiv:1608.05499}.

\bibitem{Cavaglia:2016oda}
A.~Cavagli{\`a}, S.~Negro, I.~M. Sz{\'e}cs{\'e}nyi and R.~Tateo, ``{$T\bar
  T$-deformed 2D quantum field theories},''
JHEP \textbf{10} (2016) 112,
\href{https://arxiv.org/abs/1608.05534}{arXiv:1608.05534}.

\bibitem{Guica:2017lia}
M.~Guica, ``{An integrable Lorentz-breaking deformation of two-dimensional
  CFTs},''
SciPost Phys. \textbf{5} (2018) 048,
\href{https://arxiv.org/abs/1710.08415}{arXiv:1710.08415}.

\bibitem{Dubovsky:2018bmo}
S.~Dubovsky, V.~Gorbenko and G.~Hern{\'a}ndez-Chifflet, ``{$T\bar T$ partition
  function from topological gravity},''
JHEP \textbf{09} (2018) 158,
\href{https://arxiv.org/abs/1805.07386}{arXiv:1805.07386}.

\bibitem{Callebaut:2019omt}
N.~Callebaut, J.~Kruthoff and H.~Verlinde, ``{$T\bar T$ deformed CFT as a
  non-critical string},''
JHEP \textbf{04} (2020) 084,
\href{https://arxiv.org/abs/1910.13578}{arXiv:1910.13578}.

\bibitem{Barbosa:2026rns}
M.~R. Barbosa, ``{Super $T\bar T$ deformation and the RNS non-critical
  superstring},''
\href{https://arxiv.org/abs/2606.30747}{arXiv:2606.30747 [hep-th]}.

\bibitem{Tolley:2019nmm}
A.~J. Tolley, ``{$T\bar T$ deformations, massive gravity and non-critical
  strings},''
JHEP \textbf{06} (2020) 050,
\href{https://arxiv.org/abs/1911.06142}{arXiv:1911.06142}.

\bibitem{Aguilera-Damia:2019tpe}
J.~Aguilera-Damia, V.~I. Giraldo-Rivera, E.~A. Mazenc, I.~Salazar~Landea and
  R.~M. Soni, ``{A path integral realization of joint $J\bar T$, $T\bar J$ and
  $T\bar T$ flows},''
JHEP \textbf{07} (2020) 085,
\href{https://arxiv.org/abs/1910.06675}{arXiv:1910.06675}.

\bibitem{Anous:2019osb}
T.~Anous and M.~Guica, ``{A general definition of $JT_a$-deformed QFTs},''
SciPost Phys. \textbf{10} (2021) 096,
\href{https://arxiv.org/abs/1911.02031}{arXiv:1911.02031}.

\bibitem{Dubovsky:2023lza}
S.~Dubovsky, S.~Negro and M.~Porrati, ``{Topological gauging and double current
  deformations},''
JHEP \textbf{05} (2023) 240,
\href{https://arxiv.org/abs/2302.01654}{arXiv:2302.01654}.

\bibitem{Conti:2018tca}
R.~Conti, S.~Negro and R.~Tateo, ``{The $T\bar T$ perturbation and its
  geometric interpretation},''
JHEP \textbf{02} (2019) 085,
\href{https://arxiv.org/abs/1809.09593}{arXiv:1809.09593}.

\bibitem{Guica:2019corr}
M.~Guica, ``{On correlation functions in $J\bar T$-deformed CFTs},''
J. Phys. A \textbf{52} (2019) 184003,
\href{https://arxiv.org/abs/1902.01434}{arXiv:1902.01434}.

\bibitem{He:2019corr}
S.~He and H.~Shu, ``{Correlation functions, entanglement and chaos in the
  $T\bar T/J\bar T$-deformed CFTs},''
JHEP \textbf{02} (2020) 088,
\href{https://arxiv.org/abs/1907.12603}{arXiv:1907.12603}.

\bibitem{Guica:2021def}
M.~Guica, ``{A definition of primary operators in $J\bar T$-deformed CFTs},''
SciPost Phys. \textbf{13} (2022) 045,
\href{https://arxiv.org/abs/2112.14736}{arXiv:2112.14736}.

\bibitem{Chen:2025sym}
L.~Chen, Z.~Du and W.~Song, ``{Symmetries, operators and correlators in $J\bar
  T$ deformed CFTs},''
\href{https://arxiv.org/abs/2511.10557v2}{arXiv:2511.10557v2 [hep-th]}.

\bibitem{Bzowski:2018pcy}
A.~Bzowski and M.~Guica, ``{The holographic interpretation of $J\bar
  T$-deformed CFTs},''
JHEP \textbf{01} (2019) 198,
\href{https://arxiv.org/abs/1803.09753}{arXiv:1803.09753}.

\bibitem{deSabbata:2026ttbar}
E.~{de Sabbata}, P.~A. Grassi and M.~Porrati, ``{$T\bar T$ deformations through
  BRST symmetry},''
JHEP \textbf{06} (2026) 123,
\href{https://arxiv.org/abs/2601.06247}{arXiv:2601.06247}.

\bibitem{GrassiPorrati2025Intertwiner}
P.~A. Grassi and M.~Porrati, ``Local operator algebras of charged states in
  gauge theory and gravity,''
JHEP \textbf{03} (2025) 175,
\href{https://arxiv.org/abs/2411.08865}{arXiv:2411.08865 [hep-th]}.

\bibitem{PartI}
M.~R. Barbosa, ``{Current--current deformations as gauge theories I:
  construction and BRST observables},''
in preparation.

\bibitem{PartII}
M.~R. Barbosa, ``{Current--current deformations as gauge theories II:
  non-abelian currents},''
in preparation.

\bibitem{AharonyEtAl2019JTbar}
O.~Aharony, S.~Datta, A.~Giveon, Y.~Jiang and D.~Kutasov, ``Modular covariance
  and uniqueness of {$J\bar{T}$} deformed {CFTs},''
JHEP \textbf{01} (2019) 085,
\href{https://arxiv.org/abs/1808.08978}{arXiv:1808.08978 [hep-th]}.

\bibitem{Goddard:1972iy}
P.~Goddard and C.~B. Thorn, ``{Compatibility of the dual Pomeron with unitarity
  and the absence of ghosts in the dual resonance model},''
Phys. Lett. B \textbf{40} (1972) 235.

\bibitem{Kato:1982im}
M.~Kato and K.~Ogawa, ``{Covariant quantization of string based on BRS
  invariance},''
Nucl. Phys. B \textbf{212} (1983) 443.

\bibitem{Frenkel:1986dg}
I.~B. Frenkel, H.~Garland and G.~J. Zuckerman, ``{Semi-infinite cohomology and
  string theory},''
Proc. Natl. Acad. Sci. USA \textbf{83} (1986) 8442.

\bibitem{Chakraborty:2018vja}
S.~Chakraborty, A.~Giveon and D.~Kutasov, ``{$J\bar T$ deformed CFT$_2$ and
  string theory},''
JHEP \textbf{10} (2018) 057,
\href{https://arxiv.org/abs/1806.09667}{arXiv:1806.09667}.

\bibitem{Crainic2004PerturbationLemma}
M.~Crainic, ``On the perturbation lemma, and deformations,''
\href{https://arxiv.org/abs/math/0403266}{arXiv:math/0403266}.

\bibitem{GuicaMonten2021PseudoConformal}
M.~Guica and R.~Monten, ``Infinite pseudo-conformal symmetries of classical
  {$T\bar{T}$}, {$J\bar{T}$} and {$JT_a$}-deformed {CFTs},''
SciPost Phys. \textbf{11} (2021) 078,
\href{https://arxiv.org/abs/2011.05445}{arXiv:2011.05445 [hep-th]}.

\bibitem{Guica2021NonLocalCFTs}
M.~Guica, ``{$J\bar{T}$}-deformed {CFTs} as non-local {CFTs},''
\href{https://arxiv.org/abs/2110.07614}{arXiv:2110.07614 [hep-th]}.

\bibitem{Cattaneo:2015vsa}
A.~S. Cattaneo, P.~Mnev and N.~Reshetikhin, ``{Perturbative quantum gauge
  theories on manifolds with boundary},''
Commun. Math. Phys. \textbf{357} (2018) 631,
\href{https://arxiv.org/abs/1507.01221}{arXiv:1507.01221}.

\end{thebibliography}

\end{document}